\documentclass[11pt,a4paper]{article}
\ifdefined\pdfoutput\pdfoutput=1\fi
\usepackage{bfss-jhep-compat}
\usepackage{jheppub}
\usepackage[T1]{fontenc}
\usepackage{lmodern}
\usepackage{amsthm,mathtools}
\usepackage{microtype}
\usepackage{bookmark}
\hypersetup{pdftitle={Gravitational localization in Matrix theory: nonperturbative constraints on geometry, energy and entropy},pdfauthor={Tetsuyuki Muramatsu}}
\numberwithin{equation}{section}
\newcommand{\Tr}{\operatorname{Tr}}
\newcommand{\Dom}{\operatorname{Dom}}
\newcommand{\dd}{\mathrm d}
\newcommand{\ii}{\mathrm i}
\newtheorem{theorem}{Theorem}[section]
\newtheorem{proposition}[theorem]{Proposition}
\newtheorem{lemma}[theorem]{Lemma}

\theoremstyle{remark}

\allowdisplaybreaks[1]
\AddToHook{cmd/tableofcontents/before}{\begingroup\small}
\AddToHook{cmd/tableofcontents/after}{\endgroup}
\AddToHook{cmd/afterTocRuleSpace/after}{\clearpage}
\AddToHook{cmd/tableofcontents/before}{\linespread{0.87}\selectfont}

\title{Gravitational localization in Matrix theory: nonperturbative constraints on geometry, energy and entropy}
\author[*]{\href{https://orcid.org/0009-0003-5107-8334}{Tetsuyuki Muramatsu}\note[*]{This work was carried out in a personal capacity. The views expressed are those of the author and do not necessarily reflect those of the affiliated organization.}}
\affiliation{Tokai National Higher Education and Research System,\\ Furo-cho, Chikusa-ku, Nagoya, 464-8601, Japan}
\emailAdd{muramatsu.tetsuyuki.m4@mail.f.thers.ac.jp}

\abstract{To understand gravitational localization in Matrix theory, we investigate the spatial structure and internal entropy of low-energy quantum states. Using supersymmetry, we derive nonperturbative constraints on matrix extent, noncommutativity and spatial shape in terms of energy, without imposing the BPS condition. For normalized states at the energy scale of the gravitational localization transition, the trace-normalized matrix extent is at least of order $N^{1/3}\ell_p$ in probability, parametrically larger than the eleven-dimensional black-hole horizon area radius of order $N^{1/9}\ell_p$, where $N$ is the D0-brane number and $\ell_p$ the Planck length.

We further exploit the cancellation of quadratic bosonic and fermionic energies to construct quantum states with prescribed spatial geometry below the transition energy scale. Allowing an overall spatial dilation, the construction applies to general non-colliding point configurations, with equal mixtures of internal states having entropy proportional to $N$. These results show that gravitational localization is distinct from a reduction of the overall matrix extent to the horizon scale and that low energy and extensive internal entropy alone do not characterize gravitational binding.}

\begin{document}
\maketitle

\section{Introduction}
\label{sec:introduction}

Matrix theory was proposed as a nonperturbative formulation of M-theory in terms of D0-brane quantum mechanics \cite{BFSS}. Understanding how the model describes eleven-dimensional gravity requires relating the spatial structure and internal degrees of freedom of matrix quantum states to black-hole geometry and thermodynamics.

Black-hole thermodynamics in Matrix theory has been studied since its early development \cite{BFKSBH}. More recently, the gravitational dual has revealed a transition to an eleven-dimensional localized black hole \cite{DiasSantos}. The matrix ground-state width is known to be parametrically larger than the horizon scale at this transition \cite{Polchinski}. Studies of spatial response and quantum correlations have also advanced our understanding of the model \cite{LiuSantos2026,LinBootstrap,LinZheng2025}. For the $SU(2)$ ground state, the probability distribution of the matrix radius and its correlation with the commutator potential have recently been studied numerically \cite{BajajLin2026}. These developments motivate understanding the relation between gravitational localization and matrix spatial structure directly from matrix quantum mechanics. In particular, how energy constrains the spatial structure of general low-energy quantum states remains to be understood.

In our previous work, supersymmetry yielded nonperturbative constraints on matrix extent, noncommutativity and spatial shape for BPS states \cite{MuramatsuBPS}. Understanding black holes at finite temperature and energy, however, requires studying the spatial structure of low-energy states beyond the BPS sector. Using the relation between the supercharges and the Hamiltonian, we extend our analysis to general states of finite mean energy, including wave packets and mixed states. We determine how energy constrains matrix extent, noncommutativity and spatial shape, and examine the relation between matrix extent and the horizon size at gravitational localization.

A second issue in gravitational localization is the relation between energy, spatial shape and entropy. The continuous spectrum of supersymmetric matrix quantum mechanics already implies the existence of extended low-energy states \cite{DWLN}. We ask how many internal states can coexist with low energy and prescribed spatial shapes. We construct physical wave functions around commuting matrix configurations, using the supersymmetric cancellation of quadratic bosonic and fermionic energies to control their energy and internal multiplicity. We examine their geometry using the fermions joining a static D0-brane probe to the system \cite{BerensteinDzienkowski2012,BerensteinDzienkowski2013}. Starting with a line-shaped configuration that permits explicit large-$N$ estimates, we extend the construction to general prescribed spatial shapes. These analyses allow us to examine the distinction between low-energy matrix states with large internal entropy and gravitationally bound states.

Section~\ref{sec:model} specifies the matrix quantum mechanics. Sections~\ref{sec:radial-noncomm} and~\ref{sec:weighted-and-limits} derive constraints on extent, noncommutativity and spatial shape. Section~\ref{sec:weyl-trials} constructs low-energy states of prescribed geometry, and Section~\ref{sec:discussion} discusses the implications for eleven-dimensional gravity and black holes. Detailed proofs are given in the appendices.

\clearpage
\section{Matrix quantum mechanics and low-energy states}
\label{sec:model}

To examine how finite mean energy constrains matrix spatial structure, we specify the BFSS Hamiltonian and the observables describing that structure. We then use supersymmetry to relate the probability distribution of matrix configurations to the mean energy.

\subsection{Hamiltonian and spatial observables}

As in ref.~\cite{MuramatsuBPS}, we work in the interacting $SU(N)$
sector of the BFSS model after separating the center-of-mass motion.
The nine traceless Hermitian matrices are $X_i=\sum_a X_{ai}T_a$,
with real $X_{ai}$, $i=1,\ldots,9$, $a=1,\ldots,d$ and $d=N^2-1$.
The generators satisfy $\Tr(T_aT_b)=\delta_{ab}$ and
$[T_a,T_b]=\ii f^{abc}T_c$. The real fermions $\theta_\alpha^a$
are sixteen-component spinors, and the real symmetric matrices
$\Gamma_i$ satisfy $\{\Gamma_i,\Gamma_j\}=2\delta_{ij}I$.
The Hamiltonian is
\[
 H_g=\frac12\sum_{a,i}P_{ai}^2
     -\frac{g^2}{4}\sum_{i,j=1}^9\Tr[X_i,X_j]^2
     +\frac{\ii g}{2} f^{abc} X_{ai}
       \theta_\alpha^b(\Gamma_i)_{\alpha\beta}\theta_\beta^c,
\]
where $P_{ai}$ is the momentum conjugate to $X_{ai}$ and $g>0$ is the coupling. Repeated indices are summed, with $\alpha,\beta=1,\ldots,16$ and both orders included in spatial double sums. To study the dependence on $N$, we use dimensionless
coordinates and energy,
\begin{equation}
 x_i=g^{1/3}X_i,\qquad H_g=q h_N,\qquad q=g^{2/3},\qquad
 E_{\rm physical}=qE.
 \label{eq:dimensionless-conventions}
\end{equation}
Here $E$ is the dimensionless energy and $E_{\rm physical}$ its physical value. The dimensionless Hamiltonian in the coordinate representation is
\begin{align}
 h_N&=-\frac12\Delta+V_B+V_F, &
 V_B&=\frac14T,\notag\\
 T&=-\sum_{i,j=1}^9\Tr[x_i,x_j]^2, &
 V_F&=\frac{\ii}{2}f^{abc}x_{ai}
       \theta^b_\alpha(\Gamma_i)_{\alpha\beta}\theta^c_\beta.
 \label{eq:hamiltonian}
\end{align}
We quantize in temporal gauge $A_0=0$ with $\hbar=1$. In terms of
$x_{ai}=g^{1/3}X_{ai}$, the canonical relations are
\begin{equation}
 p_{ai}=-\ii\partial_{ai},\qquad
 \partial_{ai}=\frac{\partial}{\partial x_{ai}},\qquad
 [x_{ai},p_{bj}]=\ii\delta_{ab}\delta_{ij},
 \label{eq:canonical-quantization}
\end{equation}
where $p_{ai}=g^{-1/3}P_{ai}$, $\Delta=\sum_{a,i}\partial_{ai}^2$,
and $[x_{ai},x_{bj}]=[p_{ai},p_{bj}]=0$. The fermionic relations are
$\{\theta^a_\alpha,\theta^b_\beta\}=\delta^{ab}\delta_{\alpha\beta}$,
with $\alpha,\beta=1,\ldots,16$.

The residual $SU(N)$ gauge generators are
\begin{equation}
 G_a=\sum_{b,c,i}f^{abc}x_{bi}p_{ci}
       -\frac{\ii}{2}\sum_{b,c,\alpha}
                    f^{abc}\theta^b_\alpha\theta^c_\alpha.
 \label{eq:gauss-generators}
\end{equation}
Physical wave functions satisfy $G_a\psi=0$. Without further gauge fixing we retain all $D=9d$ real matrix coordinates. The physical Hilbert space is
\[
 \mathcal H_N=[L^2(\mathbb R^D)\otimes\mathcal F_N]^{SU(N)},
\]
where $\mathcal F_N$ is the $2^{8d}$-dimensional fermion space representing the $16d$ real fermions; the superscript denotes the gauge-invariant subspace. We use the norm $\|\psi\|^2=\int\dd x\,\psi^\dagger(x)\psi(x)$, with $\dd x$ the flat measure over all $D$ coordinates.

The sixteen supercharges are, with $\Gamma_{ij}=[\Gamma_i,\Gamma_j]/2$,
\begin{equation}
\begin{aligned}
 Q_\alpha&=-\ii\sum_{a,i}C^\alpha_{ai}\partial_{ai}+V_\alpha(x),
 & C^\alpha_{ai}&=\sum_\beta(\Gamma_i)_{\alpha\beta}\theta_\beta^a,\\
 V_\alpha(x)&=\frac12 f^{abc}x_{bi}x_{cj}
                    (\Gamma_{ij})_{\alpha\beta}\theta_\beta^a.
\end{aligned}
 \label{eq:supercharges}
\end{equation}
The original supercharges are $q_\alpha=g^{1/3}Q_\alpha=q^{1/2}Q_\alpha$
in the rescaled coordinates. On the physical Hilbert space,
\begin{equation}
 \{Q_\alpha,Q_\beta\}=2\delta_{\alpha\beta}h_N.
 \label{eq:supersymmetry-algebra}
\end{equation}
In particular, $h_N=Q_\alpha^2$ for each $\alpha$, so the Hamiltonian
is nonnegative. Whereas the first paper considered BPS states
annihilated by all sixteen supercharges, here we consider any
normalized physical wave function with finite mean energy,
\[
 E=\langle\psi,h_N\psi\rangle=\|Q_\alpha\psi\|^2<\infty.
\]
Although the supercharges need not annihilate a general low-energy state, the mean energy controls the norm of their action. This is the property that allows us to extend the BPS analysis. The last expression, which is independent of $\alpha$, also defines
$E$ when $h_N\psi$ is not square integrable; the expectation on the
left is then understood in this sense.
We do not assume separate finiteness of the kinetic, bosonic and
fermionic contributions. The precise domain conventions are given
in Appendix~\ref{app:physical-localization}.

For a wave function, we write $|\psi(x)|^2=\psi(x)^\dagger\psi(x)$,
summing over all fermionic components. We also allow mixed states,
described by a density operator
$\varrho=\sum_jp_j|\psi_j\rangle\langle\psi_j|$, where the $\psi_j$
are normalized physical states, $p_j\ge0$ and $\sum_jp_j=1$.
The mean energy is $E=\Tr(\varrho h_N)=\sum_jp_j\|Q_\alpha\psi_j\|^2<\infty$.
The probability density of matrix configurations and the expectation
of a function $F$ are
\begin{equation}
 p_\varrho(x)=\sum_jp_j|\psi_j(x)|^2,\qquad
 \int_{\mathbb R^D}\dd x\,p_\varrho(x)=1,\qquad
 \langle F\rangle_\varrho
       =\int_{\mathbb R^D}\dd x\,F(x)p_\varrho(x).
 \label{eq:probability-density}
\end{equation}
The probability of finding the configuration in a region $A$ is
$\int_A\dd x\,p_\varrho(x)$.
These definitions cover wave packets and mixtures without assuming
a BPS condition, stationarity or rotational invariance.
When the state is clear we omit the subscript on expectations. Integrability conventions are given in Appendix~\ref{app:physical-localization}.

To describe the distribution of matrix configurations, we use the
following measures of extent, relative noncommutativity and spatial
shape:
\begin{equation}
 R^2=\sum_i\Tr x_i^2=\sum_{a,i}x_{ai}^2,\qquad U=T/R^4,\qquad
 S_{ij}=\Tr(x_i x_j)/R^2.
 \label{eq:observables}
\end{equation}
Here $R/\sqrt N$ is the root-mean-square matrix extent, including
off-diagonal fluctuations as well as diagonal positions.
With the unnormalized trace used here, $x_i$ is the BFSS matrix
coordinate in units of the eleven-dimensional Planck length $\ell_p$ up to fixed numerical
conventions \cite{BFSS}; the rescaling introduces no additional power
of $N$ into this radius. The dimensionless ratio $U$ measures
noncommutativity relative to the total extent, and the normalized
spatial Gram matrix $S$ describes how the squared extent is distributed
among the nine directions. In the original coordinates,
$R(x)=g^{1/3}R(X)$ and $T(x)=g^{4/3}T(X)$, whereas $U$ and $S$ are
unchanged.

The eigenvalues $s_1\ge\cdots\ge s_9$ of $S$ are the fractions of
the squared extent along the principal directions of each
configuration. They sum to one. The fraction outside the leading
$k$ directions is
\[
 \tau_k=\sum_{j=k+1}^9s_j,\qquad 1\le k\le8.
\]
Small $\tau_k$ means that almost all the squared extent lies along
those $k$ directions. Their orientation can vary between
configurations, even in a rotation-invariant state. This is a measure
of extent in the embedding space; an intrinsic dimension of an
emergent space requires further geometric information.

\subsection{Energy constraints on spatial localization}

To determine how small a region the matrices can occupy at low energy, we compare the kinetic energy required for confinement with the possible fermionic energy lowering. The bosonic commutator potential is nonnegative. The kinetic and fermionic contributions have different radial dependences: the latter can lower the energy, but its magnitude grows at most linearly with $R$. For wave functions $\eta$ with finite kinetic energy, the relevant bounds are
\begin{align}
 \|V_F(x)\|&\le C_NR,&C_N&=4\sqrt{2Nd},\label{eq:fermion-bound}\\
 \frac12\int\dd x\,|\nabla\eta|^2
 &\ge c_D\int\dd x\,\frac{|\eta|^2}{R^2},&c_D&=(D-2)^2/8.\label{eq:hardy-radial}
\end{align}
Here $\nabla$ is the gradient in all $D$ real matrix coordinates, and $\|V_F(x)\|$ is the largest absolute eigenvalue of the fermionic interaction at fixed $x$. The constants $c_D$ and $C_N$ have
the same definitions as in ref.~\cite{MuramatsuBPS}.
Appendix~\ref{app:kinetic} gives the derivations and the localization
argument needed when only the total energy is finite.

\begin{figure}[t]
 \centering
 \includegraphics[width=0.92\linewidth]{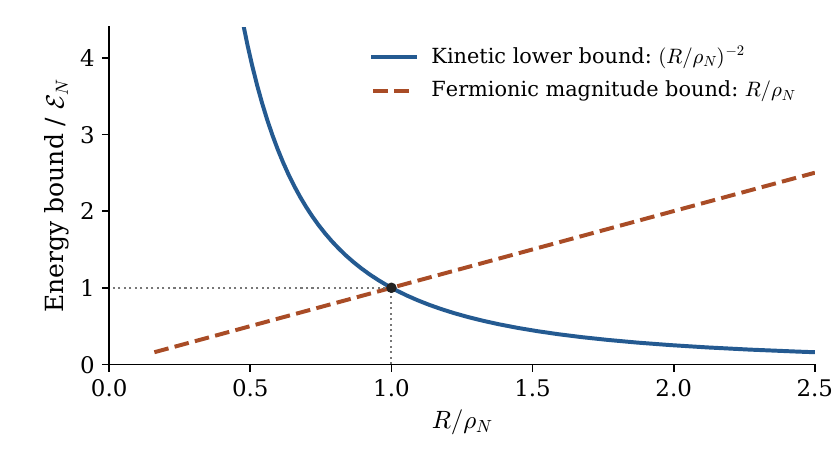}
 \caption{Kinetic lower bound $c_D/R^2$ and the upper bound $C_NR$ on
 fermionic energy lowering, in units of $\mathcal E_N$.
 Their equality defines the reference radius $\rho_N$ in
 \eqref{eq:scales}. These curves represent energy bounds, not an
 effective potential or the energy of a particular state.}
 \label{fig:reference-scales}
\end{figure}

The competition between $c_D/R^2$ and $C_NR$ identifies the region
where the kinetic lower bound exceeds the largest allowed fermionic
energy lowering. Equating the two bounds defines a reference radius
$\rho_N$ and a reference energy $\mathcal E_N$. We measure the mean
energy relative to this scale:
\begin{equation}
 \rho_N=(c_D/C_N)^{1/3},\qquad
 \mathcal E_N=C_N\rho_N=c_D/\rho_N^2,\qquad e_N=E/\mathcal E_N.
 \label{eq:scales}
\end{equation}
Figure~\ref{fig:reference-scales} shows the crossing of the two bounds
in units of $\mathcal E_N$.
The radius $\rho_N$ is a reference scale, not a typical radius of a state. It differs in definition from the
BPS reference radius in ref.~\cite{MuramatsuBPS}; after
conversion to the same units, they have the same large-$N$ order.
At large $N$, $\rho_N$ and $\mathcal E_N$ are asymptotically proportional
to $N^{5/6}$ and $N^{7/3}$, respectively, with positive finite
coefficients. Thus $\rho_N/\sqrt N$ scales as $N^{1/3}$ in Planck units.

Restoring the coupling, the 't Hooft coupling is $\lambda=g^2N$,
so $\lambda^{1/3}=qN^{1/3}$. The physical reference energy
$q\mathcal E_N$ is asymptotically proportional to
$N^2\lambda^{1/3}$ with a positive finite coefficient. Consequently,
\[
 e_N\to0\quad\Longleftrightarrow\quad
 \frac{E_{\rm physical}}{N^2\lambda^{1/3}}\to0,
\]
without requiring fixed $\lambda$. This condition applies to normalized
wave packets and mixtures of finite mean energy. The gravitational localization transition lies within this low-energy regime (Section~\ref{sec:discussion}).

To turn this energy competition into a probability bound, we extend the supersymmetric localization argument of ref.~\cite{MuramatsuBPS} to finite mean energy.
Multiply the wave function by a real gauge-invariant weight $f$ selecting
that region. The density becomes $f^2|\psi|^2$ without renormalizing the
state. As in the first paper, we use the unnormalized energy expectation for a physical wave function
\begin{equation}
 h[\eta]:=\|Q_\alpha\eta\|^2,\qquad \alpha=1,\ldots,16.
 \label{eq:energy-form}
\end{equation}
It is independent of $\alpha$ and agrees with
$\langle\eta,h_N\eta\rangle$ whenever $h_N\eta$ is square integrable;
it is not divided by $\|\eta\|^2$.
For a real $D$-component vector $v$, write $C_\alpha(v)=\sum_{a,i}v_{ai}C^\alpha_{ai}$.
For bounded $f$ and $\nabla f$, the supercharge satisfies the product rule
\begin{align*}
 Q_\alpha(f\psi)&=fQ_\alpha\psi-\ii C_\alpha(\nabla f)\psi,
 & C_\alpha(v)^2&=|v|^2I/2.
\end{align*}
For a BPS wave function $\Omega$, the first term vanishes, and hence
\[
 h[f\Omega]=\frac12\int\dd x\,|\nabla f|^2|\Omega|^2,
\]
as in the first paper. In a general state the first term remains, but
the mean energy controls its contribution:
\begin{equation}
 h[f\psi]\le2\|f\|_\infty^2h[\psi]
       +\|\nabla f\|_\infty^2\|\psi\|^2.
 \label{eq:multiplier-bound}
\end{equation}
Here $\|f\|_\infty$ and $\|\nabla f\|_\infty$ are the upper bounds (essential suprema) of the absolute weight and gradient magnitude.

For $N\ge2$, take a normalized physical wave function of finite mean
energy and a bounded real gauge-invariant $f$ with bounded
$\nabla f$ and $Rf^2$. Comparing the positive kinetic and quartic
terms with the weighted energy gives
\[
 \left\langle f^2\left(\frac{c_D}{R^2}
                                  +\frac14UR^4\right)\right\rangle
 \le h[f\psi]+C_N\langle Rf^2\rangle.
\]
This is the energy balance used for the BPS distribution in the
first paper, now with the full weighted energy retained. It permits
a probability bound without assuming that the three contributions
to the original energy are separately finite.

To estimate the probability of a selected region, partition the wave
function between that region and its complement. For a real
gauge-invariant angle $\vartheta$ with bounded gradient, the weights
$\cos\vartheta$ and $\sin\vartheta$ give
\begin{equation}
 h[(\cos\vartheta)\psi]+h[(\sin\vartheta)\psi]
 =h[\psi]+\frac12\langle|\nabla\vartheta|^2\rangle.
 \label{eq:IMS}
\end{equation}
The increase in energy depends on the probability distribution in the region where the weights change. The identities also apply to the piecewise smooth weights used below. Bounds of the form a constant times the mean
energy plus a state-independent constant also apply to mixed states,
by averaging over the wave functions in the density operator.
The justification of these extensions is given in Appendix~\ref{app:physical-localization}. In the next section we use these relations to constrain matrix extent, noncommutativity and spatial shape.

\section{Nonperturbative constraints on spatial structure}
\label{sec:radial-noncomm}

To understand the relation between gravitational localization and matrix spatial structure, we examine the configurations accessible at low energy. As for the BPS states in ref.~\cite{MuramatsuBPS}, the competition between kinetic energy and fermionic energy lowering constrains the extent. Including the commutator potential then constrains relative noncommutativity. Finally, we use confinement along individual spatial directions to relate shape to extent and noncommutativity. The mean energy accounts for the action of the supercharges; neither stationarity nor a BPS condition is assumed.

\subsection{Suppression of small matrix configurations}
\label{subsec:small-radius}

At radii smaller than $\rho_N$, the kinetic energy required for
confinement exceeds the largest allowed fermionic energy lowering.
We use this energy difference to constrain the probability that a state of
finite mean energy is found at small radius.

\begin{figure}[t]
 \centering
 \includegraphics[width=0.90\linewidth]{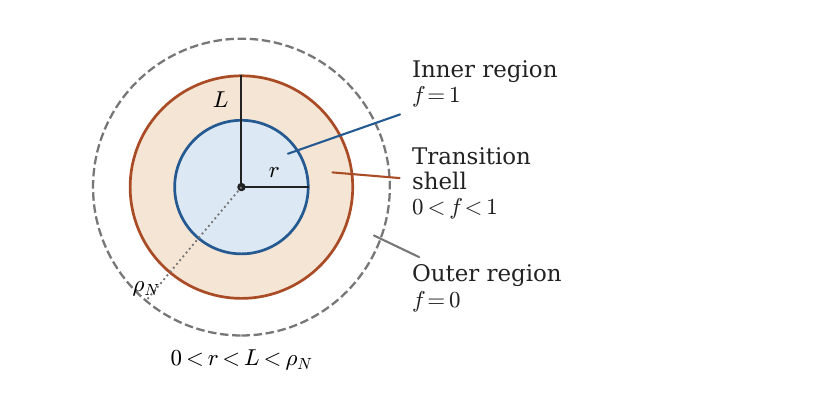}
 \caption{Schematic radial section of the $D$-dimensional matrix
 configuration space for the localization in section~\ref{subsec:small-radius}.
 The weight $f=\cos\vartheta$ equals one for $R\le r$, decreases to
 zero in the shell $r<R<L$, and vanishes for $R\ge L$.
 The dashed circle denotes $R=\rho_N$.
 The circles depict configuration-space radii, not physical-space
 boundaries or a probability density.}
 \label{fig:radial-localization}
\end{figure}

For $N\ge2$, consider a normalized physical wave function $\psi$ and
radii $0<r<L<\rho_N$. To select the region $R\le r$ without a
sharp cutoff of the wave function, use the weights $\cos\vartheta$ and
$\sin\vartheta$ in \eqref{eq:IMS}. Choose $\vartheta(R)=0$ for $R\le r$
and $\vartheta(R)=\pi/2$ for $R\ge L$, with linear interpolation
between them. The weighted wave function $f\psi$, with
$f=\cos\vartheta$, agrees with $\psi$ inside $R\le r$ and vanishes
for $R\ge L$, as illustrated in figure~\ref{fig:radial-localization}.
Using the kinetic and fermionic bounds
\eqref{eq:hardy-radial} and \eqref{eq:fermion-bound}, together with the
nonnegative bosonic potential, we obtain
\[
 h[f\psi]\ge\left(\frac{c_D}{L^2}-C_NL\right)\|f\psi\|^2.
\]
Denote the positive energy coefficient in parentheses by
$\delta_N(L)=c_D/L^2-C_NL$. If
$p=\int_{R\le r}\dd x\,|\psi(x)|^2$, then $\|f\psi\|^2\ge p$,
so that $h[f\psi]\ge\delta_N(L)p$.

The energy needed to vary the weights is also controlled. The squared
gradient of $\vartheta$ is at most $\pi^2/[4(L-r)^2]$ and vanishes
outside the shell $r<R<L$. Thus the additional energy in
\eqref{eq:IMS} is at most $\kappa_{\rm loc}(r,L)(1-p)$, where
$\kappa_{\rm loc}(r,L)=\pi^2/[8(L-r)^2]$. Since the energy of the other weighted
wave function $(\sin\vartheta)\psi$ is nonnegative,
\[
 \delta_N(L)p\le E+\kappa_{\rm loc}(r,L)(1-p).
\]
The piecewise smooth weights are covered by the localization argument
in Appendix~\ref{app:physical-localization}. Solving for $p$ and
averaging over the wave functions of a density operator gives, for
any physical density operator of finite mean energy $E$,
\begin{equation}
 \int_{R\le r}\dd x\,p_\varrho(x)
 \le\frac{E+\kappa_{\rm loc}(r,L)}{\delta_N(L)+\kappa_{\rm loc}(r,L)}.
 \label{eq:smallball}
\end{equation}
The probability is also at most one; the displayed estimate improves
that bound when its right side is smaller than one.

To examine the large-$N$ behavior, choose $r=a\rho_N$ and
$L=b\rho_N$ with fixed $0<a<b<1$. In units of the reference energy
$\mathcal E_N$, the coefficient bounding the energy increase due to varying the weights is
$\beta_N=\kappa_{\rm loc}(r,L)/\mathcal E_N$. Equation~\eqref{eq:smallball}
becomes
\begin{equation}
 \int_{R\le a\rho_N}\dd x\,p_\varrho(x)
 \le\frac{e_N+\beta_N}{b^{-2}-b+\beta_N},
 \qquad \beta_N=\frac{\pi^2}{8c_D(b-a)^2}.
 \label{eq:smallball-scaled}
\end{equation}
The upper bound on the energy increase due to varying the weights decreases as $N^{-4}$ in these units.
For states whose relative mean energy $e_N$ tends to zero, the
probability of small matrix configurations therefore vanishes:
\[
 \lim_{N\to\infty}\int_{R\le a\rho_N}\dd x\,p_\varrho(x)=0,
 \qquad 0<a<1\quad\text{(fixed)}.
\]

Since $\rho_N/\sqrt N$ is asymptotically proportional to $N^{1/3}$
in eleven-dimensional Planck units, the full matrix radius
$R/\sqrt N$ lies outside any fixed inner fraction of this reference
radius with probability tending to one. This is a constraint on the
distribution, not just on the mean width: a rare component at very
large radius may increase the mean width without suppressing the
probability at small radius. The result does not require $R/\rho_N$
to diverge. In the first paper \cite{MuramatsuBPS}, the stronger,
exponential small-radius bound used the annihilation of the BPS
state by the supercharges. Here the suppression of small configurations
at large $N$ follows from the low mean energy alone, without imposing
the BPS condition. An inverse-square-radius energy bound in the physical Spin(9) spinor sector was obtained for $SU(2)$ in ref.~\cite[Appendix~B.1]{MSY2026} and extended to general $N$ in ref.~\cite[Appendix~C.5]{MuramatsuBPS}. It already implies a small-radius probability bound in that sector; the estimate \eqref{eq:smallball-scaled} applies without restricting the Spin(9) representation.

\subsection{Suppression of noncommutativity}

In the preceding subsection we found that small matrix configurations
are suppressed at low energy. We now examine how the energy constrains
their noncommutativity. Increasing the radius reduces the kinetic energy required
for confinement, but for noncommuting matrices the bosonic potential
$UR^4/4$ grows with radius at fixed $U$. The competition between these
positive contributions and the negative fermionic contribution constrains
$U$ itself.

\begin{figure}[t]
 \centering
 \includegraphics[width=0.95\linewidth]{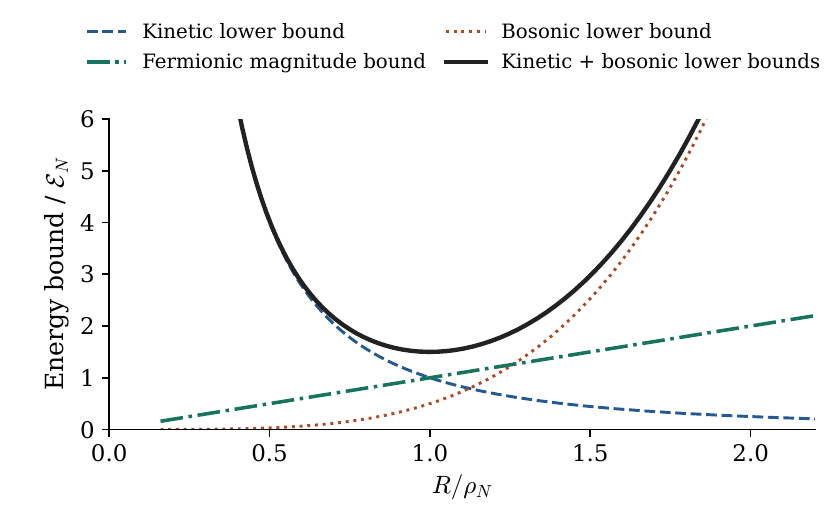}
 \caption{The kinetic lower bound $c_D/R^2$, the bosonic lower bound
 $u_0R^4/(4N)$ for $NU\ge u_0$, their sum, and the upper bound $C_NR$
 on fermionic energy lowering, all in units of $\mathcal E_N$.
 With $u_0/u_N^*=2$, the sum lies above the fermionic bound for every
 $R>0$. The curves are the bounds entering the energy estimate,
 not an effective potential or measured energies.}
 \label{fig:noncommutativity-bounds}
\end{figure}

For $N\ge2$, consider a physical wave function $\eta$ localized in the
region $NU\ge u_0$, with $u_0>0$. In this region the bosonic potential
is at least $u_0R^4/(4N)$. The kinetic and fermionic bounds in
\eqref{eq:hardy-radial} and \eqref{eq:fermion-bound} give the energy
estimate
\[
 h[\eta]\ge\int\dd x\,|\eta|^2
 \left(\frac{c_D}{R^2}+\frac{u_0R^4}{4N}-C_NR\right),
\]
first for physical wave functions of compact support away from the
origin. At every radius $R>0$, the two positive terms obey
\[
 \frac{c_D}{R^2}+\frac{u_0R^4}{4N}
 \ge 2\sqrt{\frac{c_D}{R^2}\frac{u_0R^4}{4N}}
 =R\sqrt{\frac{c_Du_0}{N}}.
\]
Thus their sum exceeds the largest allowed fermionic energy lowering
at every radius if $\sqrt{c_Du_0/N}>C_N$. This defines a threshold
$u_N^*$ for the rescaled noncommutativity:
\begin{equation}
 u_N^*=\frac{NC_N^2}{c_D}
       =\frac{256N^2(N^2-1)}{(9N^2-11)^2}
       \longrightarrow\frac{256}{81}.
 \label{eq:threshold}
\end{equation}
Figure~\ref{fig:noncommutativity-bounds} illustrates this energy
comparison for $u_0=2u_N^*$.
For $u_0>u_N^*$, the same inequality gives
\[
 C_NR\le\sqrt{\frac{u_N^*}{u_0}}
       \left(\frac{c_D}{R^2}+\frac{u_0R^4}{4N}\right).
\]
The lower bound on the energy therefore retains a positive fraction
$1-\sqrt{u_N^*/u_0}$ of the two positive contributions. Minimizing
$c_D/R^2+u_0R^4/(4N)$ over $R>0$ gives a strictly positive lower bound
on the energy of a normalized wave function localized in this region:
\begin{equation}
 h[\eta]\ge\Delta_N(u_0)\|\eta\|^2,
 \quad
 \Delta_N(u_0)=\frac3{2^{2/3}}
 \left(1-\sqrt{u_N^*/u_0}\right)c_D^{2/3}
 \left(\frac{u_0}{4N}\right)^{1/3}.
 \label{eq:highU-floor}
\end{equation}
The extension to the localized finite-energy wave functions used below
is justified in Appendix~\ref{app:noncomm-tail}. For a fixed $u_0>256/81$,
$\Delta_N(u_0)$ is asymptotically proportional to $N^{7/3}$ with a
positive finite coefficient, just as the reference energy $\mathcal E_N$.

To turn this energy lower bound into a probability bound, we use the weighted
wave functions of Section~\ref{sec:model}. Two weights are needed: one excludes the
small-radius region, whose probability is already bounded by
\eqref{eq:smallball-scaled}, and the other selects configurations with
large $NU$. The increase in energy due to varying the second weight depends on
the gradient of $U$. Since $U$ is unchanged by rescaling all matrices,
its gradient is tangential to surfaces of constant $R$. The estimates
needed for this weight are
\begin{equation}
 0\le U\le2,\qquad x\cdot\nabla U=0,\qquad
 R^2|\nabla U|^2\le16U(2-U).
 \label{eq:gradient-U}
\end{equation}
The derivation is given in Appendix~\ref{app:kinetic}. The bound $U\le2$
suffices here; the sharper algebraic maximum used in the first paper
is unnecessary for estimating the increase in energy due to the weight.

Away from the origin, the gradient bound controls the increase in energy due to
selecting large $NU$. The combined increase in energy due to varying the two weights,
in units of $\mathcal E_N$, is bounded by a constant times $N^{-3}$.
Together with the small-radius probability bound and the energy lower
bound \eqref{eq:highU-floor}, this gives the following result. For every
fixed $u_1>256/81$ there are constants $C,C'>0$ and $N_0$, depending on
$u_1$ but independent of the state, such that
\begin{equation}
 \int_{NU\ge u_1}\dd x\,p_\varrho(x)\le C e_N+C'N^{-3}
 \qquad(N\ge N_0).
 \label{eq:highU-tail}
\end{equation}
Here $p_\varrho$ may describe a pure or mixed physical state of finite
mean energy. The detailed estimates of the weights and an explicit
finite-$N$ bound are given in Appendix~\ref{app:noncomm-tail}.
Consequently, for states whose relative mean energy $e_N$ tends to zero,
\[
 \lim_{N\to\infty}\int_{NU\ge u_1}\dd x\,p_\varrho(x)=0,
 \qquad u_1>\frac{256}{81}\quad\text{(fixed)}.
\]
The first paper bounded the mean of $U$ and the moments of $NU$ for BPS states. Here low mean energy alone suppresses relative noncommutativity to order $1/N$ or smaller with probability tending to one. For comparison, smooth classical membrane sequences discussed in the first paper \cite{MuramatsuBPS} exhibit the stronger suppression $NU=O(N^{-2})$. Our probability bound allows $NU$ of order one and does not require the commutator norm itself to vanish, since $T=UR^4$. The value $256/81$ comes from the energy bounds and is neither an optimal threshold established here nor a phase transition. In the next subsection we derive the additional suppression associated with spatial concentration.

Both this estimate and the small-extent bound hold for every normalized
vector in a low-energy spectral subspace when $E$ is replaced by its
upper spectral endpoint. The subspace may have infinite rank.

\subsection{Constraints on spatial shape}
\label{sec:finite-shape}

A large matrix extent need not be distributed equally among the nine spatial directions. Confinement along particular directions raises the kinetic energy. We use this property to determine how the concentration of extent along fewer directions constrains the total radius and relative noncommutativity.

The squared extent along the $j$th principal axis is $R^2s_j$.
At fixed $R$, making any of these extents small increases the kinetic
energy required for confinement. For a wave function $\eta$ with
finite kinetic energy, write $K[\eta]=\frac12\int\dd x\,|\nabla\eta|^2$.
For $N\ge4$, the kinetic energy satisfies
\begin{equation}
 K[\eta]\ge\int\dd x\,|\eta|^2
 \left(a_N\sum_{j=1}^9\frac{1}{R^2s_j}+\frac{968}{R^2}\right),
 \qquad a_N=\frac{(N^2-11)^2}{8}.
 \label{eq:hardy-shape}
\end{equation}
The sum contains the inverse squared extents along the nine axes.
We denote the dimensionless sum by $M=\sum_{j=1}^9s_j^{-1}$, taking it as infinite when any $s_j=0$. It equals 81 for an isotropic configuration and grows when any direction becomes narrow at fixed radius. The derivation, including the contribution
$968/R^2$, is given in Appendix~\ref{app:kinetic}; the bound holds for
wave functions with all fermion components included.

Confinement in the narrow transverse directions thus raises the kinetic energy. Increasing
$R$ can reduce this contribution, but at fixed $U$ it raises the bosonic
potential $UR^4/4$. To compare these contributions in a general
physical state, use a bounded real gauge-invariant weight $f$ with
bounded $\nabla f$ and $Rf^2$ as in Section~\ref{sec:model}.
For a normalized wave function $\psi$ of finite mean energy,
\eqref{eq:hardy-shape} and the Hamiltonian give
\begin{equation}
 \left\langle f^2\left(\frac{a_NM+968}{R^2}
                                  +\frac14UR^4\right)\right\rangle
 \le h[f\psi]+C_N\langle Rf^2\rangle.
 \label{eq:localized-shape}
\end{equation}
Only the total energy of $\psi$ needs to be finite; the justification
for using the kinetic bound on the weighted wave function is given
in Appendix~\ref{app:physical-localization}.

\begin{figure}[t]
 \centering
 \includegraphics[width=0.97\linewidth]{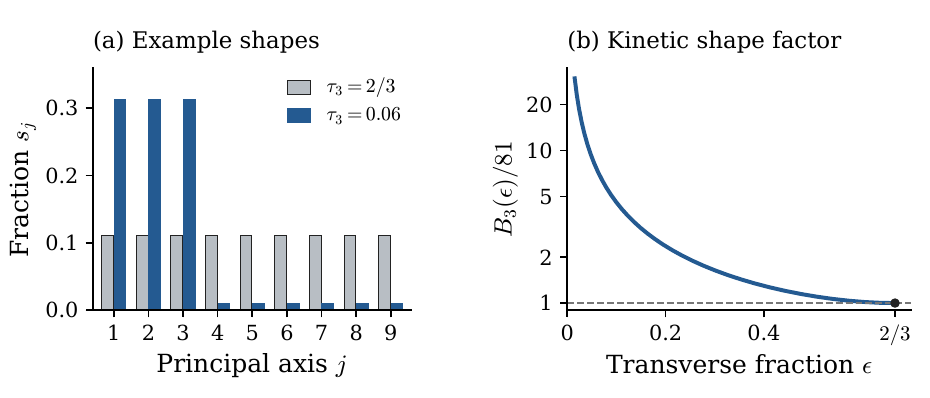}
 \caption{Spatial concentration and the kinetic bound. (a) Two
 illustrative sets of fractions $s_j$ at the same total radius:
 the isotropic choice $s_j=1/9$ and a concentrated choice with
 $s_1=s_2=s_3=0.94/3$ and $s_4=\cdots=s_9=0.01$.
 These are examples of spatial Gram eigenvalue fractions, not
 measured or calculated quantum probability distributions.
 (b) The exact lower bound $B_3(\epsilon)/81$ from
 \eqref{eq:shape-B-kappa}, normalized by the isotropic value of $M$.
 At fixed radius, the shape-dependent term in the kinetic lower
 bound grows as the allowed transverse fraction decreases.
 This is a bound on the kinetic energy, not its actual value.}
 \label{fig:shape-kinetic}
\end{figure}

Suppose that most of the squared extent lies along the first $k$
principal axes, with $1\le k\le8$. The sum of their fractions is
$1-\tau_k$, and the other $9-k$ fractions sum to $\tau_k$. Applying
the Cauchy--Schwarz inequality to the two groups separately gives
\begin{equation}
 M\ge\frac{k^2}{1-\tau_k}+\frac{(9-k)^2}{\tau_k}.
 \label{eq:shape-tail-algebra}
\end{equation}
This expression decreases as $\tau_k$ increases up to $(9-k)/9$.
Hence configurations with $\tau_k\le\epsilon$, where
$0<\epsilon\le(9-k)/9$, have $M\ge B_k(\epsilon)$, with
\begin{equation}
 B_k(\epsilon)=\frac{k^2}{1-\epsilon}
                   +\frac{(9-k)^2}{\epsilon}.
 \label{eq:shape-B-kappa}
\end{equation}
Figure~\ref{fig:shape-kinetic} illustrates the growth of this kinetic
factor for $k=3$. The principal axes refer to each configuration;
they need not have the same orientation throughout the state.

The fermionic energy can lower the energy by at most $C_NR$.
To remove this linear growth from the comparison, weight the wave
function by $1/\sqrt R$ at large $R$. Near the origin we keep the
weight finite: for a chosen radius $s>0$, let
\[
 f_s(R)=\begin{cases}
  1/\sqrt{s}, & R\le s,\\
  1/\sqrt{R}, & R>s.
 \end{cases}
\]
Then $Rf_s^2\le1$. Substituting this weight in
\eqref{eq:localized-shape} and controlling the energy required to
vary it gives, for any normalized physical density operator
$\varrho$ of finite mean energy $E$,
\[
 a_N\left\langle\frac{Mf_s^2}{R^2}\right\rangle_\varrho
 +\frac14\left\langle UR^4f_s^2\right\rangle_\varrho
 \le C_N+\frac{7744}{7743}\frac{E}{s}.
\]
The numerical factor $7744/7743$ accounts for the estimate of the
extra energy from the weight. The derivation is given in
Appendix~\ref{app:spatial-shape}, equation~\eqref{eq:clipped-shape};
no positive or inverse radial moment of the original state is
assumed.

\refstepcounter{theorem}\label{thm:shape-probabilities}
First consider the probability that a configuration has both a small
transverse fraction and a limited radius. Choose $s=L\rho_N$ with
$L>0$. Where $\tau_k\le\epsilon$ and $R\le s$, the kinetic term in
the last inequality is at least $a_NB_k(\epsilon)/s^3$. Integrating
over this region and using the reference scales in
\eqref{eq:scales} gives
\begin{equation}
 \int_{\substack{\tau_k\le\epsilon\\ R\le L\rho_N}}\dd x\,p_\varrho(x)
 \le\frac{c_D}{a_N}
          \frac{L^2\bigl(L+\frac{7744}{7743}e_N\bigr)}{B_k(\epsilon)}.
 \label{eq:shape-radius-probability}
\end{equation}
At bounded relative energy, a smaller transverse fraction reduces
the probability of finding the matrices within a fixed multiple of
the reference radius.

Next consider configurations with $\tau_k\le\epsilon$ and $NU\ge u$
for a fixed $u>0$, allowing any radius. For $R\le s$ the kinetic term
is at least $a_NB_k(\epsilon)/s^3$. For $R\ge s$, the sum of the
kinetic and bosonic terms is at least
$\sqrt{a_N B_k(\epsilon)u/N}$, by the same comparison of positive
energy contributions as in the preceding subsection. Choose the
splitting radius so that these two lower bounds coincide:
\begin{equation}
 r_{*,N}(\epsilon,u)
     =\left(\frac{a_NN B_k(\epsilon)}u\right)^{1/6},
 \qquad t_N(\epsilon,u)=\frac{r_{*,N}(\epsilon,u)}{\rho_N}.
 \label{eq:shape-balance-radius}
\end{equation}
This is a radius used in the estimate, not a prediction of the
physical size of the state. With $s=r_{*,N}(\epsilon,u)$, integration
over the configurations in question gives
\begin{equation}
 \int_{\substack{\tau_k\le\epsilon\\ NU\ge u}}\dd x\,p_\varrho(x)
 \le\frac{16N\sqrt{N^2-1}}
 {(N^2-11)\sqrt{uB_k(\epsilon)}}
       \left(1+\frac{7744}{7743}\frac{e_N}{t_N(\epsilon,u)}\right).
 \label{eq:shape-U-probability}
\end{equation}
Both probabilities are also at most one. These two estimates hold
for $N\ge4$ and arbitrary normalized physical density operators of
finite mean energy. The details are given in
Appendix~\ref{app:spatial-shape}.

\refstepcounter{theorem}\label{cor:bounded-energy-shape}
The consequences are particularly clear at large $N$. Consider a
sequence of physical density operators $\varrho_N$ with bounded
relative mean energy $e_N$, and suppose that $\tau_k$ tends to zero
in probability for a fixed $1\le k\le8$. At any fixed $\epsilon>0$
in the above range, the probability of $\tau_k>\epsilon$ then
vanishes at large $N$. On the complementary configurations, both
\eqref{eq:shape-radius-probability} and
\eqref{eq:shape-U-probability} become arbitrarily small as
$\epsilon$ is decreased, uniformly in $N\ge4$ for fixed $L,u$.
Taking $N\to\infty$ first and then $\epsilon\downarrow0$ gives
\begin{equation}
 \frac R{\rho_N}\longrightarrow\infty,
 \qquad NU\longrightarrow0
 \quad\text{in probability}.
 \label{eq:bounded-energy-shape-limit}
\end{equation}
The limiting arguments are given in Appendix~\ref{app:spatial-shape}.

Concentration along fewer than nine directions therefore requires
the total extent to exceed every fixed multiple of $\rho_N$ with
probability approaching one. At the same time the probability of
$NU\ge u$ vanishes for every fixed $u>0$. These are stronger
conclusions than those of the preceding two subsections, even
though the relative energy need only remain bounded rather than
tend to zero. The additional information comes from the assumed
spatial concentration, not from a dynamical selection of the number
of extended directions.

Table~\ref{tab:shape-summary} summarizes the distinct large-$N$ constraints.
\begin{table}[t]
 \centering
 \small
 \begin{tabular}{@{}lll@{}}
 \hline
 & General low-energy states & Concentrated shape \\
 \hline
 Energy condition & $e_N\to0$ & $e_N$ bounded \\
 Shape condition & None & $\tau_k\to0$ ($1\le k\le8$) \\
 Extent & $\int_{R\le a\rho_N}\dd x\,p_{\varrho_N}(x)\to0$ & $R/\rho_N\to\infty$ \\
 Noncommutativity & $\int_{NU\ge u}\dd x\,p_{\varrho_N}(x)\to0$ & $NU\to0$ \\
 \hline
 \end{tabular}
 \caption{Large-$N$ constraints from Section~\ref{sec:radial-noncomm}. Here $0<a<1$, $u>256/81$ and $1\le k\le8$ are fixed; the limits of random configuration observables are in probability. The shape condition in the last column is an assumption.}
 \label{tab:shape-summary}
\end{table}

The probability bounds alone do not determine expectation values:
rare configurations may still contribute substantially when the
values of observables grow with $N$. We examine this issue in the
next section.

\section{Expectation values and moment bounds}
\label{sec:weighted-and-limits}

Section~\ref{sec:radial-noncomm} constrains the probability of small
matrix configurations and of large relative noncommutativity. These
constraints do not by themselves determine expectation values. Even a
configuration of very small probability can contribute substantially
if the observable is large there. In particular, inverse powers of $R$
emphasize small configurations, whereas powers of $NU$ can emphasize
rare configurations with large commutators. We examine these two
possibilities and then derive additional bounds on expectation values.
In this way we examine how far the constraints on expectation values obtained for BPS states in the first paper extend to general low-energy states. The examples and weighted estimates below apply for $N\ge4$; the
bounds on the mean and root-mean-square radii apply for $N\ge2$.

\subsection{Contributions of rare configurations}
\label{sec:rare-configurations}

At fixed $N$, consider a normalized physical wave function which near
the origin behaves as
\[
 \psi(x)\propto R^{-(D-3)/2}\xi,
\]
where $\xi$ is a gauge-singlet fermionic vacuum. At large radius the
wave function is smoothly brought to zero. The radial probability
near zero is proportional to $R^{D-1}|\psi|^2\,\dd R\propto R^2\,\dd R$.
The radial integral of the squared gradient is finite there, since
its integrand is proportional to a constant. Nevertheless the
expectation of $R^{-3}$ contains the divergent integral
$\int_0^{r_0}\dd R/R$ for any sufficiently small $r_0>0$.
Appendix~\ref{app:moment-details} gives the normalized physical
state and verifies that its total mean energy is finite.

\begin{figure}[t]
 \centering
 \includegraphics[width=.85\textwidth]{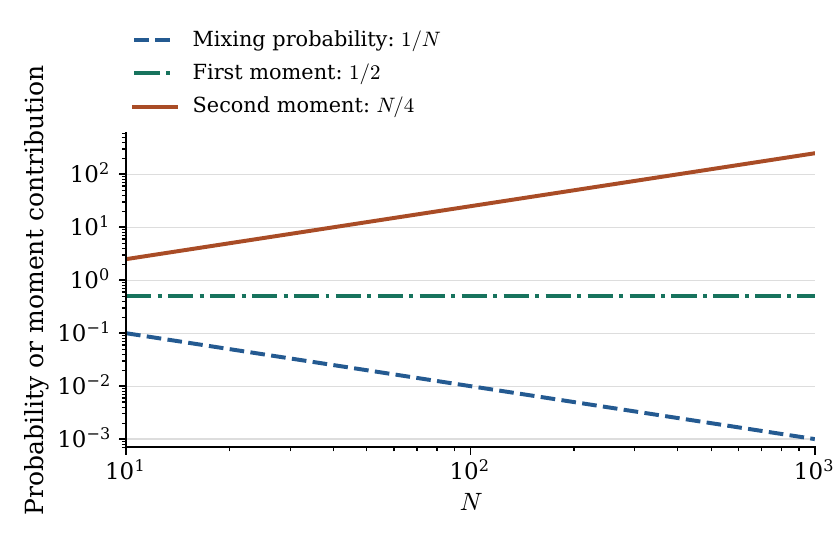}
 \caption{Illustration of the contribution of a component of weight
 $1/N$ with $U=1/2$. Its contributions to the first and second
 moments of $NU$ are $1/2$ and $N/4$, respectively, although its
 probability decreases. The curves show these algebraic expressions,
 not a computed wave packet or its full probability distribution.
 In the constructed packet the probability of $U>1/2$ tends to one,
 giving the asymptotic lower bound in \eqref{eq:hot-mixture-moment}.}
 \label{fig:rare-moments}
\end{figure}

A different effect occurs at large $N$. Suppose a sequence of physical
density operators $\sigma_N$ satisfies
\[
 \frac{\Tr(\sigma_N h_N)}{\mathcal E_N}\longrightarrow0,
 \qquad \tau_k\longrightarrow0\quad\text{in probability}
\]
for a fixed $1\le k\le8$. Mix in a normalized physical wave packet
$\psi_N^{\rm hot}$ with probability $1/N$:
\[
 \varrho_N=\left(1-\frac1N\right)\sigma_N+
       \frac1N|\psi_N^{\rm hot}\rangle\langle\psi_N^{\rm hot}|.
\]
Appendix~\ref{app:moment-details} constructs such a packet for which
$U>1/2$ with probability tending to one, and whose mean energy is
bounded by a constant times $N^{8/3}$. Its contribution to the
relative mean energy of the mixture is thus bounded by a constant
times $N^{-2/3}$. Both the low-energy limit and the concentration in
$k$ directions are preserved, since the mixing probability tends to
zero. But the factor $N^p$ in $(NU)^p$ compensates for the small
mixing probability. For every fixed $p\ge1$, the contribution of
this packet alone gives
\begin{equation}
 \langle(NU)^p\rangle_{\varrho_N}\ge
 \frac{N^{p-1}}{2^p}
       \int_{U>1/2}\dd x\,|\psi_N^{\rm hot}(x)|^2 .
 \label{eq:hot-mixture-moment}
\end{equation}
The integral on the right tends to one. In particular, the first
moment has a lower limit of at least $1/2$, and every fixed moment
of order $p>1$ diverges. Figure~\ref{fig:rare-moments} illustrates
why a decreasing probability need not imply a decreasing moment.

The starting states $\sigma_N$ exist: the reference states constructed
in Subsection~\ref{subsec:weyl-shape}, after smoothly restricting the wave
functions to a finite region and normalizing them, have relative mean
energy bounded by a constant times $N^{-19/18}\log(4N)$ and
$\langle\tau_1\rangle$ bounded by a constant times
$N^{-19/12}/\sqrt{\log(4N)}$. Both bounds tend to zero; since
$\tau_k\le\tau_1$, they apply for each fixed $k$. The same construction
also works with any additional potential satisfying
\eqref{eq:weyl-wall}, introduced in Section~\ref{subsec:weyl-physical}: its relative mean energy, including the scalar
potential, still tends to zero. No equilibrium assumption or entropy
estimate is needed for this mixture.

Consequently, to infer the behavior of an expectation value from the
probability bounds, one must also control the contribution of large
$NU$. The bound $NU\le2N$ does not suffice because it grows with $N$.
If a moment of order strictly greater than a fixed $p>0$ has an upper
bound independent of $N$, then $NU\to0$ in probability implies
$\langle(NU)^p\rangle\to0$ (Appendix~\ref{app:moment-details}).
The BPS condition supplied fixed-moment bounds in the first paper;
finite mean energy alone permits the rare components described here.

\subsection{Weighted supercharges and inverse powers of the radius}
\label{sec:weighted-inverse}

The expectation $\langle R^{-3}\rangle$ is particularly sensitive to
small matrix configurations. It can diverge even when the probability
near the origin is small, as the preceding example shows. Conversely,
if it is finite, the probability of $R\le r$ is at most
$r^3\langle R^{-3}\rangle$ for every $r>0$, since $R^{-3}\ge r^{-3}$
in that region. The inverse
cube also arises naturally in comparing the spatial shape and the
commutator interaction. In \eqref{eq:localized-shape}, the kinetic
contribution contains $a_NM/R^2$, the bosonic potential is $UR^4/4$,
and the magnitude of the negative fermionic contribution is bounded
by $C_NR$. Multiplying the wave function by $1/\sqrt R$ removes the
linear growth of this last bound and gives the respective expressions
$a_NM/R^3$, $UR^3/4$ and $C_N$. Controlling the resulting expectations
allows us to relate the small-radius distribution, spatial shape and
noncommutativity in the same inequality. We use bounded weights near
the origin before taking this limit (Appendix~\ref{app:weighted-supercharges}).

Weighted supercharges have also been used to bound the ground-space overlap of non-BPS trial states in the $SU(2)$ Spin(9)-singlet sector \cite[Appendix~B]{MSY2026}. The inverse radial weight used here controls inverse-radius moments, spatial shape and noncommutativity for general physical states.

For a BPS wave function $\Omega$, $Q_\alpha\Omega=0$. For a general
state the product rule in Section~\ref{sec:model} gives, away from the origin,
\[
 Q_\alpha\left(\frac{\psi}{\sqrt R}\right)
 =\frac{Q_\alpha\psi}{\sqrt R}
 -\ii C_\alpha\left(\nabla\frac1{\sqrt R}\right)\psi.
\]
Finite mean energy controls $\int\dd x\,|Q_\alpha\psi|^2$, but
need not control its integral weighted by $1/R$. This is why an
additional condition is needed beyond finite mean energy. For a
physical density operator $\varrho=\sum_j p_j|\psi_j\rangle\langle\psi_j|$
we use the abbreviation
\begin{equation}
 I[\varrho]=\frac1{16}\sum_{\alpha=1}^{16}\sum_j p_j
       \int\dd x\,\frac{|(Q_\alpha\psi_j)(x)|^2}{R(x)}.
 \label{eq:weighted-defect-definition}
\end{equation}
For a pure state $I[\psi]$ is the same expression with just that wave
function and unit weight. All fermion components are included in the
squared amplitude. The unweighted norms of the sixteen supercharges
are equal, but this need not hold with the radial weight; we therefore
average over all sixteen. The sum of weighted integrals may be infinite; its value is independent
of the decomposition of $\varrho$ (Appendix~\ref{app:weighted-supercharges}).

For $N\ge4$, suppose that the physical density operator has finite
mean energy and that $I[\varrho]$ is finite. The calculation in
Appendix~\ref{app:weighted-supercharges} establishes finiteness of
$\langle R^{-3}\rangle_\varrho$ before removing the cutoff, and gives
\begin{align}
 &a_N\left\langle\frac M{R^3}\right\rangle_\varrho
 +\frac14\langle UR^3\rangle_\varrho
 +\frac{7743}{8}\langle R^{-3}\rangle_\varrho\notag\\
 &\qquad\le C_N+I[\varrho]
                +\sqrt{\frac{I[\varrho]\langle R^{-3}\rangle_\varrho}2}.
 \label{eq:weighted-mixed-sharp}
\end{align}
All terms are finite. The last two terms on the right arise because
the supercharges do not annihilate a general state. For a BPS density
operator both vanish, recovering the BPS inequality. The singular
state in the preceding subsection, in contrast, has infinite weighted
norm for each supercharge.

Appendix~\ref{app:weighted-supercharges} also gives a family of bounds,
\eqref{eq:weighted-mixed-young},
with an adjustable coefficient of $\langle R^{-3}\rangle_\varrho$.
If we focus on the relation between shape and noncommutativity alone,
we obtain the simpler bound
\begin{equation}
 a_N\left\langle\frac M{R^3}\right\rangle_\varrho
 +\frac14\langle UR^3\rangle_\varrho
 \le C_N+\frac{7744}{7743}I[\varrho].
 \label{eq:weighted-mixed-spent}
\end{equation}
Thus the extra condition on the supercharges constrains inverse-radius
expectations and relates confinement along narrow directions to the
commutator interaction. It is not implied by the low mean energy
alone.

\subsection{Lower bounds on matrix extent}
\label{sec:full-extent}

For comparison with gravitational size scales and earlier estimates of D0-brane width \cite{Polchinski,LinBootstrap}, we derive bounds on the mean and root-mean-square matrix extents. The finite-energy bounds in ref.~\cite{LinBootstrap} use stationary virial identities, whereas the estimates below also apply to nonstationary states. The mean and root-mean-square values of the full matrix radius
$R/\sqrt N$ are
\[
 R_{\rm av}=\frac{\langle R\rangle}{\sqrt N},\qquad
 R_{\rm rms}=\sqrt{\frac{\langle R^2\rangle}{N}}.
\]
We consider each only when the corresponding moment is finite.

Finiteness of either radius implies a finite first radius moment.
Together with finite mean energy, this ensures that the kinetic and
bosonic energies are separately finite (Appendix~\ref{app:width-energy}).
Since the bosonic potential is nonnegative, the mean energy satisfies
$E\ge K_\varrho-C_N\langle R\rangle$, where $K_\varrho=\Tr(\varrho(-\Delta/2))$ is the mean kinetic energy. For the mean radius, the radial kinetic bound gives
\[
 K_\varrho\ge c_D\langle R^{-2}\rangle
                 \ge\frac{c_D}{\langle R\rangle^2}.
\]
For the root-mean-square radius, the uncertainty relation in all $D$
coordinates gives $K_\varrho\langle R^2\rangle\ge D^2/8$, and
$\langle R\rangle\le\sqrt{\langle R^2\rangle}$ bounds the fermionic
contribution. Combining these with the mean energy inequality yields,
for every $N\ge2$ and every physical density operator of finite mean
energy,
\begin{align}
 E&\ge\frac{(9d-2)^2}{8N R_{\rm av}^2}
                     -4N\sqrt{2d}\,R_{\rm av},
                    &&R_{\rm av}<\infty,\label{eq:full-radius-L1}\\
 E&\ge\frac{81d^2}{8N R_{\rm rms}^2}
                     -4N\sqrt{2d}\,R_{\rm rms},
                    &&R_{\rm rms}<\infty.\label{eq:full-radius-L2}
\end{align}
No stationarity, BPS condition, or rotational invariance is assumed.

As an illustration, we consider a scale below the reference matrix extent rather than a gravitational horizon radius. If either finite radius is at most $\ell N^{2/9}$ for fixed $\ell>0$,
the weaker of the two bounds already gives
\[
 E\ge\frac{(9d-2)^2}{8\ell^2 N^{13/9}}
              -4\ell N^{11/9}\sqrt{2d}.
\]
At large $N$ the positive term is proportional to $N^{23/9}$ with
coefficient $81/(8\ell^2)$, and the magnitude of the negative term
is proportional to $N^{20/9}$ with coefficient $4\sqrt2\ell$.
The kinetic term dominates, so such a radius is incompatible with
$e_N\to0$. The two terms in the radius bounds balance on the scale
$N^{1/3}$. More precisely, when $e_N\to0$, for every fixed positive
number $c$ satisfying
\begin{equation}
 c<\left(\frac{81}{32\sqrt2}\right)^{1/3}=1.2141528\ldots,
 \label{eq:full-radius-limiting-coefficient}
\end{equation}
 each of $R_{\rm av}/N^{1/3}$ and $R_{\rm rms}/N^{1/3}$ (when the
respective moment is finite) is greater than $c$ for sufficiently
large $N$.

The radius bounds and the small-extent probability bound in
Section~\ref{sec:radial-noncomm} thus identify the same necessary
scale $N^{1/3}$, but they answer different questions. The radius
bounds constrain finite moments, whereas the probability bound
excludes small configurations without assuming a finite radius
moment. Both concern the full matrix radius; relating it to a radius
in an emergent gravitational geometry requires additional physical input.

\section{Extended low-energy states}
\label{sec:weyl-trials}

To understand gravitational binding, we must also determine which spatial shapes and internal multiplicities can coexist with low energy. Beyond the general constraints above, we therefore construct physical wave functions and control their energy, geometry and internal multiplicity together. We first
use a line-shaped family for which explicit large-$N$ rates can be obtained,
and then treat prescribed general shapes in the undeformed model. The
line construction uses a wave packet in a commuting valley: the eigenvalues
of $x_9$ are spread along the ninth direction, while the other eight
matrices fluctuate around the diagonal configuration.

Extended low-energy states are already known from the continuous
spectrum \cite{DWLN}, and recent work studies finite-rank scattering
channels \cite{Qi2026}. Related multi-block trial states describe continuous
spectral branches under assumptions on normalizable block eigenstates
\cite{Michishita2013}. For the line geometry we construct a family of
orthogonal physical states with the same matrix-coordinate distribution
and the same mean energy, controlled as $N$ grows. The common mean-energy bound for all normalized
superpositions implies $e_N\to0$.
Its relation to the gravitational transition scale is discussed in
Section~\ref{sec:discussion}.

\subsection{Physical states and energy estimates}
\label{subsec:weyl-physical}

The bosonic potential vanishes when the nine matrices commute. A
quantum wave function spread along such configurations must nevertheless
include fluctuations of the off-diagonal matrix elements. We follow the
construction of commuting-valley wave packets and oscillator states in
ref.~\cite{DWLN}. Appendix~\ref{app:weyl-construction} gives the full
reconstruction of the physical wave functions and the energy estimates
uniform in $N$; here we describe the state and the physical origin of
its energy.

\begin{figure}[t]
 \centering
 \includegraphics[width=.9\linewidth]{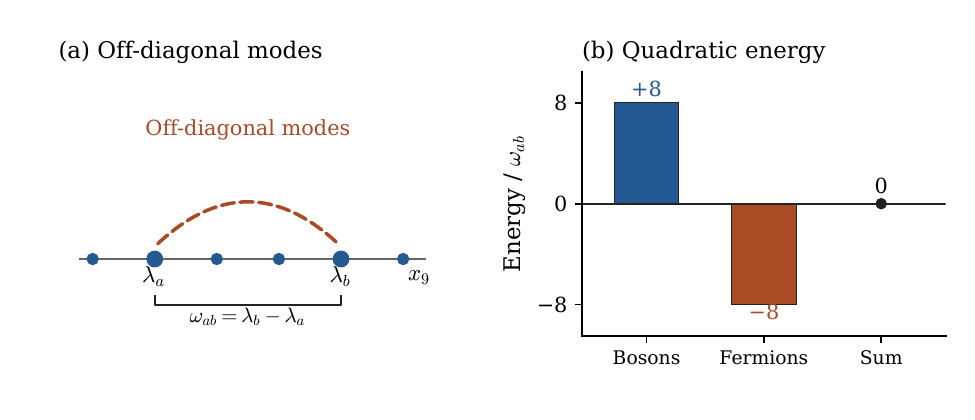}
 \caption{(a) Schematic diagonal background along the ninth direction and the off-diagonal modes joining a pair of eigenvalues. (b) For each pair, the sixteen real bosonic oscillators contribute $8\omega_{ab}$, and the filled fermion modes contribute $-8\omega_{ab}$. The cancellation concerns the quadratic Hamiltonian, not the full energy of the wave packet.}
 \label{fig:oscillator-cancellation}
\end{figure}

Diagonalize $x_9=v\Lambda v^\dagger$, with $v\in SU(N)$, $\Lambda=\operatorname{diag}(\lambda_1,\ldots,\lambda_N)$ and ordered eigenvalues $\lambda_1<\cdots<\lambda_N$
and $\sum_a\lambda_a=0$. Here $\lambda_a$ are eigenvalues, not the
't Hooft coupling $\lambda$. In this basis the other eight matrices are
$\widetilde{x}_i=v^\dagger x_i v=Z_i+Y_i$ ($i=1,\ldots,8$), where $Z_i$ and $Y_i$ are their
diagonal and off-diagonal parts. In this section $a,b=1,\ldots,N$ label
the eigenvalues. Choose a normalized real smooth wave packet $f(\lambda)$
which vanishes outside a finite region away from eigenvalue collisions,
and a Gaussian of width $\sigma$ for the transverse diagonal coordinates.
For a pair $a<b$, the quadratic bosonic Hamiltonian for the off-diagonal
entries contains sixteen real harmonic oscillators of frequency
$\omega_{ab}=\lambda_b-\lambda_a$. Their ground-state energy is
$16\omega_{ab}/2=8\omega_{ab}$. Occupying the off-diagonal fermion modes
of negative energy in this diagonal background gives $-8\omega_{ab}$,
cancelling the quadratic contribution exactly (figure~\ref{fig:oscillator-cancellation}).
The diagonal fermion modes (the Cartan components in this basis) remain free.

The wave function in the eigenvector frame can therefore be written as
\[
 \Phi_\eta=f(\lambda)\,\zeta_\sigma(Z)\,\Omega_\lambda(Y)
                         (\xi_{\mathrm R}\otimes\eta).
\]
The normalized Gaussian factors are
\[
 \zeta_\sigma(Z)=(\pi\sigma^2)^{-2(N-1)}
 e^{-\sum_{i=1}^8\Tr Z_i^2/(2\sigma^2)},\qquad
 \Omega_\lambda(Y)=\prod_{a<b}(\omega_{ab}/\pi)^4
 e^{-\sum_{a<b}\omega_{ab}|y_{ab}|^2/2}.
\]
Here $y_{ab}$ collects the sixteen real off-diagonal coordinates of the pair $a<b$, normalized by $\sum_i\Tr Y_i^2=\sum_{a<b}|y_{ab}|^2$. The state $\xi_{\mathrm R}$ fills the negative-energy off-diagonal fermion modes, and $\eta$ is any unit vector of the diagonal fermions. The filled modes have cancelling charges under the remaining diagonal gauge transformations and the diagonal modes are neutral. Thus all choices of $\eta$ satisfy the residual Gauss constraint.
The remaining Yukawa terms are odd in one of the transverse matrices and
integrate to zero between any two such fermion states.

To restore the original matrix coordinates, let $u_F(v)$ be the unitary action of $v$ on the fermion space and $\mathcal V(\lambda)=\prod_{a<b}\omega_{ab}$. The change of variables gives the measure $\dd x=C_{\mathrm W,N}\mathcal V^2\dd\lambda\,\dd Z\,\dd Y\,\dd\mu$, where $C_{\mathrm W,N}$ is a measure normalization constant, $\dd\mu$ is normalized invariant measure on the eigenvector frame modulo diagonal transformations, and the remaining measures are flat. The physical wave function is
\[
 (\mathcal U_N\Phi)(x)=C_{\mathrm W,N}^{-1/2}\mathcal V(\lambda)^{-1}u_F(v)\Phi(\lambda,Z,Y).
\]
The factor $\mathcal V^{-1}$ cancels the eigenvalue Jacobian in the norm, so the inner product is preserved and the full Gauss constraint is satisfied. No kinetic degrees of freedom are discarded.

As a supplementary infrared test, we also show that the same wave functions work with an additional scalar potential. For a fixed $\ell>0$, allow any nonnegative measurable
gauge-invariant scalar potential $W_N$ satisfying
\begin{equation}
 0\le W_N(x)\le\frac{R^2}{\ell^2N^{13/9}}.
 \label{eq:weyl-wall}
\end{equation}
The undeformed Hamiltonian, $W_N=0$, is our main case. For nonzero $W_N$
the Hamiltonian $h_{N,W}$ is obtained by adding this potential to $h_N$,
with mean energy
\[
 h_W[\psi]=h[\psi]+\int\dd x\,W_N(x)|\psi(x)|^2.
\]
The bound requires neither a positive lower bound nor confinement.
The Hamiltonian is defined by this nonnegative energy form, as explained
in Appendix~\ref{app:weyl-construction}.

After the quadratic cancellation, the remaining energy consists of the kinetic energy of the eigenvalues and transverse diagonal entries, the variation of oscillator widths, the rotation of the eigenvector frame (including the fermions), and the transverse quartic interaction. Appendix~\ref{app:weyl-construction} derives the full kinetic form \eqref{eq:weyl-full-kinetic} and exact mean energy \eqref{eq:weyl-exact-compression}, retaining all inverse-gap terms. Crucially, the full mean energy, not just the quadratic contribution, is independent of the diagonal fermion state. This is what allows us to vary the internal state without changing the spatial distribution or mean energy.

\subsection{Spatial shape and state multiplicity}
\label{subsec:weyl-shape}

We now choose the extent of the wave packet. Let each adjacent eigenvalue
gap lie between $s$ and $2s$, where $s$ is a distance in matrix coordinates,
not one of the shape fractions $s_j$. The separation of eigenvalues $a$ and
$b$ then lies between $(b-a)s$ and $2(b-a)s$. The normalized diagonal
extent is of order $Ns$. Set the transverse Gaussian width to $\sigma^2=s^{-1}$.
The leading inverse-gap contribution to the energy is bounded by a constant
times $N\log^2(4N)/s^2$ for the chosen packets.

\begin{figure}[t]
 \centering
 \includegraphics[width=.9\linewidth]{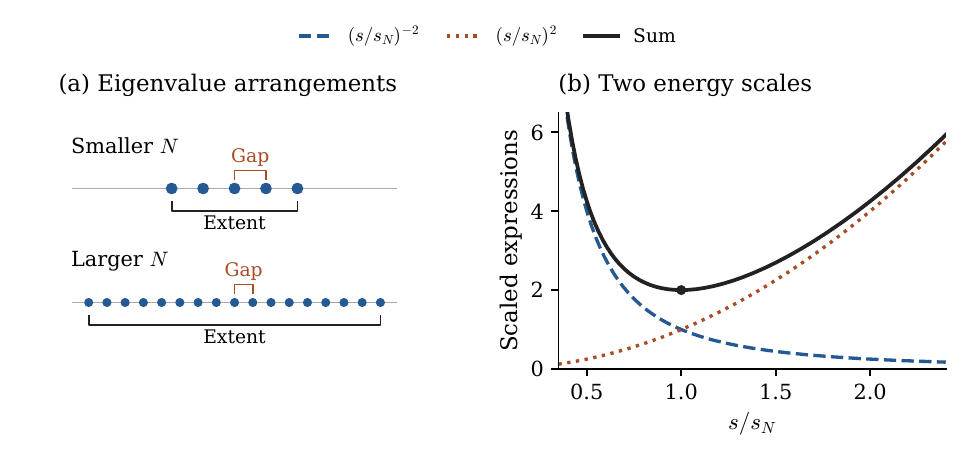}
 \caption{(a) Schematic eigenvalue arrangements: increasing $N$ can increase the longitudinal extent while decreasing adjacent gaps. The positions are illustrative, not a calculated wave packet. (b) The two expressions $N\log^2(4N)/s^2$ and $s^2N^{14/9}$, divided by $N^{23/18}\log(4N)$, are $(s/s_N)^{-2}$ and $(s/s_N)^2$. Their common scale motivates (\ref{eq:weyl-parameters}); unknown coefficients and other contributions are not shown. This is not the full energy or its minimum.}
 \label{fig:gap-scales}
\end{figure}

The optional potential obeys $W_N\le (R/\sqrt N)^2/L_w^2$, where $L_w=\ell N^{2/9}$ is chosen with reference to the inverse-temperature scale $\beta q\sim N^{2/9}$ at the gravitational transition, $\beta=T_{\mathrm{phys}}^{-1}$ and $T_{\mathrm{phys}}$ the physical temperature \cite{DiasSantos}. This is an infrared test, not a thermal derivation or a gravitational radius. Its contribution from the longitudinal extent is bounded by a constant times $s^2N^{14/9}$. Balancing the two energy scales gives
\begin{equation}
 s_N=N^{-5/36}\sqrt{\log(4N)},\qquad \sigma_N^2=s_N^{-1}.
 \label{eq:weyl-parameters}
\end{equation}
The gaps shrink but the total extent $Ns_N$ grows (figure~\ref{fig:gap-scales}). This is a convenient common choice, including for $W_N=0$, not an energy optimization. The estimates retain all inverse-gap contributions and do not assume heavy oscillators.

A common smooth radial cutoff makes the support finite. Its squared norm for unit $\eta$ is at least $1/2$ and independent of $\eta$, so normalization preserves the inner products. The cutoff energy is included in the bounds (Appendix~\ref{app:weyl-construction}).

The traceless diagonal part of an $SU(N)$ matrix has $N-1$ independent
components. There are therefore $16(N-1)$ real diagonal fermions,
equivalently $8(N-1)$ complex modes. Each complex mode can be empty or
occupied. Since every choice satisfies the residual gauge constraint,
there are
\refstepcounter{theorem}\label{thm:weyl-trial-subspace}
\begin{equation}
 d_{\mathrm C,N}=2^{8(N-1)}
 \label{eq:weyl-trial-isometry}
\end{equation}
independent orthogonal fermion states. Both fermion parities are included;
restricting to a single parity halves this count. Let $\Psi_A(x)$,
$A=1,\ldots,d_{\mathrm C,N}$, denote the normalized physical wave functions
constructed from an orthonormal basis of these states. The common spatial
factor and the norm-preserving rotation of the fermions ensure that their
inner products are $\langle\Psi_A|\Psi_B\rangle=\delta_{AB}$. The same
coordinate probability density occurs for every normalized superposition
of them and every mixture in their span. Write $\mathcal F_{\mathrm C,N}$ for the diagonal fermion space and $\mathcal T_N\eta$ for the normalized physical wave function constructed from an internal vector $\eta$. This linear map preserves inner products.

For each fixed $\ell>0$ and any potential satisfying (\ref{eq:weyl-wall}),
there are positive constants $c,C,C_\ell$ independent of $N\ge2$ for which
all these wave functions and their superpositions are smooth, vanish
outside a finite region and have the same radial support bounds:
\begin{equation}
 cN^{31/36}\sqrt{\log(4N)}
 \le \frac R{\sqrt N}
 \le CN^{31/36}\sqrt{\log(4N)}.
 \label{eq:weyl-support}
\end{equation}
For every normalized superposition $\Psi$ of these states the mean energy is
\begin{equation}
 h_W[\Psi]\le\overline E_N,
 \qquad \overline E_N=C_\ell N^{23/18}\log(4N).
 \label{eq:weyl-subspace-energy}
\end{equation}
The ratio $\overline E_N/\mathcal E_N$ tends to zero. The mean fraction of
squared extent outside the leading principal direction obeys
\begin{equation}
 \langle\tau_1\rangle_{\Psi}
 \le\frac{C N^{-19/12}}{\sqrt{\log(4N)}}.
 \label{eq:weyl-shape}
\end{equation}
These estimates include the radial weight and hold for every state in
the constructed space, not merely for a particular fermion occupation.

The equal mixture of the orthogonal physical states is
\begin{equation}
 \varrho_N=\frac1{d_{\mathrm C,N}}\sum_{A=1}^{d_{\mathrm C,N}}
                     |\Psi_A\rangle\langle\Psi_A|.
 \label{eq:weyl-density}
\end{equation}
Its entropy is $S(\varrho_N)=-\Tr(\varrho_N\log\varrho_N)=8(N-1)\log2$, with Boltzmann constant set to one.

In fact the mean energies are exactly the same. The matrix elements of the
Hamiltonian between the orthonormal wave functions (understood through its
energy form if necessary) satisfy
\begin{equation}
 \langle\Psi_A|h_{N,W}|\Psi_B\rangle
 =\epsilon_{N,W}\delta_{AB},\qquad
 0\le\epsilon_{N,W}\le\overline E_N.
 \label{eq:weyl-common-mean-energy}
\end{equation}
All normalized superpositions and mixtures consequently have the same mean energy (they need not be energy eigenstates). Their entropy can range from zero to $8(N-1)\log2$ without changing the mean energy or coordinate probability distribution. The commuting-valley construction and its free Cartan polarizations originate in ref.~\cite{DWLN}; a polarization-independent vacuum compression of the full two-body Hamiltonian also follows from ref.~\cite{PlefkaWaldron1998}, eqs.~(4.13)--(4.14). Here we make the finite-separation compression explicit for this $SU(N)$ family and combine it with simultaneous estimates, uniform in $N$, for its geometry, energy and internal multiplicity. This internal entropy is not a thermal or bound-state entropy. The auxiliary state-count and purity estimates are given in Appendix~\ref{app:weyl-construction}. These states also supply the starting states of Subsection~\ref{sec:rare-configurations}.

\subsection{Probe geometry and low-energy spectral restriction}
\label{subsec:weyl-probe-geometry}

The full matrix extent includes off-diagonal quantum fluctuations. To examine the geometry of the constructed states in physical space, we use the fermion mass measured by a static D0-brane probe at $y\in\mathbb R^9$.
At fixed background matrices, the fermions joining the probe to the system
have the quadratic mass matrix \cite{BerensteinDzienkowski2012,BerensteinDzienkowski2013}
\begin{equation}
 D_y(x)=\sum_{i=1}^9\Gamma_i\otimes(x_i-y_iI_N).
 \label{eq:probe-dirac-definition}
\end{equation}
Here $I_N$ is the $N$-dimensional identity and the gamma matrices act on the probe spinor.
We denote by $m_D(y;x)$ the absolute value of the eigenvalue of $D_y$
closest to zero. Gauge transformations conjugate the matrix, so this quantity
is a gauge-invariant function of the configuration. For commuting matrices
with simultaneous eigenvalues $r_a\in\mathbb R^9$, it is the ordinary distance from $y$ to the nearest point $r_a$.

For noncommuting matrices the square of the mass matrix has an additional
spin-dependent term:
\begin{equation}
 D_y^2=I_{16}\otimes\sum_i(x_i-y_iI_N)^2+\Sigma,
 \qquad
 \Sigma:=\frac12\sum_{i,j}\Gamma_{ij}\otimes[x_i,x_j].
 \label{eq:probe-square}
\end{equation}
Squaring this correction and tracing over the spinor and color indices gives
\begin{equation}
 \frac{\Tr_{16N}\Sigma^2}{16N}
       =\frac{NU}{2}\left(\frac{R^2}{N}\right)^2.
 \label{eq:probe-relative-commutator}
\end{equation}
Thus $NU$ controls the spinor-and-color average of the squared correction,
when measured in units of $(R/\sqrt N)^4$.
The distance measured by the probe instead depends on the eigenvalue
closest to zero, so a separate estimate is needed.

\begin{figure}[t]
 \centering
 \includegraphics[width=.9\linewidth]{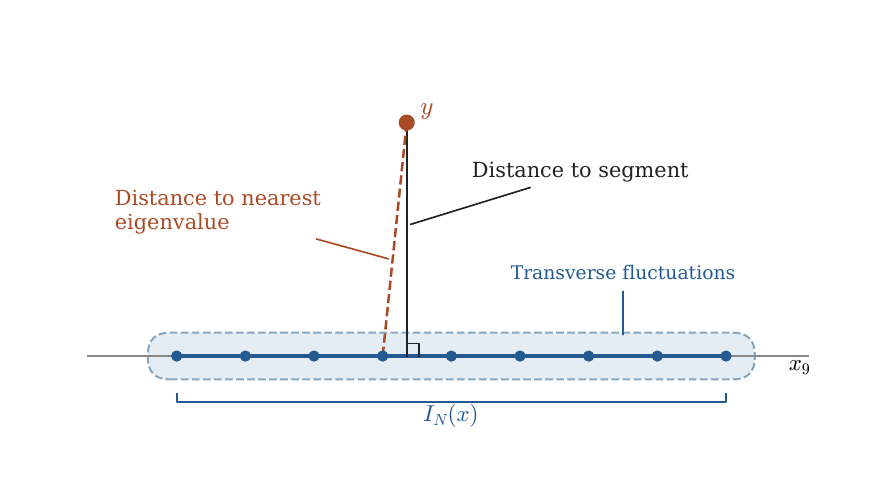}
 \caption{Schematic comparison of distances from a static probe at $y$ to a line segment $I_N$ and to the nearest eigenvalue on that segment. The blue points represent eigenvalues of $x_9$; the pale region symbolizes transverse matrix fluctuations, not a measured spatial boundary or a probability distribution. The actual mass measurement also includes the other eight matrices, whose contribution is bounded in the text.}
 \label{fig:probe-segment}
\end{figure}

First retain only $x_9$ from the background matrices in the probe mass
matrix, keeping all components of the probe position $y$. Its smallest
absolute eigenvalue is the distance to the nearest eigenvalue on the ninth
axis. The adjacent gaps are between $s_N$ and $2s_N$, so the eigenvalues
approximate the configuration-dependent line segment
\[
 I_N(x)=[\lambda_1(x_9),\lambda_N(x_9)]e_9.
\]
Here $e_9$ is the ninth-axis unit vector. The discrete nearest-point distance differs from the segment distance by at most $s_N$. The other eight matrices contribute an additional error controlled by their transverse extent (figure~\ref{fig:probe-segment}).

For every normalized superposition of the constructed wave functions,
and every mixture of them, the calculation in Appendix~\ref{app:probe-geometry}
gives
\refstepcounter{theorem}\label{cor:weyl-probe-geometry}
\begin{align}
 \langle NU\rangle&\le\frac{C N^{-19/12}}{[\log(4N)]^{3/2}},
 \label{eq:weyl-probe-NU}\\
 \left\langle\left[
  \sup_{y\in\mathbb R^9}
  \frac{|m_D(y;x)-\operatorname{dist}(y,I_N(x))|}{Ns_N}
 \right]^2\right\rangle
 &\le\frac{C' N^{-7/12}}{\sqrt{\log(4N)}}.
 \label{eq:weyl-probe-distance}
\end{align}
Here $\operatorname{dist}(y,I_N)$ is the ordinary distance from $y$ to the
segment; the supremum denotes the largest relative error over all probe
positions, taken before its squared expectation. The positive
constants $C,C'$ are independent of $N$ and the state. Both bounds tend
to zero. Since the coordinate density is identical for every internal
state, so is the probability distribution of the static probe profile.
The probe thus measures a line-segment geometry on the growing length
scale $Ns_N$, including the effects of transverse quantum fluctuations
and the common radial restriction. The normalized endpoints also
concentrate about fixed values: their root-mean-square deviations on
the scale $Ns_N$ are bounded by a constant times $N^{-1/2}$
(Appendix~\ref{app:probe-geometry}). The estimate does not resolve regions
of small absolute mass at a fixed length scale.

To restrict the entire energy distribution rather than only its mean, let
\[
 \Pi_N=\mathbf1_{[0,\Lambda_N]}(h_{N,W}),\qquad
 \Lambda_N=N^\kappa\overline E_N,\quad 0<\kappa<19/18,
\]
where $\Pi_N$ is the spectral projection and $\kappa$ is fixed. The removed probability is at most $N^{-\kappa}$ for every original normalized superposition, while $\Lambda_N/\mathcal E_N\to0$. Define the common orthonormalization by
\[
 B_N=\mathcal T_N^\dagger\Pi_N\mathcal T_N,\qquad
 \widetilde{\mathcal T}_N=\Pi_N\mathcal T_N B_N^{-1/2}.
\]
Since $B_N\ge(1-N^{-\kappa})I$, the latter map preserves inner products, hence the dimension $2^{8(N-1)}$ and the entropy of every corresponding mixture. Probabilities of any coordinate event change by at most $N^{-\kappa/2}$; in particular the probability outside the original radial support is at most $N^{-\kappa}$. The probe geometry therefore persists in probability. The projected mean energy is at most $\overline E_N/(1-N^{-\kappa})$. The exact common mean energy and coordinate density, and the expectations of unbounded observables, need not be preserved. The construction is not conditioning a mixture on a measured energy. The proof is in Appendix~\ref{app:probe-geometry}.

\subsection{States below the gravitational transition scale}
\label{subsec:weyl-below-transition}

For $W_N=0$, larger eigenvalue gaps and an independently chosen transverse width allow a stronger energy bound. The construction is unchanged; the independent-width estimates are derived in Appendix~\ref{subsec:weyl-undeformed-width}.

A simple choice is $s=N$ and $\sigma^2=N^{1/2}$. For fixed packet and
radial profiles, all normalized superpositions in the resulting
$2^{8(N-1)}$-dimensional space obey
\begin{equation}
 E\le\overline E_N^{(0)}=C N^{1/2}\log(4N),\qquad
 cN^2\le\frac R{\sqrt N}\le C'N^2
 \quad\hbox{on the support}.
 \label{eq:wzero-main-bounds}
\end{equation}
Their mean energy and coordinate density are exactly common to the
whole family. The mean fraction of transverse extent is bounded by
$C N^{-7/2}$, and $\langle NU\rangle\le C N^{-5}$. The root-mean-square
probe error, taken uniformly over the probe position and divided by
$N^2$, is at most $C/N$. On this relative scale the segment endpoints
concentrate at $-\mu/2$ and $\mu/2$, where $\mu$ is the mean
adjacent gap in units of $s$ before the radial restriction.
The gaps themselves grow with $N$,
so this segment is resolved relative to its total length.

To obtain a statement about the complete energy distribution, retain
only energies from zero to $\Lambda_N^{(0)}=N^{2/3}$ and apply the common
orthonormalization described above. The probability removed from any
original superposition is at most
\begin{equation}
 \delta_N^{(0)}=\frac{\overline E_N^{(0)}}{\Lambda_N^{(0)}}
       =C N^{-1/6}\log(4N)\longrightarrow0,
 \qquad
 \frac{\Lambda_N^{(0)}}{N^{7/9}}=N^{-1/9}\longrightarrow0.
 \label{eq:wzero-main-spectral}
\end{equation}
For sufficiently large $N$, this gives $2^{8(N-1)}$ orthogonal
physical wave functions with all energy components below the
transition scale. The equal mixture has exactly
$S=8(N-1)\log2$. The probability outside the original radial region
is at most $\delta_N^{(0)}$, and the shape, endpoint and relative probe
limits persist in probability. The projected mean energies are at
most $\overline E_N^{(0)}/(1-\delta_N^{(0)})$. The energy interval starts
at zero; the construction does not place these states in a narrow
interval around the transition, nor does it make their span an energy
eigenspace. The precise projection argument, including its uniformity
over internal mixtures, is given in Appendix~\ref{app:probe-geometry}.

These wave packets also clarify the relation to the BPS bounds.
Before the energy restriction their weighted supercharge quantity
satisfies $I\le C N^{-2}\log(4N)$, so they meet the additional
hypothesis of Section~\ref{sec:weighted-inverse} for $N\ge4$.
This small weighted quantity does not establish proximity to a BPS
bound state. At fixed $N$ the same construction can even have mean energy tending to
zero while its support moves to arbitrarily large radius and its
overlap with every fixed normalizable BPS state tends to zero.
The proof and the more general choices of width are included in
Appendix~\ref{subsec:weyl-undeformed-width}.

\subsection{Low-energy states with prescribed spatial geometry}
\label{subsec:general-shape}

\begin{figure}[t]
 \centering
 \includegraphics[width=.98\linewidth]{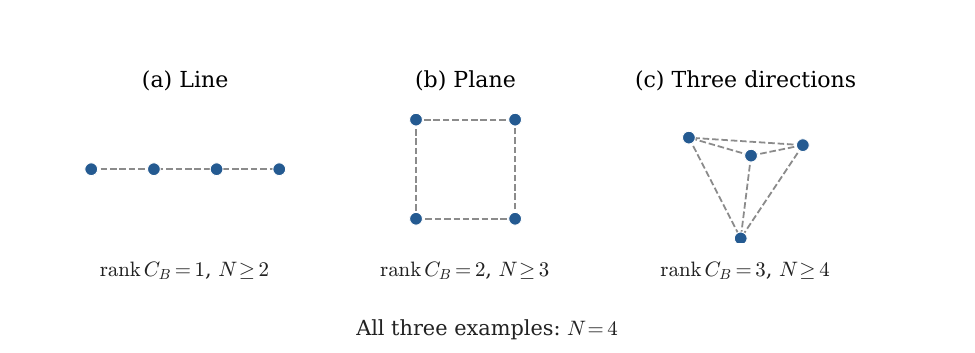}
 \caption{Examples of prescribed commuting configurations at the same
 D0-brane number $N=4$: (a) collinear points, (b) a square, and
 (c) a regular tetrahedron shown in orthographic projection. The rank
 refers to the covariance $C_B$ of the prescribed points, not to the
 gauge-group rank or a dynamically selected spatial dimension. The
 indicated lower limits on $N$ are the minimum numbers of centered
 points required to span the respective numbers of directions.
 Dashed lines are guides to the geometry, not physical bonds. All three
 shapes admit the low-energy construction in the undeformed model;
 explicit large-$N$ radius estimates are established only for the line family.}
 \label{fig:prescribed-geometry}
\end{figure}

The line geometry permits explicit large-$N$ rates. To establish that low energy and internal multiplicity are not peculiar to this geometry, we now treat general prescribed configurations in the undeformed model.  Fix \(N\ge2\)
and distinct points \(b_a\in\mathbb R^9\) with \(\sum_a b_a=0\), and write $B=\{b_a\}_{a=1}^N$.
Let $t>0$ be the dilation of this point configuration and $\eta$ an internal vector in the diagonal fermion space. Appendix~\ref{app:general-shape} constructs a physical isometry
\(T_{N,t}:\mathbb C^{2^{8(N-1)}}\to\mathcal H_N\), mapping $\eta$ to a wave function localized near
\(x_i=t\,\operatorname{diag}(b_a^i)\), for which
\begin{equation}
 \sup_{\|\eta\|=1}\|Q_\alpha T_{N,t}\eta\|
       \le C_{N,B}t^{-1/6},
 \qquad
 T_{N,t}^{\dagger}h_NT_{N,t}\le C_{N,B}t^{-1/3}I .
 \label{eq:general-shape-energy}
\end{equation}
Here $C_{N,B}$ is independent of $t$ and the internal vector $\eta$ for sufficiently large $t$, and the second inequality is an energy-form inequality.
All these states are smooth, compactly supported and satisfy the
Gauss constraint. Their coordinate density is independent of the
normalized internal vector, but equality of their mean energies has not been established. The
energy bound holds for every normalized superposition. On their common support,
\begin{equation}
 \sup_{z\in\mathbb R^9}
 \left|t^{-1}m_D(tz;x)
       -\operatorname{dist}(z,\{b_a\})\right|
       \le C_{N,B}t^{-2/3}.
 \label{eq:general-shape-probe}
\end{equation}
The covariance \(\operatorname{Tr}(x_ix_j)/(Nt^2)\) converges uniformly there to the covariance of the prescribed points, \(C_B=N^{-1}\sum_a b_ab_a^T\). Thus $S$ converges to $C_B/\operatorname{tr}_9 C_B$, where $\operatorname{tr}_9$ is the trace over the nine spatial directions. The rank of \(C_B\) counts the independent
spatial directions spanned by the centered points. It cannot exceed
nine or \(N-1\). Different ranks are possible at fixed \(N\)
(figure~\ref{fig:prescribed-geometry}).

In particular, configurations spanning two, three and nine directions
are possible for \(N\ge3,4,10\), respectively.

For any positive sequence \(\Lambda_N\), sufficiently large \(t_N\)
allows the energy projection and common orthonormalization of
Appendix~\ref{app:probe-geometry}.  The resulting family has the same
dimension $2^{8(N-1)}$ and equal-mixture entropy $8(N-1)\log 2$,
with the prescribed geometry
retained in probability. More precisely, for any sequence $0<\delta_N<1$
with $\delta_N\to0$, one can choose $t_N$ so that the original energy
bound is at most $\delta_N\Lambda_N$ and the geometric errors on the
common support tend to zero. After restriction, the probability outside
that support is at most $\delta_N$ for every internal pure or mixed
state. In particular, $\Lambda_N=N^{2/3}$ again places the entire energy
distribution parametrically below the gravitational transition scale.
No conclusion about the zero-energy kernel follows from positive
energy cutoffs.  These are fixed-\(N\) estimates followed
by a diagonal choice; their constants have not been bounded
uniformly in \(N\).  In particular they do not replace the explicit
radius and energy estimates for the line family.  The construction provides direct norm control for specified shapes
within the established commuting-valley picture
\cite{DWLN,LinYin2015,HaslerHoppe2002,Qi2026}. The general root vacua and Cartan polarizations are known from
asymptotic analyses.
A corrected lift of separated-center profiles with norm control of a chosen charge was also given in ref.~\cite{OpenAI2026}, Proposition~5.2. For fixed $N$, the all-singleton specialization
of the local estimates in ref.~\cite{Qi2026}, Appendix~A,
eqs.~(A.15)--(A.16), also implies, by a different construction,
the existence of packets satisfying the energy and geometric bounds
above. Appendix~\ref{app:general-shape} gives a direct proof with a
fixed root frame and makes the static probe and energy-projection
estimates explicit. Neither argument requires scattering completeness.  The construction neither selects a shape dynamically
nor identifies a bound or thermal state. If the prescribed point sets
approach a compact set in Hausdorff distance (uniform convergence of the corresponding distance functions), the rescaled probe
reads its distance function; convergence of the covariance additionally
requires control of the empirical point distribution. These are
statements about the rescaled geometry, not a finite physical radius.

\section{Implications for eleven-dimensional gravity}
\label{sec:discussion}

The preceding analysis gives constraints on the spatial structure of low-energy states and constructs states with prescribed geometry and internal entropy. We now compare these results with the geometry and thermodynamics of eleven-dimensional black holes to examine the physical meaning of gravitational localization in Matrix theory.

\subsection{Matrix extent and gravitational localization}

At the gravitational localization transition, the gravity calculation gives \cite{DiasSantos}
\[
 \frac{T_{\mathrm{phys}}}{\lambda^{1/3}}\sim N^{-5/9},\qquad
 \frac{E_{\mathrm{physical}}}{\lambda^{1/3}}\sim N^{4/9},
\]
with entropy of order $N$. The eleven-dimensional area law gives a horizon area radius $r_H\sim N^{1/9}\ell_p$. In matrix units the transition energy is of order $N^{7/9}$, far below $\mathcal E_N\sim N^{7/3}$.

\begin{figure}[t]
 \centering
 \includegraphics[width=.95\linewidth]{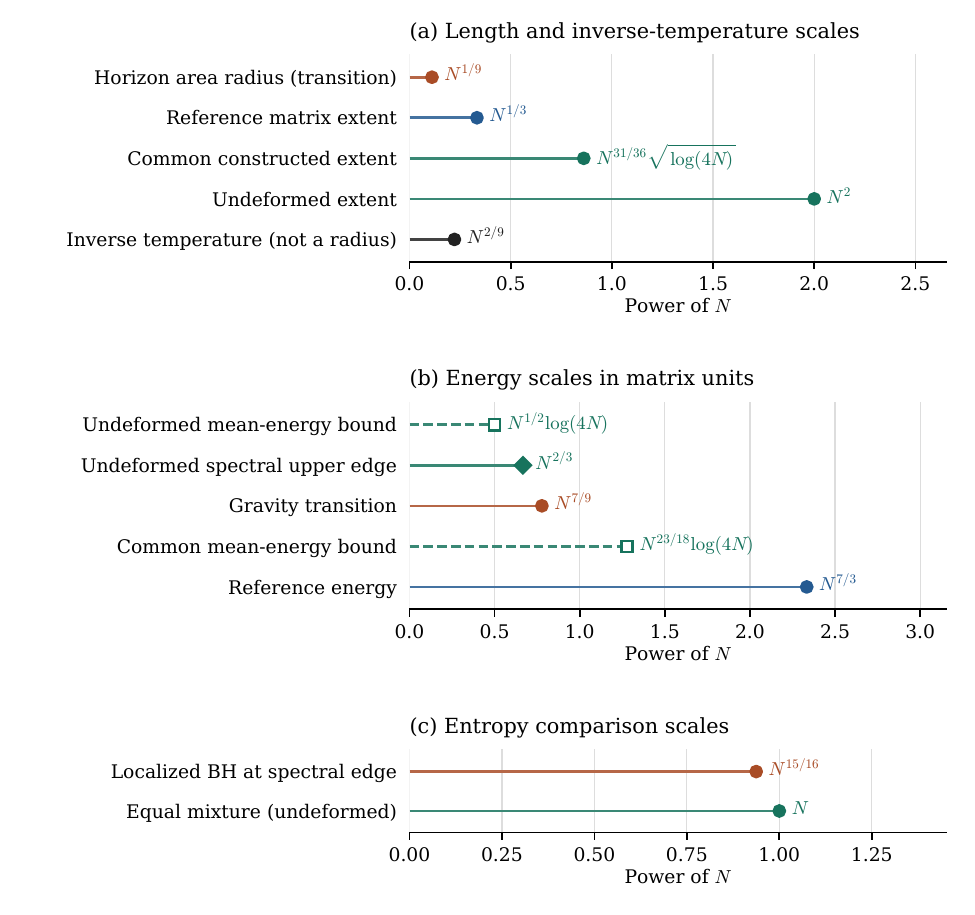}
 \caption{Large-$N$ scales relevant to gravitational localization.
 (a) The horizon area radius at the transition, the reference matrix extent,
 and the constructed extent scales in Subsections~\ref{subsec:weyl-shape}
 and~\ref{subsec:weyl-below-transition}, in eleven-dimensional Planck
 units up to fixed numerical conventions. The undeformed projected extent
 is controlled in probability. The inverse temperature is
 not a radius. (b) Energy scales in matrix units: mean-energy upper
 bounds (open squares), the undeformed spectral upper edge (diamond),
 and the gravity transition and reference scales (circles).
 (c) Entropy scales for the equal mixture of the undeformed family and
 the classical localized black hole at that spectral upper edge.
 Horizontal positions indicate powers of $N$; logarithmic factors are
 shown explicitly. Bounds are not estimates of actual energies, and the
 entropy comparison does not compare states at fixed energy and volume
 or imply thermodynamic dominance.}
 \label{fig:gravity-scales}
\end{figure}

If the localized black hole at the transition is represented by normalized physical states of the undeformed BFSS model at this mean energy, Section~\ref{sec:radial-noncomm} implies that $R/\sqrt N$ exceeds a sufficiently small fixed multiple of $N^{1/3}$ in Planck units with probability tending to one. This reference scale is larger than the horizon area radius by a factor of order $N^{2/9}$ (figure~\ref{fig:gravity-scales}); the probability that the full matrix extent is within any fixed multiple of the horizon radius vanishes. The finite mean and root-mean-square extents, when defined, obey the corresponding lower bounds of Section~\ref{sec:weighted-and-limits}.

The distinction between matrix width and gravitational size has long been recognized \cite{Polchinski,KabatLifschytzLowe2001,LinBootstrap}. Our result establishes it at the level of the probability distribution, without a BPS condition or finite radius moments. The separation of scales suggests that gravitational localization involves a physical mechanism distinct from reducing the overall matrix extent, which includes off-diagonal fluctuations rather than directly measuring the spatial distribution of matter. The static D0-brane probe of Section~\ref{sec:weyl-trials} offers a way to investigate the relation between matrix fluctuations and measured geometry.

\subsection{Low-energy states and entropy}

In the undeformed model we have constructed $2^{8(N-1)}$ orthogonal physical states with all energies in $[0,N^{2/3}]$ and equal-mixture entropy $S=8(N-1)\log2$. The quantitative line family has extent of order $N^2\ell_p$ in probability; the general construction admits prescribed shapes without a uniform large-$N$ radius estimate. Both lie below the transition scale.

To relate these energies to eleven-dimensional invariant mass, take light-cone coordinates $x^\pm=(t\pm z)/\sqrt2$, compactification radius $R_-$ along $x^-$, and zero total transverse momentum. With light-cone momenta $P^\pm$ and invariant mass $M_{\rm inv}$, the Matrix theory dictionary gives \cite{BFSS,Polchinski}
\begin{equation}
 P^+=\frac N{R_-},\qquad P^-=q_-h_N,\qquad
 q_-=(2\pi)^{-2/3}\frac{R_-}{\ell_p^2},\qquad
 M_{\rm inv}^2\ell_p^2=2(2\pi)^{-2/3}N h_N.
 \label{eq:wzero-lightcone-mass}
\end{equation}
Here $q_-$ is the light-cone energy unit. Thus every mass measurement in the projected family is at most a constant times $N^{5/6}/\ell_p$, below the transition mass scale of order $N^{8/9}/\ell_p$. The conversion and its kinematic scope are detailed in Appendix~\ref{app:gravity-comparison}.

The classical localized black-hole branch gives $S_{\rm loc}(E)\sim C_{\rm loc}(NE)^{9/16}$ for $N^{-1}\ll E\ll N^{7/9}$, with positive numerical coefficient $C_{\rm loc}$ \cite{DiasSantos}. At $E=N^{2/3}$ its entropy is of order $N^{15/16}$, while the area radius grows as $N^{5/48}\ell_p$ (Appendix~\ref{app:gravity-comparison}). Our extended mixture has larger entropy by a factor of order $N^{1/16}$ (figure~\ref{fig:gravity-scales}). This compares an energy interval starting at zero with a classical reference at its upper edge, not states at fixed energy and volume. The continuous spectrum already gives infinite spectral rank \cite{DWLN}.

The internal count has a natural interpretation in terms of separated D0-brane degrees of freedom: sixteen real fermions give the $256=44+84+128$ polarizations of the eleven-dimensional massless supergravity multiplet (graviton, three-form and gravitino, respectively) \cite{BFSS}. Our $256^{N-1}$ states have the count of $N$ such factors after separating the center-of-mass factor, with the residual gauge condition included. This supports a separated-particle interpretation, without identifying exact asymptotic scattering states. The relation between parton polarizations and entropy of order $N$ appeared in early Matrix-theory black-hole arguments \cite[Section~3]{HorowitzMartinec1997}. Our construction realizes extensive internal entropy together with low energy and extended geometry; understanding black-hole entropy requires selecting the gravitationally bound sector.

\subsection{Microscopic description of black holes}

A clue to constructing states with smaller diagonal extent comes from the quartic interaction left after the quadratic oscillator energies cancel. For commuting diagonal positions $r_a\in\mathbb R^9$ and transverse off-diagonal fluctuations $Y_i$, define the quartic contribution $V_4=-\frac14\sum_{i,j}\Tr[Y_i,Y_j]^2$ and the diagonal extent $L_{\mathrm{rms}}^2=N^{-1}\sum_a|r_a|^2$. For independent transverse oscillator Gaussians Appendix~\ref{app:weyl-construction} gives
\[
 \langle V_4\rangle\ge\frac{7(N-1)^3}{2L_{\mathrm{rms}}^2}.
\]
For diagonal extent of order $N^{2/9}$ this contribution grows at least as $N^{23/9}$, far above the transition energy of order $N^{7/9}$. This is a bound on a positive term in the restricted Gaussian family, not a lower bound on the full energy of general states. It motivates constructing correlated off-diagonal and fermionic states to explore smaller diagonal geometries at the transition energy.

Our results show the importance of distinguishing overall matrix extent from gravitational geometry and relating the internal degrees of freedom of low-energy states to gravitational binding. Identifying the quantum correlations responsible for binding and determining the geometry, multiplicity and gravitational response of the resulting states in the transition-energy band are next steps toward a microscopic description of eleven-dimensional black holes.

\acknowledgments
OpenAI ChatGPT was used to assist with the exploration and development
of mathematical arguments, verification of derivations, editorial
organization, English drafting, reference and cross-reference checks,
and LaTeX preparation. The author takes full responsibility for the
scientific content of the manuscript.

\appendix
\section{Localization and kinetic estimates}
\label{app:kinetic}

\subsection{Physical supercharges and localization on the form domain}
\label{app:physical-localization}

The localization estimates use the physical supercharges in
\eqref{eq:supercharges}. The relative sign in \eqref{eq:gauss-generators} follows directly from the canonical commutators
and anticommutators:
\[
 [G_a,x_{bi}]=\ii\sum_c f^{abc}x_{ci},\qquad
 [G_a,p_{bi}]=\ii\sum_c f^{abc}p_{ci},\qquad
 [G_a,\theta^b_\alpha]=\ii\sum_c f^{abc}\theta^c_\alpha.
\]
Thus both sectors transform in the same adjoint representation.
The contractions with $\delta_{ab}$ and $f^{abc}$ in the
supercharges are gauge invariant. The condition $G_a\psi=0$
is imposed without removing coordinates from $\mathbb R^D$.

In \eqref{eq:supercharges}, $\partial_{ai}=\partial/\partial x_{ai}$,
and the sum over $i,j=1,\ldots,9$ includes both $(i,j)$ and $(j,i)$
when $i\ne j$. The real antisymmetric matrices $\Gamma_{ij}$ and the
positive sign of $V_\alpha$ reproduce the Yukawa sign in
\eqref{eq:hamiltonian}. The Gauss-generator terms in the supercharge
algebra vanish on physical test vectors.

Each self-adjoint physical supercharge has domain
$\mathcal Q_N=\Dom h_N^{1/2}$. The physical test space
\[
 \mathcal D_G=P_G\bigl(C_c^\infty(\mathbb R^D)\otimes\mathcal F_N\bigr)
\]
is a common graph core. Here $P_G$ is compact-group averaging. The
constant Clifford principal symbol has bounded propagation speed.
Closing each supercharge and averaging its compact test functions
gives this realization \cite[Appendix A.1]{MuramatsuBPS}.

For $\psi\in\Dom h_N$, the energy form agrees with
$\langle\psi,h_N\psi\rangle$. Its definition
$h[\psi]=\|Q_\alpha\psi\|^2$ extends to every
$\psi\in\mathcal Q_N$ and is independent of $\alpha$; it does not
require $h_N\psi\in L^2$. If
$\varrho=\sum_jp_j|\psi_j\rangle\langle\psi_j|$ has finite mean
energy in the form sense, every vector with $p_j>0$ belongs to
$\mathcal Q_N$ and $\sum_jp_jh[\psi_j]=E$.
The definition $E=\Tr(\varrho h_N)$ is the nonnegative spectral
trace, so it is independent of this decomposition.

The coordinate density in \eqref{eq:probability-density} is likewise
decomposition independent. For a measurable region $A$,
$\int_A\dd x\,p_\varrho(x)=\Tr(\varrho\mathbf1_A)$.
For a nonnegative configuration function $F$, its expectation is
understood as the extended nonnegative integral and may equal
$+\infty$. For signed functions we use the expectation only when
the required integrability is available. No radial moment is
assumed in defining coordinate probabilities. The set $R=0$ has
zero Lebesgue measure; for $N\ge4$ the rank-deficient real
$d\times9$ coefficient matrices also form a null set. Values
assigned to $U$, $S_{ij}$ or inverse Gram expressions on these
sets do not affect any of the integrals.

For clarity about the change of units, the unitary dilation from
the first paper's coordinate representation is
\[
 (\mathcal U_g\psi_X)(x)=g^{-D/6}\psi_X(g^{-1/3}x).
\]
Since $\dd X=g^{-D/3}\dd x$, this map preserves the norm and
the probabilities of corresponding coordinate regions. It gives
$\mathcal U_gH_g\mathcal U_g^{-1}=q h_N$ and
$\mathcal U_gq_\alpha\mathcal U_g^{-1}=q^{1/2}Q_\alpha$,
where $q_\alpha$ in the latter equality denotes the first paper's
supercharge. Its energy form is therefore $q$ times
$h[\mathcal U_g\psi_X]$. This rescaling preserves the physical
space and the finite-energy condition.

For the fermionic bound in \eqref{eq:fermion-bound}, the generator
normalization gives $\sum_{bc}f^{abc}f^{ebc}=2N\delta_{ae}$.
The real antisymmetric one-particle matrix of $V_F$ has $8d$ nonnegative
singular values $a_r$, one per canonical pair, with
$\sum_r a_r^2=16NR^2$. Its many-body energy is
$\sum_r a_r(n_r-1/2)$, so Cauchy--Schwarz gives the stated bound.
The radial Hardy bound follows by completing a square with
$(D-2)x/(2R^2)$. The inverse-Gram estimate and the gradient
identities, established in ref.~\cite[Appendix B and Section 3.2]{MuramatsuBPS},
use no BPS assumption. The kinetic estimate applies to all fermionic
components.

To justify \eqref{eq:localized-shape} and its radial version, take
$\psi_j\in\mathcal D_G$ converging to $\psi$ in the supercharge graph
norm. Boundedness of $f$ and its gradient gives graph convergence of
$f\psi_j$. Apply the kinetic inequality on the core, pass its
nonnegative left side by Fatou, and pass the bounded $Rf^2$ term by
norm convergence. This avoids assuming separate finiteness of $K$,
$V_B$ and $V_F$ for $\psi$.

Bounded Lipschitz cutoffs follow by approximation. Every resulting
probability inequality whose right side is affine in the energy
extends to $\varrho$ by its spectral decomposition and Tonelli's
theorem.

\subsection{Inverse-Gram bound and angular variation of the commutator ratio}

The localization estimates use both the kinetic energy associated with small Gram
eigenvalues and the angular variation of the commutator ratio.
The inverse-Gram argument is the one in
ref.~\cite[Appendix B, equation (B.3)]{MuramatsuBPS}; it uses no
condition on the energy of the state. The inverse-Gram term is the
specialization of Lundholm's simplex-volume Hardy identity obtained
by fixing one vertex of a ten-vertex simplex at the origin
\cite[Theorem~12, especially equation (31)]{Lundholm2015}.
One may obtain this specialization by applying equation~(31) of that
reference to a product test function in the nine relative coordinates
and the anchor coordinate, with the latter factor normalized in $L^2$.
Integrating over the anchor and summing the nine unfixed-vertex
identities gives the inverse-Gram term.
The radial refinement uses the auxiliary function
\[
 \phi(x)=(\det(x^{\mathsf T}x))^{-(d-10)/4}R^{-44}.
\]
Its square belongs to the matrix-prior family studied by Matsuda,
Komaki and Strawderman \cite[equations (2) and (7)]{MKS2026},
with $n=d$, $p=9$ and $\gamma=88$. Here it is used only as a
completion-of-squares weight.

Regard $x$ as a real $d\times9$ coefficient matrix and set
$W=x^{\mathsf T}x$. For a real vector field $V$ and a compact smooth
Fock-valued function $\eta$, square completion gives
\[
 K[\eta]\ge\frac12\int(\nabla\cdot V-|V|^2)|\eta|^2.
\]
Let $m=d-10>0$, $B_\epsilon=(W+\epsilon I)^{-1}$,
$Q_\zeta=R^2+\zeta$, and
$V_{\epsilon,\zeta}=mxB_\epsilon/2+44x/Q_\zeta$. Direct
differentiation gives
\begin{align}
 \frac{\nabla\cdot V_{\epsilon,\zeta}
                    -|V_{\epsilon,\zeta}|^2}{2}
 ={}&\frac{m^2}{8}\Tr_9B_\epsilon+\frac{968}{Q_\zeta}
 +\frac{1012\zeta}{Q_\zeta^2}\notag\\
 &+\epsilon\left[
 \frac{m(m+2)}8\Tr_9B_\epsilon^2
 +\frac m4(\Tr_9B_\epsilon)^2
 +\frac{22m}{Q_\zeta}\Tr_9B_\epsilon\right].
 \label{eq:regularized-hardy}
\end{align}
All regularization terms are nonnegative. Drop them, let
$\epsilon,\zeta\downarrow0$ and apply Fatou's lemma. Since
$\Tr_9W^{-1}=M/R^2$, this yields \eqref{eq:hardy-shape} on the
core. Approximation in $H^1$ and another application of Fatou extend
it to the entire kinetic-energy domain.

For the commutator ratio, set
$B_i=\sum_j[x_j,[x_j,x_i]]$. Then
$\nabla_iT=4B_i$ and $\sum_i\Tr(x_iB_i)=T$. The positive operator
$\mathcal L_xY=\sum_j[x_j,[x_j,Y]]$ has norm at most $2R^2$:
diagonalizing each $x_j$ gives
\[
 -\Tr[x_j,Y]^2
 \le2\Tr(x_j^2)\Tr(Y^2).
\]
Consequently
$\sum_i\Tr B_i^2\le2R^2T$ and $T\le2R^4$.
Homogeneity gives $x\cdot\nabla T=4T$, and hence
\[
 x\cdot\nabla U=0,\qquad
 R^2|\nabla U|^2
 =\frac{|\nabla T|^2}{R^6}-16U^2
 \le16U(2-U).
\]
This also implies $|\nabla_{S^{D-1}}U|\le4$ on the unit sphere,
as used in the high-energy-component counterexample. No sharp global
algebraic maximum of $U$ is needed for these arguments.

\subsection{The cutoff estimate for relative noncommutativity}
\label{app:noncomm-tail}

We give the proof of \eqref{eq:highU-tail}, retaining the finite-$N$
dependence of the energy contributions from the radial and angular cutoffs.
In the appendices, we use $\Pr_\varrho(A)$ as shorthand for
$\int_A\dd x\,p_\varrho(x)$, omitting the state subscript when clear.

\begin{proof}
Fix $256/81<u_0<u_1$ and $0<a<b<c<1$. For sufficiently large $N$,
$u_0>u_N^*$. Choose a radial cutoff $\chi_R$ vanishing below
$a\rho_N$ and equal to one above $b\rho_N$, and an angular cutoff
$\chi_U$ vanishing for $NU\le u_0$ and equal to one for $NU\ge u_1$.
Their derivatives can be bounded by twice the reciprocal transition
width. Homogeneity and \eqref{eq:gradient-U} imply for
$f=\chi_R\chi_U$
\begin{equation}
 \|\nabla f\|_\infty^2\le M_N
 :=\frac1{\rho_N^2}\left[
 \frac4{(b-a)^2}+\frac{128Nu_1}{a^2(u_1-u_0)^2}\right].
 \label{eq:highU-gradient}
\end{equation}
The radial and angular gradients are orthogonal. In the angular
transition region $NU\le u_1$, which gives the factor $Nu_1$.
For $\psi_j\in\mathcal D_G$ approaching $\psi$ in graph norm,
$f\psi_j$ has compact support away from the origin and vanishes on
$NU\le u_0$. Apply \eqref{eq:highU-floor} there and use
\eqref{eq:multiplier-bound} to pass to the limit. Hence
\[
 \Pr(NU\ge u_1,R\ge b\rho_N)
 \le\frac{2E+M_N}{\Delta_N(u_0)}.
\]
Add the small-ball estimate with inner radius $b\rho_N$ and outer
radius $c\rho_N$. This gives the explicit finite-$N$ bound
\begin{equation}
 \Pr(NU\ge u_1)
 \le\frac{e_N+\beta_N'}{c^{-2}-c+\beta_N'}
       +\frac{2E+M_N}{\Delta_N(u_0)},
 \quad \beta_N'=\frac{\pi^2}{8c_D(c-b)^2}.
 \label{eq:highU-explicit}
\end{equation}
Finally, $M_N/\mathcal E_N=O(N^{-3})$, $\beta_N'=O(N^{-4})$, and
\[
 \frac{\Delta_N(u_0)}{\mathcal E_N}
 =\frac3{2^{4/3}}\left(1-\sqrt{u_N^*/u_0}\right)
                   (u_0/u_N^*)^{1/3}
\]
has a positive limit. This proves \eqref{eq:highU-tail}; the mixed-state
extension is linear in the energy.
\end{proof}

\section{Derivation of the joint shape bounds}
\label{app:spatial-shape}

For the results of Subsection~\ref{sec:finite-shape} we have $N\ge4$.
In the conventions of \eqref{eq:fermion-bound},
\eqref{eq:hardy-radial} and \eqref{eq:hardy-shape}, the constants are
\[
 a_N=\frac{(N^2-11)^2}{8},\qquad
 c_D=\frac{(9(N^2-1)-2)^2}{8},\qquad
 C_N=4\sqrt{2N(N^2-1)},
\]
with $\rho_N=(c_D/C_N)^{1/3}$, $\mathcal E_N=C_N\rho_N$ and
$e_N=E/\mathcal E_N$. In the weighted estimate below,
$M=\sum_{j=1}^9s_j^{-1}$, and $\varkappa=7744/7743$ is the
numerical coefficient in the estimate with the radial weight in
Subsection~\ref{sec:finite-shape}.

\begin{lemma}[Clipped inverse-radius estimate]
\label{lem:clipped-radius}
For every $s>0$ and every physical density operator $\varrho$ with
$\Tr\varrho=1$ and $E=\Tr(\varrho h_N)<\infty$,
\begin{equation}
 a_N\left\langle\frac{M}{R^2\max\{R,s\}}\right\rangle_\varrho
 +\frac14\left\langle\frac{UR^4}{\max\{R,s\}}\right\rangle_\varrho
 \le C_N+\frac{\varkappa E}{s}.
 \label{eq:clipped-shape}
\end{equation}
The two expectations on the left are finite. No positive or inverse
radial moment of $\varrho$ is assumed.
\end{lemma}

\begin{proof}
First take a normalized $\psi\in\mathcal Q_N$ and put
$f_s(R)=\max\{R,s\}^{-1/2}$. This is a real gauge-invariant bounded
Lipschitz function. Its weak gradient satisfies, almost everywhere,
\begin{equation}
 f_s^2\le s^{-1},\qquad Rf_s^2\le1,\qquad
 |\nabla f_s|^2=\frac{\mathbf1_{\{R>s\}}}{4R^3}
                   \le\frac{f_s^2}{4R^2}.
 \label{eq:clipped-gradient}
\end{equation}
The supercharge product rule is valid for this multiplier on the full
form domain. To see this without assuming global kinetic finiteness,
take $\psi_j\in\mathcal D_G$ converging in the supercharge graph norm.
For fixed $j$, $f_s\psi_j$ is compactly supported and belongs to
$H^1$. Smooth approximation, followed by compact-group averaging,
approximates it by physical test functions in $H^1$. The polynomial
coefficients of the supercharge are bounded on this compact set, so
the same approximation is in the supercharge graph norm. The weak
Leibniz rule therefore gives
\[
 Q_\alpha(f_s\psi_j)=f_sQ_\alpha\psi_j
                       -\ii C_\alpha(\nabla f_s)\psi_j.
\]
Boundedness of $f_s$ and its gradient makes the right side converge
in $L^2$ as $j\to\infty$. Closedness of $Q_\alpha$ proves the same
formula for $\psi$.

We also need to justify the kinetic estimate on $f_s\psi$. On the
approximating compactly supported vectors, the fermion bound gives
\[
 K[f_s\psi_j]+\frac14\langle Tf_s^2\rangle_{\psi_j}
 \le h[f_s\psi_j]+C_N\langle Rf_s^2\rangle_{\psi_j}.
\]
The right side converges and is bounded. Weak compactness of the
gradients and closedness of multiplication by $\sqrt T$ show that
$f_s\psi$ has finite kinetic and bosonic energies. Equivalently, one
may pass the nonnegative Hardy and potential integrals by Fatou.
Thus the inverse-Gram Hardy inequality \eqref{eq:hardy-shape} is applicable and gives
\begin{equation}
 a_N\left\langle\frac{Mf_s^2}{R^2}\right\rangle
 +968\left\langle\frac{f_s^2}{R^2}\right\rangle
 +\frac14\langle Tf_s^2\rangle
 \le h[f_s\psi]+C_N.
 \label{eq:clipped-preyoung}
\end{equation}
In particular the inverse-square term at fixed $s$ is finite before
any absorption is performed.

For $\eta>0$, the product rule and
$C_\alpha(v)^2=|v|^2I/2$ imply
\[
 h[f_s\psi]
 \le(1+\eta)\|f_sQ_\alpha\psi\|^2
        +\frac{1+\eta^{-1}}2\langle|\nabla f_s|^2\rangle.
\]
Set $\eta=1/7743$. Then $1+\eta=\varkappa$ and
$(1+\eta^{-1})/8=968$. By \eqref{eq:clipped-gradient},
\[
 h[f_s\psi]
 \le\frac{\varkappa E}{s}
           +968\left\langle\frac{f_s^2}{R^2}\right\rangle.
\]
Subtract the finite last term from \eqref{eq:clipped-preyoung} to
obtain \eqref{eq:clipped-shape} for a pure state.

For $\varrho=\sum_jp_j|\psi_j\rangle\langle\psi_j|$, every term with
$p_j>0$ lies in $\mathcal Q_N$. Multiply the pure-state inequality by
$p_j$ and sum. Tonelli's theorem applies to the nonnegative
integrands, $\sum_jp_j=1$, and
$\sum_jp_jh[\psi_j]=E$. No commutation of $\varrho$ with
$h_N$ is used.
\end{proof}

To derive \eqref{eq:shape-radius-probability} and \eqref{eq:shape-U-probability}, we apply
Lemma~\ref{lem:clipped-radius} with a different radius for each event.

\begin{proof}
For \eqref{eq:shape-radius-probability}, use
$s=L\rho_N$ in \eqref{eq:clipped-shape}. On the indicated event,
\[
 \frac{a_NM}{R^2\max\{R,s\}}
 \ge\frac{a_NB_k(\epsilon)}{s^3}.
\]
Integrating over the event, using $C_N\rho_N^3=c_D$ and
$E=e_NC_N\rho_N$, gives the result.

For \eqref{eq:shape-U-probability}, write $B=B_k(\epsilon)$ and choose
$s=r_{*,N}(\epsilon,u)$. On the event
$A=\{\tau_k\le\epsilon,NU\ge u\}$, split at $R=s$. For $R\le s$,
the kinetic term alone satisfies
\[
 \frac{a_NM}{R^2s}\ge\frac{a_NB}{s^3}
                         =\sqrt{\frac{a_NBu}{N}}.
\]
For $R\ge s$, the arithmetic--geometric mean inequality gives
\[
 \frac{a_NM}{R^3}+\frac14UR^3
       \ge\sqrt{a_NMU}\ge\sqrt{\frac{a_NBu}{N}}.
\]
Therefore the entire nonnegative integrand in
\eqref{eq:clipped-shape} is at least $\sqrt{a_NBu/N}$ on $A$.
Its expectation is at most $C_N+\varkappa E/s$. Finally,
\[
 \frac{C_N\sqrt N}{\sqrt{a_N}}
      =\frac{16N\sqrt{N^2-1}}{N^2-11},
 \qquad \frac{E}{C_Ns}=\frac{e_N}{t_N(\epsilon,u)}.
\]
\end{proof}

To obtain the limits in \eqref{eq:bounded-energy-shape-limit}, it remains to bound
the two joint probabilities uniformly in $N$ at fixed $\epsilon$.

\begin{proof}
For the first conclusion, split the event $R\le L\rho_N$ according
to $\tau_k>\epsilon$ and its complement. The first probability tends
to zero, while \eqref{eq:shape-radius-probability} bounds the second
by a constant depending on $L$ and $\sup e_N$, times
$B_k(\epsilon)^{-1}$. Here $c_D/a_N$ is bounded for $N\ge4$ and
tends to $81$.

For the second conclusion, use the analogous split of $NU\ge u$.
The exact identity
\[
 t_N(\epsilon,u)^6
   =\frac{a_N}{c_D}\frac{NC_N^2}{c_D}\frac{B_k(\epsilon)}u,
 \qquad
 \frac{a_N}{c_D}\longrightarrow\frac1{81},\quad
 \frac{NC_N^2}{c_D}\longrightarrow\frac{256}{81}
\]
shows that, for fixed $u>0$, the right side of
\eqref{eq:shape-U-probability} is uniformly bounded by
\[
 C_u B_k(\epsilon)^{-1/2}
       +C_u'\bigl(\sup e_N\bigr)B_k(\epsilon)^{-2/3}.
\]
The constants can be chosen for all $N\ge4$. In both event splittings,
take $N\to\infty$ at fixed $\epsilon$, then let $\epsilon\downarrow0$.
Since $B_k(\epsilon)\to\infty$, the desired limits follow.
\end{proof}

\section{Moment estimates and the full matrix width}
\label{app:moment-details}

\subsection{Counterexamples for radial and commutator moments}

Here $N\ge4$. The radial example gives a singular physical state of
finite mean energy. The same gauge-singlet fermionic vacuum will
also enter the high-noncommutativity wave packet.

\begin{proposition}[Fixed-$N$ obstruction]
\label{prop:singular-counterexample}
For every $N\ge4$, a normalized physical form-domain vector exists
with finite energy but
\[
 \langle R^{-3}\rangle=\infty,
 \qquad I[\psi]=\infty.
\]
\end{proposition}

\begin{proof}
Choose a unit gauge-singlet fermionic vacuum $\xi$. Such a vector is
obtained by combining the sixteen real adjoint fermions into eight
complex adjoint species and taking their vacuum. Gauge transformations
act within the annihilation operators, and $SU(N)$ has no nontrivial
one-dimensional continuous character, so the vacuum is invariant.
Let $\chi$ be a smooth radial cutoff equal to one near zero and
compactly supported. With $b=(D-3)/2$, set
\[
 \psi(x)=A\chi(R)R^{-b}\xi,
\]
where $A$ normalizes the state. Near zero its squared norm and
gradient norm have radial integrands proportional to $R^2$ and $1$,
respectively. Hence $\psi\in H^1$. The supercharge multiplication
potential is quadratic in $x$ and bounded on the support. Smooth
radial regularization at the origin therefore approximates $\psi$
in the physical supercharge graph norm, proving $\psi\in\mathcal Q_N$.
On the other hand,
\[
 \langle R^{-3}\rangle
       \ge c\int_0^{r_0}\frac{\dd R}{R}=\infty,
 \qquad c,r_0>0.
\]
For each supercharge the differentiated radial factor has squared
norm $b^2R^{-2b-2}/2$. Its contribution after multiplication by
$R^{-1}$ again has radial integrand proportional to $R^{-1}$.
The quadratic multiplication term has finite weighted norm, so it
cannot cancel this divergence: use
$\|v+w\|^2\ge\frac12\|v\|^2-\|w\|^2$ on punctured balls and then
remove the inner cutoff. Thus every weighted supercharge norm
diverges.
\end{proof}

For the mixture construction in Subsection~\ref{sec:rare-configurations} we need a component of small
weight whose relative commutator is large enough to affect the
moments as $N$ increases. The following proof estimates both its
energy and its angular distribution.

\begin{proof}
Use the gauge-singlet vacuum $\xi$ from
Proposition~\ref{prop:singular-counterexample}. Its two-point
function is proportional to $\delta_{ab}$ in color, so antisymmetry
of $f^{abc}$ gives $\langle\xi,V_F(x)\xi\rangle=0$ for every $x$.
Set
\[
 m_N=8D,\qquad \omega_N=D^{1/3},\qquad
 \psi_N^{\rm hot}(x)=Z_N^{-1/2}T(x)^{m_N}
                         e^{-\omega_NR^2/2}\xi.
\]
This is a physical Schwartz vector. The polynomial $T^{m_N}$ has
degree $4m_N$. Polynomial times Gaussian functions of this degree
lie in the span of Hermite states of total degree at most $4m_N$.
For the oscillator $-\Delta/2+\omega_N^2R^2/2$ their energies are at
most $\omega_N(4m_N+D/2)$. Positivity of its potential therefore gives
\[
 K[\psi_N^{\rm hot}]\le\omega_N(4m_N+D/2).
\]
Since $T=R^4U$, the angular and radial distributions separate.
The radial density is proportional to
$R^{D-1+8m_N}e^{-\omega_NR^2}\,\dd R$. Ratios of the elementary Gamma
integrals give
\[
 \langle R^2\rangle_{\rm hot}=
        \frac{D+8m_N}{2\omega_N},\qquad
 \langle R^4\rangle_{\rm hot}=
        \frac{(D+8m_N)(D+8m_N+2)}{4\omega_N^2}.
\]
Using $U\le2$ and the vanishing fermionic expectation yields
\begin{equation}
 E_N^{\rm hot}\le\omega_N(4m_N+D/2)
       +\frac{(D+8m_N)(D+8m_N+2)}{8\omega_N^2}
       =O(D^{4/3})=O(N^{8/3}).
 \label{eq:hot-energy-estimate}
\end{equation}

To bound its noncommutativity from below, embed the two Pauli matrices
$x_1=\sigma_1/2$, $x_2=\sigma_2/2$ in a $2\times2$ block, with all
other matrices zero. This point has $R=1$ and $U=1$ for every $N\ge2$.
On the unit sphere, the gradient bound
$|\nabla_SU|^2\le16U(2-U)\le16$ makes $U$ $4$-Lipschitz in geodesic
distance. Hence the spherical cap of radius $\alpha=1/16$ about this
point has $U\ge3/4$. Its normalized surface measure satisfies
\[
 \mu_D(\mathrm{cap}_\alpha)
  =\frac{\int_0^\alpha\sin^{D-2}\theta\,\dd\theta}
          {\int_0^\pi\sin^{D-2}\theta\,\dd\theta}
  \ge\frac\alpha{2\pi}\left(\frac\alpha\pi\right)^{D-2}.
\]
The bound integrates over $\alpha/2\le\theta\le\alpha$, uses
$\sin\theta\ge2\theta/\pi$, and bounds the denominator by $\pi$.
The hot angular density is proportional to $U^{2m_N}$, so
\begin{align}
 \Pr_{\rm hot}(U\le1/2)
 &\le\mu_D(\mathrm{cap}_\alpha)^{-1}
                       \left(\frac23\right)^{2m_N}\notag\\
 &\le\frac{2\alpha}{\pi}
       \left[\frac\pi\alpha\left(\frac23\right)^{16}\right]^D
       \longrightarrow0.
 \label{eq:hot-cap-tail}
\end{align}
Indeed, the bracket is $16\pi(2/3)^{16}<1$.

Finally define
\[
 \varrho_N=\left(1-\frac1N\right)\sigma_N
                 +\frac1N|\psi_N^{\rm hot}\rangle
                            \langle\psi_N^{\rm hot}|.
\]
Because $\mathcal E_N\asymp N^{7/3}$,
\[
 \frac{\Tr(\varrho_Nh_N)}{\mathcal E_N}
 \le\frac{\Tr(\sigma_Nh_N)}{\mathcal E_N}+O(N^{-2/3})
 \longrightarrow0.
\]
For each fixed $\epsilon>0$,
$\Pr_{\varrho_N}(\tau_k>\epsilon)
 \le\Pr_{\sigma_N}(\tau_k>\epsilon)+N^{-1}\to0$.
However \eqref{eq:hot-cap-tail} gives
\[
 \langle(NU)^p\rangle_{\varrho_N}
 \ge\frac1N\left(\frac N2\right)^p
                       \Pr_{\rm hot}(U>1/2),
\]
which is \eqref{eq:hot-mixture-moment}.
\end{proof}

For an additional potential satisfying \eqref{eq:weyl-wall}, the radial second
moment of this packet gives
\[
 \langle W_N\rangle_{\rm hot}
 \le\frac{D+8m_N}{2\ell^2N^{13/9}\omega_N}
 =O(N^{-1/9}).
\]

Combined with the additional-potential estimate for the low-energy density in
the state construction in Subsection~\ref{subsec:weyl-shape}, this is the claimed bound on
the mean energy of the mixture in the presence of the additional potential.

For comparison, suppose the large values of $NU$ are controlled
uniformly as $N$ increases. For a desired fixed $p>0$, the condition
\[
 \sup_N\langle(NU)^{p+\zeta}\rangle<\infty
 \quad\text{for some }\zeta>0
\]
suffices. If $Y_N=NU\to0$ in probability, then for every $v>0$
H\"older's inequality gives
\[
 \langle Y_N^p\rangle
 \le v^p+
 \langle Y_N^{p+\zeta}\rangle^{p/(p+\zeta)}
                 \Pr(Y_N>v)^{\zeta/(p+\zeta)}.
\]
Take $N\to\infty$ and then $v\downarrow0$. To obtain every fixed
moment, such uniform integrability must hold for every desired order.
The algebraic bound $U\le2$ does not provide it, since $NU\le2N$
grows with $N$.

\subsection{Truncations for the weighted supercharge estimate}
\label{app:weighted-supercharges}

We continue to take $N\ge4$. For a density operator of finite mean
energy, the weighted average \eqref{eq:weighted-defect-definition} is
the trace of a nonnegative quadratic form. When finite it equals
$16^{-1}\sum_\alpha\|R^{-1/2}Q_\alpha\varrho^{1/2}\|_{\rm HS}^2$.

To make the decomposition independence explicit, put
$B_\alpha=Q_\alpha\varrho^{1/2}$ and $w_m=\min\{R^{-1},m\}$.
Finite mean energy makes each $B_\alpha$ Hilbert--Schmidt, and
\[
 I[\varrho]
 =\lim_{m\to\infty}\frac1{16}\sum_{\alpha=1}^{16}
       \Tr(B_\alpha^{\dagger}w_mB_\alpha)\in[0,\infty].
\]
The bounded-weight traces depend only on $\varrho$.
Using the bounded truncations
$Q_\alpha\mathbf1_{[0,L]}(h_N)$ and then monotone convergence in $m$
identifies this expression with the weighted-norm sum for any
finite-energy pure-state decomposition.

For the assumptions of Subsection~\ref{sec:weighted-inverse}, an additional useful bound, for every $\eta>1/7743$, is
\begin{equation}
 a_N\left\langle\frac M{R^3}\right\rangle_\varrho
 +\frac14\langle UR^3\rangle_\varrho
 +\left[968-\frac{1+\eta^{-1}}8\right]\langle R^{-3}\rangle_\varrho
 \le C_N+(1+\eta)I[\varrho].
 \label{eq:weighted-mixed-young}
\end{equation}
We now derive \eqref{eq:weighted-mixed-sharp} and the related bounds. For this proof,
write $H_{-3}:=\langle R^{-3}\rangle_\varrho$; for a pure state
the expectation is taken in that state.

\begin{proof}
For a pure state put
$f_\varepsilon=(R^2+\varepsilon^2)^{-1/4}$. For every
$\varepsilon>0$, this is a bounded smooth graph multiplier and
\[
 Rf_\varepsilon^2\le1,\qquad
 |\nabla f_\varepsilon|^2
      =\frac{R^2}{4(R^2+\varepsilon^2)^{5/2}}
      \le\frac{f_\varepsilon^2}{4R^2},\qquad
 \frac1{16}\sum_\alpha\|f_\varepsilon Q_\alpha\psi\|^2
      \le I[\psi].
\]
As in the proof of Lemma~\ref{lem:clipped-radius}, localized core
approximation justifies the kinetic inequality before any limit.
Young's inequality, averaged over $\alpha$, gives
\begin{align*}
 &a_N\left\langle\frac{Mf_\varepsilon^2}{R^2}\right\rangle
   +\frac14\langle Tf_\varepsilon^2\rangle
   +\left[968-\frac{1+\eta^{-1}}8\right]
                     \left\langle\frac{f_\varepsilon^2}{R^2}\right\rangle
   \le C_N+(1+\eta)I[\psi].
\end{align*}
Choose $\eta>1/7743$, so that the last coefficient is positive.
Monotone convergence as $\varepsilon\downarrow0$ proves
\eqref{eq:weighted-mixed-young}, including $H_{-3}<\infty$. This
order of arguments avoids assuming the inverse moment that is being
proved.

Since $\langle R^{-1}\rangle\le1+H_{-3}$, the vectors
$f_\varepsilon\psi$ converge to $R^{-1/2}\psi$ in $L^2$.
The weighted-defect assumption controls
$f_\varepsilon Q_\alpha\psi\to R^{-1/2}Q_\alpha\psi$, while
$H_{-3}<\infty$ controls convergence of the derivative terms in the
product rule. Closedness of the supercharges therefore gives graph
convergence and shows that $R^{-1/2}\psi\in\mathcal Q_N$.
For $f=R^{-1/2}$,
\[
 \|C_\alpha(\nabla f)\psi\|^2=\frac18H_{-3}.
\]
Average the product-rule identity over $\alpha$ and apply
Cauchy--Schwarz to the sum of its cross terms. It follows that
\[
 h[R^{-1/2}\psi]
 \le I[\psi]+\frac18H_{-3}
                  +\sqrt{\frac{I[\psi]H_{-3}}2}.
\]
The localized kinetic and potential estimate, followed by Fatou,
then gives \eqref{eq:weighted-mixed-sharp}, since
$968-1/8=7743/8$.

For a density operator, sum \eqref{eq:weighted-mixed-young} over its
spectral decomposition; all terms are nonnegative. The sharp cross
term obeys
\[
 \sum_jp_j\sqrt{I[\psi_j]
                         \langle R^{-3}\rangle_{\psi_j}}
 \le\sqrt{I[\varrho]H_{-3}}.
\]
Finally let $\eta\downarrow1/7743$ in
\eqref{eq:weighted-mixed-young}, or absorb the sharp cross term,
to obtain \eqref{eq:weighted-mixed-spent}.
\end{proof}

\subsection{Separating the energy at finite mean radius}
\label{app:width-energy}

Here $N\ge2$. The width bounds in Subsection~\ref{sec:full-extent}
require finite kinetic energy. Finiteness of the first radius moment
allows this conclusion to be drawn from the total energy.

\begin{lemma}[Finite first radius moment and kinetic energy]
\label{lem:finite-radius-kinetic}
Let $\varrho$ be a physical density operator of finite mean energy.
If $\langle R\rangle_\varrho<\infty$, then its kinetic and bosonic
energies are finite, and
\begin{equation}
 K_\varrho+\frac14\langle T\rangle_\varrho
       =E-\langle V_F\rangle_\varrho
       \le E+C_N\langle R\rangle_\varrho.
 \label{eq:finite-radius-kinetic}
\end{equation}
\end{lemma}

\begin{proof}
For a pure state use smooth radial cutoffs $\chi_m$ equal to one on
$R\le m$, vanishing on $R\ge2m$, with $0\le\chi_m\le1$ and
$|\nabla\chi_m|\le C/m$. At fixed $m$, apply physical graph-core
approximation to $\chi_m\psi$. On its support the matrix potential
is bounded. Applying the compact-support form identity to differences
of the approximants proves that the sequence is Cauchy in $H^1$
and in the norm of multiplication by $\sqrt T$. Thus the localized
form identity is valid.

The supercharge product rule gives
$\chi_m\psi\to\psi$ in graph norm as $m\to\infty$.
Moreover, $\|V_F(x)\|\le C_NR$ and $\langle R\rangle<\infty$ give
convergence of the fermionic expectation by dominated convergence.
Weak compactness and Fatou therefore first establish
$K[\psi]+\langle T\rangle/4<\infty$ and the asserted upper bound.
Once this finiteness has been proved, $H^1$ convergence of the same
cutoffs and dominated convergence for $T|\psi|^2$ give the equality
in \eqref{eq:finite-radius-kinetic}. This order of steps does not
presuppose finite global kinetic energy.

For a density operator with finite first radial moment, each positive
spectral-weight vector has finite energy and finite first radial
moment. Apply the pure-state identity and sum. Tonelli applies to the
nonnegative terms, and the fermionic term is absolutely summable
because $\|V_F\|\le C_NR$.
\end{proof}

We now prove the two width bounds in
Subsection~\ref{sec:full-extent} using the finite-energy
separation just established.

\begin{proof}
Lemma~\ref{lem:finite-radius-kinetic} first supplies the finite kinetic
energy needed for the following inequalities. For the first estimate,
radial Hardy and Jensen give
$K_\varrho\ge c_D\langle R^{-2}\rangle
\ge c_D/\langle R\rangle^2$.
Combine this with $E\ge K_\varrho-C_N\langle R\rangle$.

For the second estimate, write $m_2=\langle R^2\rangle<\infty$.
For a pure state the cutoff-justified integration-by-parts identity
\[
 D=-2\operatorname{Re}\int\psi^\dagger x\cdot\nabla\psi\,\dd x
\]
and Cauchy--Schwarz imply $K[\psi]m_2\ge D^2/8$. The boundary terms
vanish because $\psi\in H^1$ and $R\psi\in L^2$. For a density
operator, apply the same argument to the Hilbert-valued function
$(\sqrt{p_j}\psi_j)_j$, whose total squared norm is one. Hence
$K_\varrho m_2\ge D^2/8$. Using $\langle R\rangle\le\sqrt{m_2}$ gives
\[
 E\ge\frac{D^2}{8m_2}-C_N\sqrt{m_2}.
\]
Substitute $D=9d$ and $m_2=NR_{\rm rms}^2$ to obtain
\eqref{eq:full-radius-L2}.
\end{proof}

\section{Construction and energy of the reference states}
\label{app:weyl-construction}

For an allowed additional potential in (\ref{eq:weyl-wall}), $h_{N,W}$
is the self-adjoint operator defined by the nonnegative form sum of
$h_N$ and $W_N$.
The construction in Subsection~\ref{subsec:weyl-shape} starts on the
ordered-eigenvalue slice and ends with a common compactly supported
family in the physical Hilbert space. Subsection~\ref{subsec:weyl-general-quartic}
evaluates the residual quartic interaction for more general commuting
backgrounds, and Subsection~\ref{subsec:weyl-undeformed-width}
treats an independent transverse width in the undeformed model.

\subsection{The exact Weyl lift and its full kinetic form}
\label{subsec:weyl-coordinates}

Write
\begin{equation}
 x_9=v\Lambda v^{\dagger},\qquad
 \Lambda=\operatorname{diag}(\lambda_1,\ldots,\lambda_N),
 \qquad \lambda_1<\cdots<\lambda_N,
 \qquad \sum_a\lambda_a=0,
 \label{eq:weyl-ordered-chamber}
\end{equation}
and, for $1\le i\le8$, put
$\widetilde{x}_i=v^{\dagger}x_iv=Z_i+Y_i$, where $v\in SU(N)$, $Z_i$ is diagonal and traceless and
$Y_i$ is off diagonal. Let $\mathfrak t$ be the Euclidean trace-zero
Cartan space, with metric $\Tr\bigl((\dd\Lambda)^2\bigr)$, and set
\begin{equation}
 \omega_{ab}=\lambda_b-\lambda_a\quad(a<b),\qquad
 \omega_{ab}=|\lambda_b-\lambda_a|\quad(a\ne b),\qquad
 \mathcal V(\lambda)=\prod_{a<b}\omega_{ab}.
 \label{eq:weyl-gaps}
\end{equation}
The Weyl change of variables has volume element
\begin{equation}
 \dd x=C_{\mathrm W,N}\mathcal V(\lambda)^2
          \,\dd\lambda\,\dd Z\,\dd Y\,\dd\mu(v/\mathbb T),
 \label{eq:weyl-measure}
\end{equation}
where $\dd\mu$ is normalized invariant measure and $\mathbb T$ is a maximal
torus. The changes $x_i\mapsto \widetilde{x}_i$, $i\le8$, are orthogonal, so
their Jacobians are one even when $Y$ is large.

Let $u_F$ denote the fermionic representation of $SU(N)$. A slice
spinor must satisfy the combined residual torus condition
\begin{equation}
 \Phi(\lambda,t^{\dagger}\widetilde{x} t)=u_F(t)^{\dagger}\Phi(\lambda,\widetilde{x}),
       \qquad t\in\mathbb T.
 \label{eq:weyl-torus-condition}
\end{equation}
For such a spinor, define
\begin{equation}
 (\mathcal U_N\Phi)(x)
   =C_{\mathrm W,N}^{-1/2}\mathcal V(\lambda)^{-1}
                              u_F(v)\Phi(\lambda,\widetilde{x}).
 \label{eq:weyl-lift}
\end{equation}
Replacing $v$ by $vt$ leaves this expression unchanged. Its gauge
equivariance is precisely the physical Gauss condition. Equation
\eqref{eq:weyl-measure} gives the exact isometry
\begin{equation}
 \langle\mathcal U_N\Phi,\mathcal U_N\widetilde\Phi\rangle
       =\int\langle\Phi,\widetilde\Phi\rangle
                         \,\dd\lambda\,\dd Z\,\dd Y.
 \label{eq:weyl-isometry}
\end{equation}
The ordering in \eqref{eq:weyl-ordered-chamber} removes Weyl
overcounting. There is consequently no further projection of the
Cartan spinor onto Weyl-invariant vectors.

For $a<b$ use the two normalized Hermitian generators
\begin{equation}
 T_{ab}^1=\frac{E_{ab}+E_{ba}}{\sqrt2},\qquad
 T_{ab}^2=\frac{\ii (E_{ab}-E_{ba})}{\sqrt2}.
 \label{eq:weyl-root-generators}
\end{equation}
For a traceless Hermitian generator $\mathsf A$, write
$u_F(e^{\ii t\mathsf A})=e^{\ii tG_{\mathsf A}}$, and define
\begin{equation}
 \mathcal L_{\mathsf A}\Phi
   =\ii \left.\frac{\dd}{\dd t}
       \Phi(\lambda,e^{\ii t\mathsf A}\widetilde{x} e^{-\ii t\mathsf A})
                         \right|_{t=0}.
 \label{eq:weyl-orbital-generator}
\end{equation}
This sign convention makes the angular derivative in the lift
$\ii (\mathcal L_{\mathsf A}+G_{\mathsf A})$.

For $\mathcal L_{ab}^A=\mathcal L_{T_{ab}^A}$ and $G_{ab}^A=G_{T_{ab}^A}$, the full kinetic form is
\begin{align}
 K[\mathcal U_N\Phi]
 =\frac12\int\bigg(&|\nabla_\lambda\Phi|^2
      +\sum_{i=1}^8|\nabla_{\widetilde{x}_i}\Phi|^2\notag\\
      &+\sum_{a<b}\sum_{A=1}^2\frac1{\omega_{ab}^2}
           |(\mathcal L_{ab}^A+G_{ab}^A)\Phi|^2\bigg)
                                    \,\dd\lambda\,\dd Z\,\dd Y.
 \label{eq:weyl-full-kinetic}
\end{align}

Here and below this identity is first applied to smooth slice
functions with compact $\lambda$ support away from collisions and
sufficient decay in the other variables. To verify the angular term,
vary $x_9$ in the direction $\ii [\mathsf A,\Lambda]$ while holding
the laboratory matrices $x_i$, $i\le8$, fixed. Then the body
coordinates rotate in the opposite direction to $v$, producing both
terms in \eqref{eq:weyl-orbital-generator}. Moreover,
\[
 \|\ii [T_{ab}^A,\Lambda]\|_{\mathrm{HS}}^2
       =\omega_{ab}^2.
\]
The Cartan and root directions of $x_9$ are mutually orthogonal,
and each $x_i$, $i\le8$, has its ordinary flat gradient. This proves
that \eqref{eq:weyl-full-kinetic} includes all coordinate cross terms.

For completeness, the radial Jacobian produces no additional
potential. Integration by parts gives
\[
 \int\mathcal V^2|\nabla_\lambda(\mathcal V^{-1}\Phi)|^2
 =\int|\nabla_\lambda\Phi|^2
   +\int\frac{\Delta_{\mathfrak t}\mathcal V}{\mathcal V}|\Phi|^2.
\]
The Vandermonde is an alternating polynomial of the least possible
degree. Its Laplacian is alternating of degree two less, and is
therefore zero. Since the Vandermonde is invariant under common
translation of all $\lambda_a$, the same statement holds for the
trace-zero Laplacian $\Delta_{\mathfrak t}$. There are no boundary
terms because the $\lambda$ support avoids collisions.

\subsection{The oscillator factor and the Cartan fermion space}
\label{subsec:weyl-sea}

For each pair $a<b$, expand the eight matrices $Y_i$ in the two
real root directions \eqref{eq:weyl-root-generators}. The resulting
vector $y_{ab}$ has sixteen real coordinates, with
$\sum_i\operatorname{Tr}Y_i^2=\sum_{a<b}|y_{ab}|^2$. For a width
$\sigma>0$ define the normalized functions
\begin{align}
 \Omega_\lambda(Y)
 &=\prod_{a<b}\left(\frac{\omega_{ab}}\pi\right)^4
       \exp\left(-\frac12\sum_{a<b}\omega_{ab}|y_{ab}|^2\right),
 \label{eq:weyl-fast-gaussian}\\
 \zeta_\sigma(Z)
 &=(\pi\sigma^2)^{-2(N-1)}
       \exp\left(-\frac1{2\sigma^2}
                          \sum_{i=1}^8\operatorname{Tr}Z_i^2\right).
 \label{eq:weyl-cartan-gaussian}
\end{align}
The covariance of each real fast coordinate is $(2\omega_{ab})^{-1}$;
the covariance of each orthonormal diagonal coordinate is
$\sigma^2/2$.

Choose a basis in which $\Gamma_9$ has eight $+1$ and eight $-1$
eigenvalues. Pair real fermions within each of these two eigenspaces.
This realizes the fermionic space as the exterior algebra of eight
complex adjoint species,
\[
 \mathcal F_N\simeq\bigwedge\nolimits^\bullet
      \bigl(\mathfrak{sl}_N(\mathbb C)\otimes\mathbb C^8\bigr),
 \qquad
 u_F(g)=\bigwedge\nolimits^\bullet
      (\operatorname{Ad}_g\otimes I_8).
\]
The vacuum is invariant. The half-trace normal-ordering term vanishes
for each adjoint one-particle generator, so this action has the
prescribed Clifford generators and hence agrees with the fermionic
representation of the connected group $SU(N)$. In particular,
$u_F(z)=I$ for every $z\in Z(SU(N))$. In four species fill every root mode $E_{ab}$ with
$a<b$; in the other four fill every mode $E_{ba}$ with $a<b$. Choose
the assignment to the two signs of $\Gamma_9$ so that the occupied
modes have negative diagonal fermionic energy. Denote the resulting
unit root vector by $\xi_{\mathrm R}$. All Cartan modes are left free,
and their Fock space is $\mathcal F_{\mathrm C,N}$ in
\eqref{eq:weyl-trial-isometry}.

The weights of the four positive-root seas cancel those of the four
negative-root seas, and every Cartan mode has weight zero. Together
with the invariant vacuum, this gives
\[
 u_F(t)(\xi_{\mathrm R}\otimes\eta)
     =\xi_{\mathrm R}\otimes\eta
 \qquad(t\in\mathbb T,\ \eta\in\mathcal F_{\mathrm C,N}).
\]
Thus every torus element, including the center, acts trivially on
the entire root-Cartan subspace. The bosonic factors in
\eqref{eq:weyl-fast-gaussian}--\eqref{eq:weyl-cartan-gaussian} are
separately torus invariant. For any normalized real smooth $f$ on
the chamber, with compact support away from collisions, the slice
\begin{equation}
 \Phi_\eta
   =f(\lambda)\zeta_\sigma(Z)\Omega_\lambda(Y)
                  (\xi_{\mathrm R}\otimes\eta)
 \label{eq:weyl-uncut-slice}
\end{equation}
therefore satisfies \eqref{eq:weyl-torus-condition}.

There is no normal-ordering constant in the second-quantized adjoint
generator, since its one-particle trace is zero. The diagonal fermionic
potential acts on the entire root-Cartan subspace as
\begin{equation}
 V_F(\Lambda e_9)(\xi_{\mathrm R}\otimes\eta)
    =-8\sum_{a<b}\omega_{ab}
                         (\xi_{\mathrm R}\otimes\eta).
 \label{eq:weyl-fast-fermion-energy}
\end{equation}
The sixteen real oscillators for each pair have total zero-point
energy $8\omega_{ab}$. Consequently their kinetic energy and the
$[\Lambda,Y_i]$ potential cancel \eqref{eq:weyl-fast-fermion-energy}
exactly. Every remaining fermion term is linear in one $\widetilde{x}_i$.
The common bosonic probability density is even under $\widetilde{x}_i\mapsto-\widetilde{x}_i$,
so its matrix element between any two Cartan vectors integrates to
zero. This parity assertion also holds after a common radial cutoff.

\subsection{Energy contributions beyond quadratic cancellation}
\label{subsec:weyl-fermion-compression}
\label{subsec:weyl-exact-energy}

Let
\[
 P_{\mathrm R}=|\xi_{\mathrm R}\rangle
                     \langle\xi_{\mathrm R}|\otimes I_{\mathrm C}.
\]
For either real root generator in \eqref{eq:weyl-root-generators},
we claim the operator identities
\begin{equation}
 P_{\mathrm R}G_{ab}^AP_{\mathrm R}=0,
 \qquad
 P_{\mathrm R}(G_{ab}^A)^2P_{\mathrm R}
       =8(b-a)P_{\mathrm R}.
 \label{eq:weyl-fermion-compression}
\end{equation}
In particular, these are identities on the full Cartan Fock space,
including vectors entangled between its eight species.

It suffices to calculate one species with all positive roots filled.
The gauge generator is the second quantization of
$\operatorname{ad}_{T_{ab}^A}$. Set
$H_{ab}=(E_{aa}-E_{bb})/\sqrt2$, and denote the Cartan annihilator
in this unit direction by $c_h$. For $A=1$,
\[
 [T_{ab}^1,H_{ab}]=-E_{ab}+E_{ba},\qquad
 [T_{ab}^1,E_{ab}]=-H_{ab},\qquad
 [T_{ab}^1,E_{ba}]=H_{ab}.
\]
The root-Cartan part of the generator therefore creates either a
hole in the occupied root and a Cartan particle, or a particle in
the empty opposite root and a Cartan hole. These two outputs have
orthogonal root occupation patterns. Their combined squared norm,
for an arbitrary Cartan vector $\eta$, is
\begin{equation}
 \|c_h^{\dagger}\eta\|^2+\|c_h\eta\|^2
 =\langle\eta,(c_hc_h^{\dagger}+c_h^{\dagger}c_h)\eta\rangle
 =\|\eta\|^2.
 \label{eq:weyl-cartan-CAR}
\end{equation}
The imaginary generator changes only phases and has the same norm.

For each $c$ strictly between $a$ and $b$, there are two further
root particle-hole channels. Each has amplitude of absolute value
$1/\sqrt2$, and their combined squared norm is $\|\eta\|^2$.
If $c$ is outside this interval, the two connected root modes are
both filled or both empty, and contribute zero. All these output
occupation patterns are mutually orthogonal and orthogonal to the
root-Cartan outputs. Thus one species contributes
$[1+(b-a-1)]\|\eta\|^2=(b-a)\|\eta\|^2$.
The negative-root sea gives the same result. Outputs produced by
different species have different root occupations, so cross terms
between species vanish even if $\eta$ is entangled. This proves the
second identity in \eqref{eq:weyl-fermion-compression}; the first
follows because each nonzero output changes a root occupation.

It follows from \eqref{eq:weyl-full-kinetic} that the fermionic angular
contribution is the scalar
\begin{equation}
 K_{\mathrm{ang},F}(\lambda)
    =8\sum_{a<b}\frac{b-a}{\omega_{ab}^2}.
 \label{eq:weyl-fermion-angular-energy}
\end{equation}
The boson-fermion angular cross terms vanish by
$P_{\mathrm R}G_{ab}^AP_{\mathrm R}=0$. This is an operator
statement and does not rely on averaging over a basis of Cartan states.

The remaining contributions come from width derivatives, bosonic
angles and quartic terms.

For one normalized sixteen-dimensional oscillator factor,
\[
 \partial_\omega\Omega
      =\left(\frac4\omega-\frac{|y|^2}2\right)\Omega,
 \qquad
 \langle\Omega,\partial_\omega\Omega\rangle=0,
 \qquad
 \|\partial_\omega\Omega\|^2=\frac2{\omega^2}.
\]
The gradient of $\omega_{ab}$ in the trace-zero Cartan space has
squared norm two. Independence of different pairs and the zero
first derivative of each normalization show that all cross terms
between different pair derivatives, and between these derivatives
and $\nabla f$, vanish. Hence
\begin{equation}
 \frac12\int|\nabla_\lambda(f\Omega_\lambda)|^2
       =K_f+2\int|f|^2J_2,
 \qquad
 K_f=\frac12\int|\nabla f|^2,
 \qquad
 J_p=\sum_{a<b}\omega_{ab}^{-p}.
 \label{eq:weyl-width-energy}
\end{equation}
The diagonal transverse kinetic energy is $2(N-1)/\sigma^2$.

To compute the bosonic angular term, first consider two independent
real Gaussian coordinates with precisions $u$ and $v$. If an
infinitesimal rotation has angular speed $b$, its derivative of the
Gaussian amplitude is, up to sign, $b(u-v)q_1q_2$ times that
amplitude. Its squared norm is
\[
 \frac{b^2}{4}\,\mathcal D(u,v),
 \qquad \mathcal D(u,v)=\frac{(u-v)^2}{uv}.
\]
For fixed $T_{ab}^A$, the Cartan direction $H_{ab}$ rotates against
the complementary real root direction with speed $\sqrt2$. For
each third color $c$ there are two root-root blocks with speed
$1/\sqrt2$. Summing the contributions of eight independent spatial
matrices gives, for either $A$,
\begin{equation}
 \|\mathcal L_{ab}^A(\zeta_\sigma\Omega_\lambda)\|^2
 =4\mathcal D(\sigma^{-2},\omega_{ab})
    +2\sum_{c\ne a,b}\mathcal D(\omega_{ac},\omega_{bc}).
 \label{eq:weyl-boson-angular-variance}
\end{equation}
The cross terms between the blocks vanish because distinct centered
Gaussian quadratic monomials are orthogonal. Thus
\begin{align}
 K_{\mathrm{ang},B}(\lambda)
 &=4\sigma^2\sum_{a<b}
             \frac{(\omega_{ab}-\sigma^{-2})^2}{\omega_{ab}^3}
   +2\sum_{a<b}\sum_{c\ne a,b}
       \frac{(\omega_{ac}-\omega_{bc})^2}
            {\omega_{ab}^2\omega_{ac}\omega_{bc}}.
 \label{eq:weyl-exact-boson-angular}
\end{align}
In particular, the inverse-cubic-gap term is present. Writing
$S_a=\sum_{b\ne a}\omega_{ab}^{-1}$, the reverse triangle
inequality gives
\begin{equation}
 K_{\mathrm{ang},B}
   \le\sum_aS_a^2+4\sigma^2J_1+4\sigma^{-2}J_3.
 \label{eq:weyl-boson-angular-bound}
\end{equation}
Indeed, the second term in \eqref{eq:weyl-exact-boson-angular}
is at most
$2\sum_{a<b,c\ne a,b}(\omega_{ac}\omega_{bc})^{-1}
=\sum_aS_a^2-2J_2$, and expanding the first term gives
$4\sigma^2J_1-8J_2+4\sigma^{-2}J_3$.

It remains to compute the potential involving only $\widetilde{x}_1,\ldots,\widetilde{x}_8$.
For $i\ne j$,
\begin{equation}
 \mathbb E\|[\widetilde{x}_i,\widetilde{x}_j]\|_{\mathrm{HS}}^2
       =2\sigma^2J_1+\frac12\sum_aS_a^2.
 \label{eq:weyl-two-matrix-wick}
\end{equation}
Here the $ZZ$ commutator is zero. The two mixed terms satisfy
$\mathbb E\|[Z_i,Y_j]\|^2
=\mathbb E\|[Y_i,Z_j]\|^2=\sigma^2J_1$,
since $\mathbb E(z_{ia}-z_{ib})^2=\sigma^2$.
Their mutual cross term and their cross terms with $[Y_i,Y_j]$
vanish by independence and centering.

For the pure $YY$ term, two real generators of the same edge have
commutator squared norm two. Their Wick contractions contribute
$\omega_{ab}^{-2}$. Two distinct root edges sharing one color
have four real pairings, each with commutator squared norm $1/2$;
including the two orders gives the contribution
$(\omega_e\omega_{e'})^{-1}$ for each unordered pair of such
edges. Disjoint root edges commute. Therefore
\begin{align}
 \mathbb E\|[Y_i,Y_j]\|^2
 &=J_2+\sum_{a<b<c}\left(
     \frac1{\omega_{ab}\omega_{ac}}
    +\frac1{\omega_{ab}\omega_{bc}}
    +\frac1{\omega_{ac}\omega_{bc}}\right)\notag\\
 &=\frac12\sum_aS_a^2,
 \label{eq:weyl-YY-wick}
\end{align}
which proves \eqref{eq:weyl-two-matrix-wick}. There are twenty-eight
unordered pairs of transverse spatial matrices and a potential
coefficient $1/2$ for each pair. Consequently the entire remaining
potential is
\begin{equation}
 \mathbb E V_\perp=28\sigma^2J_1+7\sum_aS_a^2.
 \label{eq:weyl-quartic-energy}
\end{equation}

Inserting these matrix elements in the Hamiltonian gives the exact mean energy before the radial restriction:
\begin{align}
 h[\mathcal U_N\Phi_\eta]
 &=E(f,\sigma)\|\eta\|^2,\notag\\
 E(f,\sigma)
 &=K_f+\frac{2(N-1)}{\sigma^2}\notag\\
&\quad+\int|f|^2\left[
      2J_2+K_{\mathrm{ang},B}
      +8\sum_{a<b}\frac{b-a}{\omega_{ab}^2}
      +28\sigma^2J_1+7\sum_aS_a^2\right]\,\dd\lambda.
 \label{eq:weyl-exact-compression}
\end{align}

Equivalently, the compression equals $E(f,\sigma)I_{\mathrm C}$
as a sesquilinear form, by polarization. A useful upper bound is
\begin{align}
 E(f,\sigma)\le K_f+\frac{2(N-1)}{\sigma^2}
 +\int|f|^2\left[
     8\sum_aS_a^2+32\sigma^2J_1+2J_2+4\sigma^{-2}J_3
     +8\sum_{a<b}\frac{b-a}{\omega_{ab}^2}\right]\,\dd\lambda.
 \label{eq:weyl-total-upper-bound}
\end{align}
Every term in this calculation is an exact matrix element of the
full Hamiltonian before the final inequality is taken.

\subsection{A product wave packet in adjacent gaps}
\label{subsec:weyl-gap-bump}

Fix a real $\chi\in C_c^\infty((1,2))$ with
$\int\chi^2=1$, and set $c_\chi=\int|\chi'|^2$.
The adjacent gaps $g_j=\lambda_{j+1}-\lambda_j$, $1\le j\le N-1$,
are linear coordinates on the trace-zero Cartan space. If $B$ is
the matrix with rows $e_{j+1}-e_j$, then $BB^{\mathsf T}$ is the
tridiagonal matrix with diagonal two and off-diagonal minus one.
Its determinant is $N$. Hence
\begin{equation}
 \dd\lambda=N^{-1/2}\prod_{j=1}^{N-1}\dd g_j.
 \label{eq:weyl-gap-jacobian}
\end{equation}
For $s>0$, the function
\begin{equation}
 f^{\mathrm{gap}}_s(\lambda)
   =N^{1/4}s^{-(N-1)/2}
         \prod_{j=1}^{N-1}\chi(g_j/s)
 \label{eq:weyl-gap-packet}
\end{equation}
is therefore normalized. Its support is compact and satisfies
\begin{equation}
 s(b-a)\le\omega_{ab}\le2s(b-a),\qquad a<b.
 \label{eq:weyl-gap-comparability}
\end{equation}
The support is a positive distance from every collision hyperplane
for each finite $N$.

This packet has a direct kinetic estimate without a tail argument.
The Cartan gradient of $g_j$ is $e_{j+1}-e_j$ and has squared norm
two. For $j\ne k$, the integral of the cross term between the two
product derivatives contains $\int\chi\chi'=0$. It follows that
\begin{equation}
 K_{f^{\mathrm{gap}}_s}=\frac{(N-1)c_\chi}{s^2}.
 \label{eq:weyl-gap-kinetic}
\end{equation}
The exact trace-zero identity
$\sum_a\lambda_a^2=N^{-1}\sum_{a<b}(\lambda_a-\lambda_b)^2$
and
$\sum_{r=1}^{N-1}(N-r)r^2=N^2(N^2-1)/12$
give the deterministic bounds
\begin{equation}
 \frac{s^2N(N^2-1)}{12}
     \le |\lambda|^2
     \le\frac{s^2N(N^2-1)}3
 \qquad\hbox{on }\operatorname{supp}f^{\mathrm{gap}}_s.
 \label{eq:weyl-diagonal-radius}
\end{equation}

Take $\sigma^2=s^{-1}$ and write $H=H_{N-1}=\sum_{r=1}^{N-1}r^{-1}$.
On the packet support,
\begin{align}
 J_1&\le Ns^{-1}H,&
 J_p&\le Ns^{-p}\zeta(p)\quad(p>1),\notag\\
 \sum_aS_a^2&\le4Ns^{-2}H^2,&
 \sum_{a<b}\frac{b-a}{\omega_{ab}^2}&\le Ns^{-2}H.
 \label{eq:weyl-inverse-gap-sums}
\end{align}
Equations \eqref{eq:weyl-total-upper-bound} and
\eqref{eq:weyl-gap-kinetic} now yield the explicit estimate
\begin{equation}
 E_s:=E(f^{\mathrm{gap}}_s,s^{-1/2})
 \le\frac N{s^2}\left[
 c_\chi+32H^2+40H+2\zeta(2)+4\zeta(3)\right]+2Ns.
 \label{eq:weyl-explicit-energy-bound}
\end{equation}
The mean squared radius of the same normalized state is
\begin{align}
 \mathbb E R^2
 &=\int|f^{\mathrm{gap}}_s|^2
      \left[|\lambda|^2+\frac{4(N-1)}s+8J_1\right]\,\dd\lambda
       \le\mathcal M_{N,s},\notag\\
 \mathcal M_{N,s}
 &:=\frac{s^2N(N^2-1)}3+\frac{4(N-1)}s+\frac{8NH}s.
 \label{eq:weyl-radius-bound}
\end{align}
All constants displayed so far are independent of $N$ and $s$.

The parameters are those chosen in \eqref{eq:weyl-parameters}. In the appendices we abbreviate $L_N=\log(4N)$.
Since $H_{N-1}\le L_N$, \eqref{eq:weyl-explicit-energy-bound}
implies
\begin{equation}
 E_{s_N}\le C_E N^{23/18}L_N,
 \qquad
 \mathcal M_{N,s_N}\le C_M N^{49/18}L_N,
 \label{eq:weyl-optimized-estimates}
\end{equation}
where, for example, one may take
$C_E=c_\chi+74+2\zeta(2)+4\zeta(3)$ and $C_M=13$.
The powers follow from
$Ns_N^{-2}=N^{23/18}/L_N$ and
$s_N^2N^3=N^{49/18}L_N$.
The minimum gap tends to zero as $N$ grows. This causes no loss of
validity: the coordinate formula holds at every simple spectrum,
and every inverse-gap contribution, including $J_3$, has been
retained and bounded. The estimate is not a Born--Oppenheimer expansion.

\subsection{A common compact cutoff, shape, and the min--max conclusion}
\label{subsec:weyl-common-cutoff}

Choose a fixed smooth $a:[0,\infty)\to[0,1]$ with $a=1$ on
$[0,1]$, $a=0$ on $[2,\infty)$, and $|a'|\le C_a$. Let
\begin{equation}
 A_{N,s}^2=2\mathcal M_{N,s},\qquad
 a_{N,s}(x)=a(R/A_{N,s}).
 \label{eq:weyl-radial-cutoff}
\end{equation}
For every unit $\eta$, Markov's inequality and
\eqref{eq:weyl-radius-bound} give
\begin{equation}
 p_{N,s}:=\|a_{N,s}\mathcal U_N\Phi_\eta\|^2
             \ge\frac12.
 \label{eq:weyl-cutoff-norm}
\end{equation}
The same scalar $p_{N,s}$ works for all $\eta$. In fact, the
pointwise unitarity of $u_F(v)$ implies
\begin{equation}
 \langle a_{N,s}\mathcal U_N\Phi_\eta,
         a_{N,s}\mathcal U_N\Phi_\nu\rangle
       =p_{N,s}\langle\eta,\nu\rangle.
 \label{eq:weyl-cutoff-Gram}
\end{equation}
Define
\begin{equation}
 \mathcal T_{N,s}\eta
      =p_{N,s}^{-1/2}a_{N,s}\mathcal U_N\Phi_\eta,
 \qquad \mathcal T_N=\mathcal T_{N,s_N}.
 \label{eq:weyl-final-isometry}
\end{equation}
This proves the exact isometry, including arbitrary Cartan
superpositions, after the cutoff.

The physical supercharges satisfy the multiplier rule
$Q_\alpha(a\psi)=aQ_\alpha\psi
-\ii C_\alpha(\nabla a)\psi$ and the Clifford norm identity
$\|C_\alpha(v)\zeta\|^2=|v|^2\|\zeta\|^2/2$.
Using the supercharge form identity and
$\|u+v\|^2\le2\|u\|^2+2\|v\|^2$ gives, uniformly in $\eta$,
\begin{equation}
 h[a_{N,s}\mathcal U_N\Phi_\eta]
     \le\left(2E_s+\frac{C_a^2}{A_{N,s}^2}\right)\|\eta\|^2.
 \label{eq:weyl-cutoff-energy}
\end{equation}
The uncut states are in the physical form domain: their $\lambda$
support is compact and avoids collisions, and all polynomial and
derivative moments of the remaining Gaussians are finite. Thus the
multiplier rule is applicable. Alternatively it follows first on
compact approximations and then by form convergence.

On the cutoff support $R\le2A_{N,s}$, the additional potential satisfies
\[
 W_N\le\frac{4A_{N,s}^2}{\ell^2N^{13/9}}.
\]
After normalizing by \eqref{eq:weyl-cutoff-norm}, we obtain
\begin{equation}
 h_W[\mathcal T_{N,s}\eta]
 \le\left[
       4E_s+\frac{2C_a^2}{A_{N,s}^2}
         +\frac{4A_{N,s}^2}{\ell^2N^{13/9}}
       \right]\|\eta\|^2.
 \label{eq:weyl-final-form-bound}
\end{equation}
Substituting \eqref{eq:weyl-optimized-estimates} proves
\eqref{eq:weyl-subspace-energy}. The exponent of the additional-potential bound is
$49/18-13/9=23/18$. The upper support estimate follows from
$R\le2A_{N,s_N}$; the lower support estimate follows from
\eqref{eq:weyl-diagonal-radius}, which for $N\ge2$ gives
$R/\sqrt N\ge Ns_N/4$.

The construction is globally smooth. On the simple-spectrum set
one may choose smooth eigenvector frames locally; the torus
condition glues their lifts on overlaps. The packet vanishes in a
neighborhood of every collision stratum, so extension by zero
across the nonsimple locus is smooth. The radial cutoff makes the
support compact. Gauge equivariance then places the whole trial
space in the compact physical core.

The same calculation also yields the common mean energy
\eqref{eq:weyl-common-mean-energy} without relying on the uncut
oscillator cancellation. Write the normalized slice amplitude after
the cutoff as $\mathcal A(\lambda,\widetilde{x})$, so that the slice spinor is
$\mathcal A(\xi_{\mathrm R}\otimes\eta)$. All ordinary coordinate derivatives
in \eqref{eq:weyl-full-kinetic} give a scalar matrix element times
$\langle\eta,\nu\rangle$. In the angular term the mixed matrix elements
vanish by the first identity in \eqref{eq:weyl-fermion-compression},
and the fermionic square gives $8(b-a)$ for the root pair $a<b$
by the second identity there. The bosonic angular square also factors
out the Cartan inner product. The diagonal fermionic potential acts
as a scalar, by \eqref{eq:weyl-fast-fermion-energy}, and the remaining
fermionic terms integrate to zero because the squared slice amplitude
is even under each transverse matrix reflection. The bosonic potential
and the additional potential are scalar multiplication operators; no
reflection symmetry of the additional potential is needed. Thus the full energy form
on this subspace is proportional to the Cartan inner product.
The trial vectors are in the operator domain: they belong to the
compact physical core of $h_N$, and the additional potential is bounded on their
support, so that the form sum acts on them as $h_N+W_N$.
Nonnegativity and \eqref{eq:weyl-final-form-bound} give the stated
bounds on $\epsilon_{N,W}$.

To prove the shape estimate, the largest eigenvalue of the spatial
Gram matrix is at least its ninth diagonal entry. Consequently
\begin{equation}
 \tau_1(x)\le
       \frac{\sum_{i=1}^8\operatorname{Tr}x_i^2}{R^2}
       \le\frac{\sum_{i=1}^8\operatorname{Tr}\widetilde{x}_i^2}{|\lambda|^2}.
 \label{eq:weyl-shape-pointwise}
\end{equation}
On the support, $|\lambda|^2\ge s^2N^3/16$. The uncut numerator
has mean at most $4N(1+2H)/s$, and the common normalization increases this estimate by
at most a factor two. Therefore
\begin{equation}
 \langle\tau_1\rangle_{\mathcal T_{N,s}\eta}
       \le\frac{128(1+2H)}{s^3N^2}
       \le\frac{384H}{s^3N^2},\qquad\|\eta\|=1.
 \label{eq:weyl-shape-before-parameters}
\end{equation}
With \eqref{eq:weyl-parameters}, this is at most
$384N^{-19/12}/\sqrt{L_N}$, proving \eqref{eq:weyl-shape}.

Since $\mathcal T_N^{\dagger}\mathcal T_N=I$, the density operator
\eqref{eq:weyl-density} has exactly $d_{\mathrm C,N}$ nonzero
eigenvalues, each equal to $d_{\mathrm C,N}^{-1}$. Its purity and entropy follow directly from these eigenvalues.
For a mixture with probabilities $p_A$ in the orthonormal basis $\Psi_A$, the purity $\Tr\varrho^2=\sum_A p_A^2$ provides another measure of
mixing: it is one for a pure state and $1/d_{\mathrm C,N}$ for the equal
mixture. The second
R\'enyi entropy is defined as $S_2=-\log\Tr\varrho^2$. Hence in our equal
mixture the two entropies agree:
\begin{equation}
 \Tr\varrho_N^2=2^{-8(N-1)},\qquad
 S_2(\varrho_N)=S(\varrho_N)=8(N-1)\log2.
 \label{eq:weyl-purity}
\end{equation}
Since every normalized superposition has energy at most $\overline E_N$,
the variational principle also implies that
\begin{equation}
 \text{dimension of the spectral subspace for }[0,\overline E_N]
 \;\ge 2^{8(N-1)}.
 \label{eq:weyl-spectral-rank}
\end{equation}
This does not require a discrete spectrum or a finite-dimensional spectral
subspace.

The energy and shape bounds hold for this density operator by linearity. If one chooses
to restrict the physical space to a single fermion-parity sector,
the same argument gives dimension $2^{8(N-1)-1}$ instead; the
ordinary BFSS physical space used here contains both parities.

Finally, let $P=\mathbf1_{[0,\overline E_N]}(h_{N,W})$. If
$\operatorname{rank}P<d_{\mathrm C,N}$, the restriction of $P$ to
$\operatorname{Ran}\mathcal T_N$ has a nonzero kernel. A unit
vector $\psi$ in that kernel has spectral measure supported in
$(\overline E_N,\infty)$, and hence
\[
 h_W[\psi]-\overline E_N
       =\int_{(\overline E_N,\infty)}
                         (t-\overline E_N)\,\dd\mu_\psi(t)>0.
\]
This contradicts the bound on the entire trial subspace and proves
\eqref{eq:weyl-spectral-rank}. This completes the derivation of the state-count bound.

\subsection{The quartic energy of a general commuting-background Gaussian}
\label{subsec:weyl-general-quartic}

The same Wick calculation has a useful formulation for arbitrary
commuting backgrounds. Its conclusion concerns the specified
Gaussian family, rather than all physical states.

\begin{proposition}[Quartic expectation at a commuting background]
\label{prop:weyl-quartic-floor}
Let $r_a\in\mathbb R^9$ be distinct points with $\sum_a r_a=0$,
and put
\[
 r_{ab}=|r_a-r_b|,\qquad
 n_{ab}=\frac{r_a-r_b}{r_{ab}},\qquad
 P_{ab}=I-n_{ab}n_{ab}^{\mathsf T},\qquad
 C_{ab}=\frac{P_{ab}}{2r_{ab}}.
\]
For each edge $a<b$, let its two real root-coordinate vectors in
$\mathbb R^9$ be independent centered Gaussians with covariance
$C_{ab}$, and take different edges independently. Thus each edge
has sixteen real physical transverse oscillator coordinates. For
$V_4(Y)=\frac14\sum_{i,j}\|[Y_i,Y_j]\|_{\mathrm{HS}}^2$,
\begin{align}
 \mathbb E V_4
 ={}&14\sum_{a<b}r_{ab}^{-2}\notag\\
 &+\frac14\sum_c\sum_{\substack{a<b\\a,b\ne c}}
        \frac{57-(n_{ca}\cdot n_{cb})^2}{r_{ca}r_{cb}}.
 \label{eq:weyl-general-quartic}
\end{align}
If $S_a=\sum_{b\ne a}r_{ab}^{-1}$ and $J_2=\sum_{a<b}r_{ab}^{-2}$,
then
\begin{equation}
 7\sum_aS_a^2\le\mathbb E V_4
      \le\frac{57}{8}\sum_aS_a^2-\frac14J_2.
 \label{eq:weyl-quartic-sandwich}
\end{equation}
In particular, with $L_{\mathrm{rms}}^2=N^{-1}\sum_a|r_a|^2$,
\begin{equation}
 \mathbb E V_4\ge\frac72\frac{(N-1)^3}{L_{\mathrm{rms}}^2}.
 \label{eq:weyl-general-quartic-floor}
\end{equation}
\end{proposition}

\begin{proof}
Use a real off-diagonal color basis and write $C_A$ for the spatial
covariance belonging to a real root mode. We write $\Tr_9$ for the
unnormalized trace over the nine spatial indices. Distinct color modes
are independent. Wick contraction, with antisymmetry of $f_{ABC}$,
gives
\begin{equation}
 \mathbb E V_4
 =\frac14\sum_{A,B,C}f_{ABC}^2
       \left[(\Tr_9 C_A)(\Tr_9 C_B)
                    -\Tr_9(C_AC_B)\right].
 \label{eq:weyl-general-Wick-identity}
\end{equation}
For a single edge, the two real root generators have commutator
squared norm two. Including both orders in
\eqref{eq:weyl-general-Wick-identity} leaves the coefficient one
in front of
\[
 (\Tr_9 C_{ab})^2-\Tr_9(C_{ab}^2)
     =\frac{8^2-8}{4r_{ab}^2}=\frac{14}{r_{ab}^2}.
\]
For two distinct edges sharing a vertex, the four real pairings
and their two orders likewise leave coefficient one in front of
the corresponding covariance expression. Since
\[
 \Tr_9(P_eP_{e'})
     =7+(n_e\cdot n_{e'})^2,
\]
that expression is
\[
 (\Tr_9 C_e)(\Tr_9 C_{e'})
       -\Tr_9(C_eC_{e'})
     =\frac{57-(n_e\cdot n_{e'})^2}{4r_er_{e'}}.
\]
Disjoint root edges commute. This proves
\eqref{eq:weyl-general-quartic}. Since
$0\le(n_e\cdot n_{e'})^2\le1$ and
$\sum_aS_a^2=2J_2+2\sum_c\sum_{a<b,\ a,b\ne c}(r_{ca}r_{cb})^{-1}$,
the two bounds in \eqref{eq:weyl-quartic-sandwich} follow. The
lower bound is an equality for collinear backgrounds.

Let $m=N(N-1)/2$. The trace-zero condition implies
$\sum_{a<b}r_{ab}^2=N^2L_{\mathrm{rms}}^2$. Convexity of
$t\mapsto t^{-1/2}$ gives
\[
 \sum_{a<b}r_{ab}^{-1}
     \ge\frac{m^{3/2}}{N L_{\mathrm{rms}}}.
\]
By Cauchy--Schwarz,
\[
 \sum_aS_a^2\ge\frac1N\left(2\sum_{a<b}r_{ab}^{-1}\right)^2
       \ge\frac{(N-1)^3}{2L_{\mathrm{rms}}^2}.
\]
Combining this with the lower bound in
\eqref{eq:weyl-quartic-sandwich} proves
\eqref{eq:weyl-general-quartic-floor}.
\end{proof}

The floor holds without a uniform lower bound on all pair
distances and without an assumption that all pair distances are
comparable. At $L_{\mathrm{rms}}\asymp N^{2/9}$ it is of order
$N^{23/9}$. It is a lower bound on a particular positive quartic
matrix element of the uncorrected factorized oscillator Gaussian.
Fermionic correlations, virtual excitations, and changes of the
trial state are outside its assertion. It therefore gives neither
a universal lower bound on the full physical energy nor an
obstruction to more general correlated states.

\subsection{Independent transverse width in the undeformed model}
\label{subsec:weyl-undeformed-width}

When $W_N=0$, the packet can be spread farther along the commuting
valley without the additional potential contribution. The diagonal
transverse width can then increase enough to lower its kinetic energy,
while remaining small compared with the longitudinal extent. We keep
the same gap packet and physical lift, but now take $s>0$ and
$\sigma>0$ independently. All statements in this subsection concern
the undeformed Hamiltonian and hold for every normalized diagonal
fermion vector and every mixture in the constructed subspace.

Write $H=H_{N-1}$. The inverse-gap bounds depend only on the support
of $f_s^{\mathrm{gap}}$, not on $\sigma$. Substitution in
\eqref{eq:weyl-total-upper-bound} therefore gives, for $N\ge2$,
\begin{align}
 E(f_s^{\mathrm{gap}},\sigma)&\le E^*_{N,s,\sigma},\notag\\
 E^*_{N,s,\sigma}
 &:=N\left[
 \frac{c_\chi+32H^2+8H+2\zeta(2)}{s^2}
 +\frac2{\sigma^2}
 +\frac{32\sigma^2H}{s}
 +\frac{4\zeta(3)}{\sigma^2s^3}\right].
 \label{eq:wzero-energy-finiteN}
\end{align}
Here each real diagonal coordinate has variance $\sigma^2/2$.
The coefficient $32$ of $\sigma^2J_1$ combines the bosonic angular
contribution $4$ and the quartic contribution $28$. The fermionic
angular contribution supplies $8H/s^2$ separately. The same coordinate
variances and the deterministic diagonal-radius bound give
\begin{align}
 \langle R^2\rangle_{\rm uncut}\le\mathcal M'_{N,s,\sigma}
 &:=\frac{s^2N(N^2-1)}3+4(N-1)\sigma^2+\frac{8NH}s,\notag\\
 (A')^2&=2\mathcal M'_{N,s,\sigma}.
 \label{eq:wzero-radius-finiteN}
\end{align}

Use the fixed radial profile $a$ of
Subsection~\ref{subsec:weyl-common-cutoff}, now evaluated at $R/A'$.
Its squared norm $p$ is at least $1/2$ and is independent of the
diagonal fermion vector. The normalized map
$\mathcal T^{(0)}_{N,s,\sigma}\eta
=p^{-1/2}a(R/A')\mathcal U_N\Phi_\eta$ is an isometry. The proof
in that subsection applies without a width restriction: at each
finite $s,\sigma$, the eigenvalue support avoids collisions and all
Gaussian derivative moments are finite; after the radial restriction
the states belong to the compact physical core. The residual torus
condition and the fermionic compression identities are unchanged.
The radial profile also preserves the transverse reflection parity.
Consequently the coordinate density and the mean energy remain
independent of the normalized diagonal fermion vector, including
arbitrary superpositions. In particular,
\begin{align}
 (\mathcal T^{(0)}_{N,s,\sigma})^{\dagger}h_N
       \mathcal T^{(0)}_{N,s,\sigma}
 &=\epsilon_{N,s,\sigma}I,
 \qquad 0\le\epsilon_{N,s,\sigma}
 \le\overline E^{(0)}_{N,s,\sigma},\notag\\
 \overline E^{(0)}_{N,s,\sigma}
 &:=4E^*_{N,s,\sigma}+\frac{2C_a^2}{(A')^2},\notag\\
 \frac{Ns}4&\le\frac R{\sqrt N}\le\frac{2A'}{\sqrt N}
 \quad\hbox{on the support}.
 \label{eq:wzero-cutoff-bounds}
\end{align}
The first identity is a compression of the energy form and does not
make this subspace an eigenspace of $h_N$. The factor four in the
energy bound comes from the supercharge product rule followed by
$p^{-1}\le2$.

For a fixed $\gamma>0$, choose
\begin{equation}
 s=N^\gamma,\qquad \sigma^2=N^{\gamma/2},\qquad
 L_N=\log(4N).
 \label{eq:wzero-parameters}
\end{equation}
The four terms in \eqref{eq:wzero-energy-finiteN} are respectively
$O(N^{1-2\gamma}L_N^2)$, $O(N^{1-\gamma/2})$,
$O(N^{1-\gamma/2}L_N)$ and $O(N^{1-7\gamma/2})$.
Also $A'=\Theta(N^{3/2+\gamma})$, so the radial derivative contributes
only $O(N^{-3-2\gamma})$. Thus, with constants independent of $N$,
\begin{align}
 \overline E^{(0)}_{N,s,\sigma}
 &\le C_\gamma N^{1-\gamma/2}L_N,\notag\\
 c_\gamma N^{1+\gamma}\le\frac R{\sqrt N}
 &\le C'_\gamma N^{1+\gamma}
 \quad\hbox{on the support}.
 \label{eq:wzero-largeN}
\end{align}
The mean energy divided by $N^{7/9}$ therefore tends to zero for
$\gamma>4/9$. The mean energy itself tends to zero for $\gamma>2$,
and $N$ times the mean energy tends to zero for $\gamma>4$.
These are sufficient conditions, with strict inequalities at the
three thresholds. The example $\gamma=1$ gives a mean-energy bound
$O(N^{1/2}L_N)$ and normalized extent of order $N^2$.

For completeness, the geometric estimates can also be kept explicit.
Put $D_\perp=4(N-1)\sigma^2+8NH/s$. The uncut transverse squared
extent has mean at most $D_\perp$, and the common radial restriction
increases any nonnegative expectation by at most a factor two.
The pointwise shape bound and the probe perturbation argument of
Appendix~\ref{app:probe-geometry} then yield
\begin{align}
 \langle\tau_1\rangle
 &\le\frac{128\sigma^2}{s^2N^2}+\frac{256H}{s^3N^2},
 \label{eq:wzero-shape}\\
 \left\langle\left[
 \sup_{y\in\mathbb R^9}
 \frac{|m_D(y;x)-\operatorname{dist}(y,I_N(x))|}{Ns}
 \right]^2\right\rangle
 &\le\frac{128\sigma^2}{Ns^2}+\frac{256H}{Ns^3}+\frac2{N^2}.
 \label{eq:wzero-probe}
\end{align}
Indeed, $\tau_1\le16\sum_{i\le8}\Tr x_i^2/(s^2N^3)$,
$\|\sum_{i\le8}\Gamma_i\otimes x_i\|_{\rm op}^2
\le8\sum_{i\le8}\Tr x_i^2$, and the nearest eigenvalue is at
most $s$ from any point of the segment. For the parameters above,
\eqref{eq:wzero-shape} is
$O(N^{-2-3\gamma/2}+N^{-2-3\gamma}L_N)$.
At $\gamma=1$ the shape and probe bounds are respectively
$O(N^{-7/2})$ and $O(N^{-2})$.

The direct first moment of $NU$ is also controlled. All terms in the
Hamiltonian are separately finite on these smooth compact states.
Using $K\ge0$, $\|V_F\|\le C_NR$, $R\le2A'$ and
$R^4\ge s^4N^6/256$ gives
\begin{equation}
 \langle NU\rangle
 \le\frac{1024}{s^4N^5}
 \left(\overline E^{(0)}_{N,s,\sigma}+2C_NA'\right)
 =O(N^{-2-3\gamma}).
 \label{eq:wzero-NU}
\end{equation}
The last estimate uses \eqref{eq:wzero-parameters}; its leading
term is $C_NA'=O(N^{3+\gamma})$. At $\gamma=1$ the bound is
$O(N^{-5})$.

The endpoint concentration established in Appendix~\ref{app:probe-geometry}
is independent of the transverse width. Before the radial restriction,
$g_j/s$ are independent with density $\chi^2$ because both Gaussian
factors integrate to one at each $\lambda$. With
$\mu=\int t\chi(t)^2\dd t$ and
$v_\chi=\int(t-\mu)^2\chi(t)^2\dd t$, the normalized endpoint means
are $\mp\mu(N-1)/(2N)$ and their variances are
$v_\chi N^{-4}\sum_{j=1}^{N-1}j^2=O(N^{-1})$.
After the radial restriction the squared deviations from these
uncut means are at most twice as large. Thus the two endpoints divided
by $Ns$ converge in probability to $-\mu/2$ and $\mu/2$.
This and \eqref{eq:wzero-probe} describe geometry on the scale $Ns$;
the absolute adjacent gaps themselves grow for $\gamma>0$.

Finally, these states give a direct example for the weighted
supercharge condition. A local supercharge does not enlarge the
support of a smooth wave function. For every normalized vector
$\psi$ in the constructed subspace, set $R_{\min}=sN^{3/2}/4$.
Equation~\eqref{eq:weighted-defect-definition} therefore gives
\begin{equation}
 I[\psi]\le\frac{h[\psi]}{R_{\min}}
 \le\frac{\overline E^{(0)}_{N,s,\sigma}}{R_{\min}}
 =O(N^{-1/2-3\gamma/2}L_N).
 \label{eq:wzero-weighted-defect}
\end{equation}
For $N\ge4$ this supplies the additional hypothesis of the weighted
bounds in Section~\ref{sec:weighted-inverse}. It does not imply
proximity in norm to a BPS state. To see the distinction, keep $N$
fixed and instead let $s\to\infty$ with $\sigma^2=s^\nu$,
$0<\nu<1$. The same estimates give $h[\psi_s]\to0$ and
$R_{\min}\to\infty$. For any fixed normalized BPS state $\Omega$,
if one exists, Cauchy--Schwarz on the support gives
\begin{equation}
 |\langle\Omega,\psi_s\rangle|^2
 \le\int_{R\ge sN^{3/2}/4}\dd x\,|\Omega(x)|^2
 \longrightarrow0.
 \label{eq:wzero-fixedN-overlap}
\end{equation}
The bound holds uniformly over the normalized diagonal fermion
vectors, and in fact for any fixed square-integrable $\Omega$.
It describes escape to large radius at fixed rank, with small energy
form. It proves neither $\|h_N\psi_s\|\to0$ nor a uniform overlap
statement for BPS vectors $\Omega_N$ as $N$ varies. No BPS existence
or uniqueness assumption is needed for the construction itself.

\section{Probe geometry of the reference subspace}
\label{app:probe-geometry}

We derive eqs.~\eqref{eq:weyl-probe-NU} and \eqref{eq:weyl-probe-distance} using the physical
states and cutoff already constructed in
Appendix~\ref{app:weyl-construction}. The probe is evaluated as a
function of the matrix coordinates, so no additional dynamical
degrees of freedom are introduced.

The Clifford algebra gives \eqref{eq:probe-square}. Its spinor trace
obeys
\[
 \Tr_{16}(\Gamma_{ij}\Gamma_{kl})
 =-16(\delta_{ik}\delta_{jl}-\delta_{il}\delta_{jk}).
\]
Contracting the unrestricted spatial sums in $\Tr_{16N}\Sigma^2$
therefore gives $8T$, proving \eqref{eq:probe-relative-commutator}.
This is a pointwise identity, before taking an expectation in a
quantum state.

For the moment estimate, put $s=s_N$, $A=A_{N,s}$ and
$H=H_{N-1}$. The reference states are smooth and compactly supported,
so all the kinetic and potential terms are finite separately.
Taking $W_N=0$ in \eqref{eq:weyl-final-form-bound} gives
\[
 h[\mathcal T_N\eta]
       \le4E_s+\frac{2C_a^2}{A^2},\qquad \|\eta\|=1.
\]
On the common support, $R\le2A$ and $R^2\ge s^2N^3/16$.
Using $K\ge0$ and the fermionic bound
\eqref{eq:fermion-bound} in the full Hamiltonian yields
\begin{align*}
 \frac14\langle T\rangle
       &\le4E_s+\frac{2C_a^2}{A^2}+2C_NA,\\
 \langle NU\rangle
       &\le\frac{1024}{s^4N^5}
          \left(4E_s+\frac{2C_a^2}{A^2}+2C_NA\right).
\end{align*}
Equations \eqref{eq:weyl-explicit-energy-bound} and
\eqref{eq:weyl-radius-bound} imply
$E_s=O(Ns^{-2}L_N^2)$ and $A=O(sN^{3/2})$ for the chosen
parameters. Since $C_N=O(N^{3/2})$, the last term contributes
$O((s^3N^2)^{-1})=O(N^{-19/12}L_N^{-3/2})$; the other terms
are smaller. This proves \eqref{eq:weyl-probe-NU} with constants
depending only on the fixed packet and cutoff profiles.

For the distance estimate, diagonalize $x_9$ by a unitary $v$ and keep the full
transverse matrices $\widetilde{x}_i=v^{\dagger}x_i v$ ($i=1,\ldots,8$) in that frame,
with $\widetilde{x}_9=v^{\dagger}x_9v=\Lambda$.
Unitary conjugation preserves the probe eigenvalues. In this frame
write the conjugated probe matrix as
\begin{align*}
 D_y&=D_y^{\parallel}+B_\perp,
       &B_\perp&:=\sum_{i=1}^8\Gamma_i\otimes\widetilde{x}_i,\\
 D_y^{\parallel}&:=\Gamma_9\otimes(\widetilde{x}_9-y_9I_N)
             -\sum_{i=1}^8y_i\Gamma_i\otimes I_N.
\end{align*}
The smallest absolute eigenvalue of $D_y^{\parallel}$ is
\[
 d_\lambda(y):=
 \min_a\sqrt{(\lambda_a-y_9)^2+\sum_{i=1}^8 y_i^2}.
\]
For any two matrices, the minimum of $\|Av\|$ over unit vectors
changes by at most the operator norm of their difference. Hence
$|m_D(y;x)-d_\lambda(y)|\le\|B_\perp\|_{\rm op}$ for all $y$.
Every point of $I_N(x)$ lies within distance $s$ of an eigenvalue,
by \eqref{eq:weyl-gap-comparability}. Since the eigenvalues belong
to the interval, it follows that
\begin{align*}
 0\le d_\lambda(y)-\operatorname{dist}(y,I_N(x))&\le s,\\
 \sup_y|m_D(y;x)-\operatorname{dist}(y,I_N(x))|
       &\le\|B_\perp\|_{\rm op}+s.
\end{align*}
The first inequality follows by choosing a nearest point on the
interval and then a nearest eigenvalue to that point.

To bound the perturbation, Cauchy--Schwarz gives
$\|B_\perp\|_{\rm op}^2\le8\sum_{i=1}^8\Tr\widetilde{x}_i^2=8\sum_{i=1}^8\Tr x_i^2$.
Before the common cutoff, the transverse squared extent has mean at
most $4N(1+2H)/s$. The cutoff is at most one and its squared norm
is at least one half by \eqref{eq:weyl-cutoff-norm}. Consequently
\[
 \left\langle\sum_{i=1}^8\Tr x_i^2\right\rangle
       \le\frac{8N(1+2H)}s,
 \qquad
 \langle\|B_\perp\|_{\rm op}^2\rangle
       \le\frac{64N(1+2H)}s.
\]
Squaring the uniform error bound and using $(a+b)^2\le2a^2+2b^2$
now gives the finite-$N$ estimate
\begin{equation}
 \left\langle\left[
  \sup_y\frac{|m_D(y;x)-\operatorname{dist}(y,I_N(x))|}{Ns}
 \right]^2\right\rangle
 \le\frac{128(1+2H)}{Ns^3}+\frac2{N^2}.
 \label{eq:probe-distance-finiteN}
\end{equation}
Since $H\le L_N$ and $Ns_N^3=N^{7/12}L_N^{3/2}$, this proves
\eqref{eq:weyl-probe-distance}.

For the endpoint fluctuations, before the common cutoff the adjacent
scaled gaps $g_j/s$ are independent with density $\chi^2$ by
\eqref{eq:weyl-gap-packet}. Write $\mu=\int_1^2 t\chi(t)^2\dd t$ and
$v_\chi=\int_1^2(t-\mu)^2\chi(t)^2\dd t$. The trace-zero condition gives
\[
 \lambda_1=-\frac1N\sum_{j=1}^{N-1}(N-j)g_j,\qquad
 \lambda_N=\frac1N\sum_{j=1}^{N-1}jg_j.
\]
The uncut endpoint means are $\mp\mu s(N-1)/2$ and their variances
are both $v_\chi s^2N^{-2}\sum_{j=1}^{N-1}j^2$. After the cutoff,
any nonnegative expectation is at most twice its uncut value. Thus,
for $s=s_N$, the squared deviations of the two endpoints from these
uncut means, divided by $(Ns_N)^2$, have expectations bounded by a
constant times $N^{-1}$. In particular the normalized endpoints concentrate at
$-\mu/2$ and $\mu/2$. This uses only the original trial states; after
spectral projection, convergence in probability follows from the
probability comparison below.

Finally, in \eqref{eq:weyl-uncut-slice} the Cartan vector multiplies
a common bosonic factor and a fixed root-fermion state. The Weyl lift
rotates the spinor unitarily at each configuration, and the cutoff
normalization \eqref{eq:weyl-cutoff-Gram} is independent of the
Cartan vector. Every normalized vector in the trial subspace
therefore has the same matrix-coordinate probability density.
The same holds for any density operator supported in the subspace.
It applies to every measurable static probe diagnostic, including
the profile and the supremum used above. The latter is measurable
because it is a supremum of continuous functions of $y$ and can be
taken over the countable dense set $\mathbb Q^9$.

We now restrict the states to an energy interval.
For the nonnegative Hamiltonian $H=h_{N,W}$, write
$T=\mathcal T_N$, $\Pi=\mathbf1_{[0,\Lambda]}(H)$ and
$\delta=\overline E_N/\Lambda<1$. The spectral theorem and
\eqref{eq:weyl-subspace-energy} give
\[
 \|(I-\Pi)T\eta\|^2\le\delta\|\eta\|^2,
 \qquad (1-\delta)I\le B:=T^{\dagger}\Pi T\le I.
\]
The map $T_\Lambda=\Pi T B^{-1/2}$ is therefore an isometry with image
in $\operatorname{Ran}\Pi$, and $T^{\dagger}T_\Lambda=B^{1/2}$. For an internal
density operator $\sigma$ of trace one, the states
$\rho=T\sigma T^{\dagger}$ and $\rho_\Lambda=T_\Lambda\sigma T_\Lambda^{\dagger}$ have
identical nonzero eigenvalues. For unit $\eta$, the overlap
$\langle T\eta,T_\Lambda\eta\rangle\ge\sqrt{1-\delta}$ implies a
trace norm distance at most $2\sqrt\delta$ between their pure-state
density operators. Convexity, applied to a spectral decomposition of
$\sigma$, gives
\[
 \|\rho_\Lambda-\rho\|_1\le2\sqrt\delta.
\]
The probability difference for any event is thus at most
$\sqrt\delta$. If $M_\Omega$ multiplies by the indicator of the
original annulus, $TT^{\dagger}\le M_\Omega$ and
$T_\Lambda^{\dagger}TT^{\dagger}T_\Lambda=B$ show that the probability outside the
annulus is at most $\delta$. For the nonnegative normalized probe
error $Z_N(x)$ appearing inside the square brackets in
\eqref{eq:weyl-probe-distance}, write its original uniform second
moment bound as $b_N\to0$. For every fixed $u>0$,
\[
 \Pr_{\rho_\Lambda}(Z_N>u)\le b_N/u^2+\sqrt\delta.
\]
Since $\Pi$ commutes with $H$ and $H$ is nonnegative, the form of
$T^{\dagger}\Pi H\Pi T$ (equivalently $(H^{1/2}\Pi T)^{\dagger}H^{1/2}\Pi T$) is bounded by
$\overline E_N I$. Conjugation by $B^{-1/2}$ bounds the mean energy
in the new subspace by $\overline E_N/(1-\delta)$, in addition to
the spectral bound $\Lambda$. Taking $\Lambda=\Lambda_N$ gives
$\delta=N^{-\kappa}$ and
$\Lambda_N/N^{7/3}=C_\ell N^{\kappa-19/18}\log(4N)\to0$.
This construction of a new isometry is different from conditioning a
mixed state on the outcome of an energy measurement, which in general
changes its internal density operator and entropy.

For the undeformed states of
Subsection~\ref{subsec:weyl-below-transition}, apply this same argument
with $T=\mathcal T^{(0)}_{N,N,N^{1/4}}$, $H=h_N$,
$\overline E=\overline E_N^{(0)}$ and $\Lambda=N^{2/3}$.
Equation~\eqref{eq:wzero-main-spectral} ensures $\delta<1$ for all
sufficiently large $N$. Thus the image of $T_\Lambda$ lies entirely
in the spectral subspace for $[0,N^{2/3}]$, with dimension
$2^{8(N-1)}$. For any internal density operator $\sigma$, its
nonzero eigenvalues and entropy are retained exactly. Writing $Z_N$
for the relative probe error with denominator $N^2$, for each fixed
$u>0$ the finite-$N$ bounds give
\begin{align*}
 \Pr_{\rho_\Lambda}(\tau_1>u)&\le C N^{-7/2}/u+\sqrt\delta,\\
 \Pr_{\rho_\Lambda}(NU>u)&\le C N^{-5}/u+\sqrt\delta,\\
 \Pr_{\rho_\Lambda}(Z_N>u)&\le C N^{-2}/u^2+\sqrt\delta.
\end{align*}
The endpoint deviations obey the same comparison with their original
$O(N^{-1})$ second moments. Since $0\le\tau_1\le1$, its mean also
tends to zero after projection. We do not transfer the second moments
of the probe error or endpoints, the first moment of $NU$ uniformly
in $N$, or the bound on $I$ through this probability estimate. The
projected coordinate density and mean energy need not remain exactly
common to all internal states. The finite-dimensional image of
$T_\Lambda$ need not be invariant under $h_N$.

More generally, for fixed $\gamma>4$, choose
$1-\gamma/2<b<-1$ and $\Lambda=N^b$ in the family
\eqref{eq:wzero-parameters}. Then
$\delta=O(N^{1-\gamma/2-b}\log(4N))\to0$ and $N\Lambda\to0$.
Under the light-cone identification in eq.~\eqref{eq:wzero-lightcone-mass}, every state in
this family therefore has its entire mass-squared distribution supported
below a constant times $N\Lambda/\ell_p^2$. This does not construct
a limiting state in a Hilbert space common to all ranks.

\section{General commuting configurations}
\label{app:general-shape}

Fix \(N\ge2\), distinct \(b_a\in\mathbb R^9\) with
\(\sum_ab_a=0\), and \(B_i=\operatorname{diag}(b_a^i)\).
We construct the family for \(W_N=0\), with constants depending
on \(N\) and \(B\).  Write \(\mathcal B=\{b_a\}\) and
\(D_N=2^{8(N-1)}\).

\paragraph{Exact coordinates.}
In the Euclidean trace metric of the configuration space, let
\[
 V=\{\,\ii[K,B]:K\in\mathfrak t^\perp\,\},
 \qquad W=V^\perp=C\oplus Y,\qquad C=\mathfrak t^9,
\]
where \(\mathfrak t\) is the diagonal traceless space.
For each root \(a<b\), put
\(b_a-b_b=\rho_{ab}n_{ab}\), with \(\rho_{ab}>0\).
The two real root-coordinate vectors \(y^1_{ab},y^2_{ab}\)
in \(Y\) lie in \(n_{ab}^{\perp}\).  Thus
\(\dim V=m=N(N-1)\), \(\dim C=c=9(N-1)\), and
\(\dim Y=8m\).  All normal frames are fixed at \(B\).

The stabilizer of \(B\) is the maximal torus \(\mathbb T\).
The normal tubular neighborhood theorem for the compact embedded
orbit \(SU(N)\cdot B\), followed by dilation, gives a diffeomorphism
\[
 [g,v]\longmapsto g(tB+v)g^{\dagger},\qquad
 SU(N)\times_{\mathbb T}\{v\in W:|v|<\epsilon_Bt\},
 \qquad v=u+y.
\]
The normal footpoint is unique.  Consequently there is no
additional Weyl identification or projection of Cartan spinors.
For a Euclidean displacement \(e\), define
\begin{align}
 L_BK&=\ii[K,B],&
 A_t(v)K&=tL_BK+P_V\ii[K,v],\notag\\
 K&=A_t(v)^{-1}P_Ve,&
 \dot v&=P_We-P_W\ii[K,v].
 \label{eq:gs-inverse}
\end{align}
These are exact identities obtained by projecting
\(e=\dot v+\ii[K,tB+v]\).
The singular values of \(L_B:\mathfrak t^\perp\to V\) are
the \(\rho_{ab}\), each twice.  Shrinking \(\epsilon_B\) gives
\(\|A_t(v)^{-1}\|\le C_B/t\), hence
\(|K|\le C_B|e|/t\) and
\(|\dot v-P_We|\le C_B|v||e|/t\).
The differential is triangular in \(V\oplus W\), with diagonal
blocks \(A_t(v)\) and \(I_W\).  Its exact volume element is therefore
\begin{equation}
 \dd x=J_t(v)\,\dd\mu(g/\mathbb T)\,\dd v,\qquad
 J_t(v)=c_{\mathrm{orb},B}t^m j_B(v/t),\qquad
 j_B(0)=1,\quad |\nabla_v\log J_t|\le C_B/t,
 \label{eq:gs-measure}
\end{equation}
where \(j_B\) is the positive determinant ratio and \(\mu\)
is normalized invariant measure.

\paragraph{Root factor and physical isometry.}
Use the real generators
\(T^1_{ab}=(E_{ab}+E_{ba})/\sqrt2\),
\(T^2_{ab}=\ii(E_{ab}-E_{ba})/\sqrt2\).
Then
\([B_i,T^1_{ab}]=-\ii\rho_{ab}n_{ab}^iT^2_{ab}\) and
\([B_i,T^2_{ab}]=\ii\rho_{ab}n_{ab}^iT^1_{ab}\).
Suppressing a root label, set
\(c_\beta=(\theta^1_\beta+\ii\theta^2_\beta)/\sqrt2\) and
\(\Gamma_v=v\cdot\Gamma\) for any spatial vector \(v\).
In the conventions of the main text,
\[
 V_{F,ab}(tB)=-\ii t\rho\,\theta^1\Gamma_n\theta^2
             =-t\rho\,c^\dagger\Gamma_nc.
\]
The unit vector \(\xi_{ab}\) filling the eight \(+1\)
eigenspinors of \(\Gamma_n\), with the eight negative modes
empty, has energy \(-8t\rho\).
Its torus charge is zero, since the charge on this block is
its root weight times \(c^\dagger c-8\), up to sign.
All Cartan modes are neutral, so
\(\xi_B\otimes\eta\), with
\(\xi_B=\bigotimes_{a<b}\xi_{ab}\) and arbitrary
\(\eta\in\mathcal F_{\mathrm C,N}\), is torus invariant.

The normalized root Gaussian is
\[
 \Omega_{ab,t}
 =\left(\frac{t\rho_{ab}}\pi\right)^4
   \exp\!\left[-\frac{t\rho_{ab}}2
                  (|y^1_{ab}|^2+|y^2_{ab}|^2)\right].
\]
The frozen root derivative and linear multiplication terms of
\(Q_\alpha\) act on this factor as
\begin{align}
 Q^{0}_{ab,\alpha,t}(\Omega_{ab,t}\xi_{ab})
 =t\rho\,\Omega_{ab,t}\bigl[
 &\Gamma_{y^1}(\ii\theta^1+\Gamma_n\theta^2)
 +\Gamma_{y^2}(\ii\theta^2-\Gamma_n\theta^1)
 \bigr]_\alpha\xi_{ab}=0.
 \label{eq:gs-root-kernel}
\end{align}
Indeed,
\(\theta^1-\ii\Gamma_n\theta^2=
[(1-\Gamma_n)c+(1+\Gamma_n)c^\dagger]/\sqrt2\)
annihilates the specified occupation vector.
Thus the leading cancellation holds for every supercharge,
not only for an energy expectation.

Choose a normalized \(f\in C_c^\infty(C)\) supported in
\(|u|<1\), set \(f_w(u)=w^{-c/2}f(u/w)\), and let
\(\kappa_0\in C_c^\infty(Y)\), with \(0\le\kappa_0\le1\), be a radial cutoff equal to one
on the unit ball and zero outside the ball of radius two.
With \(\Omega_t=\prod_{a<b}\Omega_{ab,t}\), put
\[
 \chi_t(y)=\kappa_0(\sqrt t\,y/\log t),\qquad
 a_t=\|\chi_t\Omega_t\|_2,\qquad
 \Phi_{t,\eta}=a_t^{-1}f_w(u)\chi_t(y)\Omega_t(y)
                         (\xi_B\otimes\eta).
\]
For sufficiently large \(t\), define
\begin{equation}
 (T_{N,t}\eta)(g(tB+v)g^{\dagger})
       =J_t(v)^{-1/2}u_F(g)\Phi_{t,\eta}(v)
 \label{eq:gs-lift}
\end{equation}
inside the tube and zero outside it.
The Gaussians and cutoffs are separately torus invariant.
Together with the root vacuum, this makes the lift independent of representatives
and gives the exact Gauss constraint.
Equation~\eqref{eq:gs-measure} gives
\(\langle T_{N,t}\eta,T_{N,t}\eta'\rangle
=\langle\eta,\eta'\rangle\).
The map is linear on the entire Cartan space; all unit inputs
have the same configuration density.
For \(w=t^{1/3}\), its support satisfies
\(|u|\le t^{1/3}\), \(|y|\le2t^{-1/2}\log t\),
strictly inside the tube.  The zero extension is smooth and
compactly supported, so every state belongs to the physical
\(C_c^\infty\) core.

\paragraph{Uniform supercharge estimate.}
Reduce \(Q_\alpha\) through the exact lift, including its
half-density, and write
\(\widehat Q_{\alpha,t}=Q^0_{\alpha,t}
  +Q_\alpha^C+\mathcal R_{\alpha,t}\),
where \(Q_\alpha^C\) is the flat Cartan derivative.
Equation~\eqref{eq:gs-inverse} gives the pointwise bound
\begin{align}
 |\mathcal R_{\alpha,t}\Phi|
 \le C_{N,B}\left[
 \frac{|u|+|y|}{t}
       (|\nabla_u\Phi|+|\nabla_y\Phi|)
 +\frac{|\Phi|}{t}
 +( |u||y|+|y|^2)|\Phi|\right].
 \label{eq:gs-remainder}
\end{align}
The first term is the exact inverse-coordinate correction.
The second includes the finite-dimensional gauge generator
\(G_K\) and the derivative of \(J_t^{-1/2}\).
The last is \(V_\alpha(u+y)\); the potentially dangerous
\(V_\alpha(u)\) vanishes because all \(u_i\) commute.
These are operator bounds on the fermions, uniformly in \(\eta\).

Gaussian moments give
\[
 \||y|\Phi\|\le Ct^{-1/2},\quad
 \||y|^2\Phi\|\le Ct^{-1},\quad
 \|\nabla_y\Phi\|\le C\sqrt t,\quad
 \||y|\nabla_y\Phi\|\le C,
\]
while
\(\|\nabla_u\Phi\|\le C/w\),
\(\||u|\Phi\|\le w\|\Phi\|\) by the support of \(f_w\), and
\(\||u|\nabla_u\Phi\|\le C\).
The product structure controls the mixed terms.
Differentiating \(\chi_t\) in \eqref{eq:gs-root-kernel}
contributes at most
\(C\sqrt t\,P(\log t)e^{-c_B(\log t)^2}\), where \(P\)
has fixed degree.  This follows by setting \(z=\sqrt t\,y\)
on the cutoff annulus.  Consequently, for every \(\alpha\),
\begin{equation}
 \|Q_\alpha T_{N,t}\eta\|
 \le\left[
 C_{N,B}(w^{-1}+wt^{-1/2}+t^{-1})
 +C\sqrt t\,P(\log t)e^{-c_B(\log t)^2}\right]\|\eta\|.
 \label{eq:gs-Qbound}
\end{equation}
With \(w=t^{1/3}\), this proves the uniform \(t^{-1/6}\)
supercharge and \(t^{-1/3}\) energy-form bounds.
The latter uses the exact physical identity
\(\|h_N^{1/2}\psi\|^2=\|Q_\alpha\psi\|^2\).
No scalar compression or common mean energy is claimed.
Freezing the root factors avoids derivatives of moving fermion
frames.  The resulting frequency mismatch is paid explicitly
by the term \(w/\sqrt t\) in \eqref{eq:gs-Qbound}.
Thus any \(1\ll w\ll\sqrt t\) gives convergence, whereas
\(w=t^{1/2}\) would not suffice in this proof.
The operator estimate applies to arbitrary entangled Cartan
polarizations, without replacing them by a basis average.

\paragraph{Geometry and energy restriction.}
Let \(\beta_t=|u+y|/t\).
The smallest singular value is Lipschitz in operator norm,
and \(D_{tz}(tB)=t\bigoplus_a\Gamma\cdot(b_a-z)\).
Thus, on the common support,
\[
 \sup_z|t^{-1}m_D(tz;x)-\operatorname{dist}(z,\mathcal B)|
 \le t^{-1}\left\|\sum_i\Gamma_i\otimes(u_i+y_i)\right\|
 \le3\beta_t=O_{N,B}(t^{-2/3}).
\]
Write
\(C_t(x)_{ij}=\Tr(x_ix_j)/(Nt^2)\),
\(C_B=N^{-1}\sum_ab_ab_a^T\), and
\(r_B^2=\operatorname{tr}_9C_B>0\).
Expanding the Gram matrix and its trace gives
\[
 \|C_t-C_B\|_{\mathrm{op}},
 \quad|\operatorname{tr}_9C_t-r_B^2|
 \ \le\gamma_t:=
       \frac{2r_B}{\sqrt N}\beta_t+\frac{\beta_t^2}{N}.
\]
Since \(S=C_t/\operatorname{tr}_9C_t\), its error from
\(C_B/r_B^2\) is at most
\(2\gamma_t/(r_B^2-\gamma_t)\) for large \(t\).
These are bounds on individual configurations; no spatial
rotation mixture is used.
The supremum over probe positions is measurable, since it
equals the supremum over rational positions by continuity.
For centered points the covariance rank is at most
\(\min(9,N-1)\).  An equilateral triangle, regular tetrahedron
and regular nine-simplex realize ranks two, three and nine
at \(N=3,4,10\), respectively.  Additional distinct points
in the same span, followed by recentering, preserve these ranks.

For any \(\Lambda_N>0\), choose \(t_N\) so that the form bound
\(\|h_N^{1/2}T_{N,t_N}\|_{\mathrm{op}}^2\le\delta_N\Lambda_N\), with
\(0<\delta_N<1\), \(\delta_N\to0\), and the geometric errors tend to zero.
Apply Appendix~\ref{app:probe-geometry}:
\[
 \Pi_N=\mathbf1_{[0,\Lambda_N]}(h_N),\qquad
 G_N=T_{N,t_N}^{\dagger}\Pi_NT_{N,t_N}\ge(1-\delta_N)I,\qquad
 \widetilde T_N=\Pi_NT_{N,t_N}G_N^{-1/2}.
\]
This is an isometry of dimension \(D_N\), preserving the
equal-mixture entropy \(\log D_N\).
If \(M_{\Omega_N}\) is the indicator of the original common
support, then \(T_{N,t_N}T_{N,t_N}^{\dagger}\le M_{\Omega_N}\), so
\[
 \widetilde T_N^{\dagger}M_{\Omega_N}\widetilde T_N
 \ge G_N\ge(1-\delta_N)I.
\]
Hence the projected geometric failure probability is at most
\(\delta_N\), uniformly for every internal pure or mixed state.
Exact support, common density and unbounded moments are not
transported.  This diagonal construction gives no uniform
large-\(N\) radius estimate.
The upper endpoints may decrease arbitrarily rapidly, provided
they remain positive; no conclusion about the zero-energy
kernel follows.  If the prescribed point sets approach a
compact set \(K\) in Hausdorff distance, the probe limit becomes
\(\operatorname{dist}(z,K)\).  A covariance limit additionally
requires convergence of the empirical point covariances;
Hausdorff convergence alone does not provide it.

The construction specifies a shape within the established
commuting-valley framework
\cite{DWLN,LinYin2015,HaslerHoppe2002,Qi2026}.
It is independent of any scattering-completeness theorem.
The growing physical scale \(t_N\) and the chosen internal
mixture do not establish gravitational binding or thermal
state counting.

\section{Kinematic and semiclassical gravity comparisons}
\label{app:gravity-comparison}

The light-cone conversion in \eqref{eq:wzero-lightcone-mass} uses the following conventions.
These fixed factors use $g^2=(2\pi)^{-2}g_s\ell_s^{-3}$ and
$\ell_p=g_s^{1/3}\ell_s$, where $g_s$ and $\ell_s$ are the string
coupling and string length. For a spacelike circle of radius $R_s$,
the corresponding energy unit is
$q_s=(2\pi)^{-2/3}R_s/\ell_p^2$. For this kinematic conversion, a boost with
$e^\eta R_s/\sqrt2=R_-$, taken as $R_s\to0$ at fixed $N$, $\ell_p$ and $R_-$, gives
$P^-=(R_-/R_s)q_s h_N$, which explains the replacement of $q_s$
by $q_-$. The same conventions give the physical position matrix
$r_i=(2\pi)^{1/3}\ell_p x_i$. No additional power of $N$ enters
the length conversion.

Equation~\eqref{eq:wzero-lightcone-mass} turns the unprojected
mean-energy bound~\eqref{eq:wzero-main-bounds} of Subsection~\ref{subsec:weyl-below-transition} into
\[
 \sqrt{\langle M_{\rm inv}^2\rangle}\ell_p
       \le C N^{3/4}\sqrt{\log(4N)}.
\]
For the projected family, every mass measurement is at most
$C N^{5/6}/\ell_p$, below the transition mass scale of order
$N^{8/9}/\ell_p$. The more widely separated families in the appendices
even have invariant-mass upper bounds tending to zero. This is a
bound along a sequence of ranks, rather than convergence to a
single supergraviton. At fixed $R_-$ the longitudinal momentum grows
with $N$; keeping $P^+$ fixed instead requires $R_-$ to grow with $N$.
Neither choice supplies a proof of the uncompactified limit or of
eleven-dimensional Lorentz invariance.

The small localized black-hole branch has $S_{\rm loc}(E)\sim C_{\rm loc}(NE)^{9/16}$. To check the expansion at the spectral upper edge $E=N^{2/3}$, write
$\xi_0=r_0/L$, where $r_0$ is the horizon-radius parameter and $L$ is
the circle circumference of the auxiliary vacuum Kaluza--Klein solution. After the duality map of ref.~\cite{DiasSantos},
$E/N^{7/9}\propto\xi_0^{16/9}[1+O(\xi_0^8)]$ and
$S_{\rm loc}/N\propto\xi_0[1+O(\xi_0^8)]$. Thus at this upper edge
$\xi_0\sim N^{-1/16}$, with relative classical expansion corrections
of order $N^{-1/2}$. The auxiliary radius is not the physical area
radius in fixed Planck units. The horizon area radius
in Planck units grows as $N^{5/48}$, so this comparison approaches a
small hole relative to the circle while remaining large relative to
the Planck length. It uses the localized classical branch as a
reference, not as an entropy bound for arbitrary matrix states.
For clarity, the common family of Subsection~\ref{subsec:weyl-shape} has a proved mean-energy upper bound exceeding the transition scale by a factor of order $N^{1/2}\log(4N)$; this does not establish its actual energy relative to the transition. The stronger undeformed construction of Subsection~\ref{subsec:weyl-below-transition} has spectral support below the transition. A thermodynamic comparison of bound and extended states would require the same energy interval and comparable spatial constraints. The inverse-temperature scale $\beta q\sim N^{2/9}$ is not a radius. Unlike the thermal crossover at $T_{\mathrm{phys}}\sim\lambda^{1/3}$, where $\lambda/T_{\mathrm{phys}}^3$ is of order one \cite{LinBootstrap}, the mean-energy criterion applies also to nonthermal states.

\end{document}